\documentclass[11pt]{article}
\pdfoutput=1

\usepackage{setspace} 

\IfFileExists{jcapmod.sty}
  {\usepackage{jcapmod}}
  {\usepackage{jheppub}}

\usepackage{geometry}
\usepackage{bookmark}
\usepackage{type1cm}
\usepackage[english]{babel}
\usepackage{xcolor}
\usepackage{tensor}
\usepackage{soul}
\usepackage{booktabs}
\usepackage{tabularx}
\usepackage{tocloft}

\usepackage{amssymb}
\usepackage{amsfonts}
\usepackage{amsbsy}
\usepackage[all,v2,cmtip,2cell]{xy}
\usepackage{amsmath}
\usepackage{dsfont}
\usepackage{bbm}
\usepackage{upgreek}
\usepackage{amssymb,amscd}
\usepackage{mathrsfs}
\usepackage{amsmath,amsthm}
\usepackage{slashed}
\usepackage{dsfont}
\usepackage[utf8]{inputenc}
\usepackage{physics}
\usepackage{tikz}
\usepackage{tikz-cd}
\usetikzlibrary{arrows,shapes,snakes,automata,backgrounds,petri}
\usetikzlibrary{calc,arrows,cd,decorations.markings,snakes}
\tikzset{
->-/.style args={#1rotate#2}{decoration={markings, mark=at position #1 with {\arrow[scale=1.5,rotate = #2 ]{stealth}}}, postaction={decorate}}
}
\usetikzlibrary{shapes.geometric}
\tikzset{snake it/.style={decorate, decoration=snake}}

\usetikzlibrary{decorations.markings}

\tikzset{line/.style={line width=0.25mm},
curve/.style={line,smooth,tension=1},
->-/.style={decoration={
  markings,
  mark=at position #1 with {\arrow[>=stealth]{>}}},postaction={decorate}},
-<-/.style={decoration={
  markings,
  mark=at position #1 with {\arrow[>=stealth]{<}}},postaction={decorate}},
}

\tikzset{
    partial ellipse/.style args={#1:#2:#3}{
        insert path={+ (#1:#3) arc (#1:#2:#3)}
    }
}
\tikzset{bg/.style={opacity=.5}}
\usepackage[framemethod=TikZ]{mdframed} 
\usepackage{tikz-cd} 
\usetikzlibrary {shapes.geometric} 

\usetikzlibrary{arrows,snakes,shapes.arrows,decorations.markings}
     \tikzset{>=triangle 90}
     \tikzstyle{bbc}=[draw,circle,fill=black,scale=.75]
     \tikzstyle{rc}=[circle,fill=red,scale=.6]
     \tikzstyle{wc}=[draw,circle,scale=.75]
     
\usetikzlibrary{decorations.pathreplacing,calligraphy}

\tikzset{snake it/.style={decorate, decoration=snake}}

\tikzset{
	on each segment/.style={
		decorate,
		decoration={
			show path construction,
			moveto code={},
			lineto code={
				\path [#1]
				(\tikzinputsegmentfirst) -- (\tikzinputsegmentlast);
			},
			curveto code={
				\path [#1] (\tikzinputsegmentfirst)
				.. controls
				(\tikzinputsegmentsupporta) and (\tikzinputsegmentsupportb)
				..
				(\tikzinputsegmentlast);
			},
			closepath code={
				\path [#1]
				(\tikzinputsegmentfirst) -- (\tikzinputsegmentlast);
			},
		},
	},
	mid arrow/.style={postaction={decorate,decoration={
				markings,
				mark=at position .5 with {\arrow[#1]{stealth}}
	}}},
}

\usepackage{colortbl}
\definecolor{dgreen}{rgb}{0, 0.55, 0}
\definecolor{llightyellow}{rgb}{1.0, 0.95, 0.7}
\definecolor{llightblue}{rgb}{0.7, 0.9, 1.0}
\definecolor{llightpink}{rgb}{1.0, 0.85, 0.95}
\definecolor{llightgreen}{rgb}{0.7, 1.0, 0.4}
\colorlet{lightyellow}{llightyellow!50!white}
\colorlet{lightblue}{llightblue!50!white}
\colorlet{lightgreen}{llightgreen!50!white}
\colorlet{lightpink}{llightpink!50!white}
\definecolor{azure}{rgb}{0.0, 0.5, 1.0}
\definecolor{darkblue}{rgb}{0.15,0.35,0.7}
\definecolor{reddish}{rgb}{0.65, 0.2, 0.2}
\definecolor{brandeisblue}{rgb}{0.0, 0.44, 1.0}
\definecolor{ceruleanblue}{rgb}{0.16, 0.32, 0.75}
\definecolor{indigo(dye)}{rgb}{0.0, 0.25, 0.42}
\definecolor{grey}{rgb}{0.9,0.9,0.9}
\definecolor{dgrey}{rgb}{0.3,0.3,0.3}
\usetikzlibrary{shadings}

\usetikzlibrary {decorations.markings}

\usepackage{simpler-wick}
\usepackage{subcaption}

\makeatletter
\DeclareFontFamily{OMX}{MnSymbolE}{}
\DeclareSymbolFont{MnLargeSymbols}{OMX}{MnSymbolE}{m}{n}
\SetSymbolFont{MnLargeSymbols}{bold}{OMX}{MnSymbolE}{b}{n}
\DeclareFontShape{OMX}{MnSymbolE}{m}{n}{
    <-6>  MnSymbolE5
   <6-7>  MnSymbolE6
   <7-8>  MnSymbolE7
   <8-9>  MnSymbolE8
   <9-10> MnSymbolE9
  <10-12> MnSymbolE10
  <12->   MnSymbolE12
}{}
\DeclareFontShape{OMX}{MnSymbolE}{b}{n}{
    <-6>  MnSymbolE-Bold5
   <6-7>  MnSymbolE-Bold6
   <7-8>  MnSymbolE-Bold7
   <8-9>  MnSymbolE-Bold8
   <9-10> MnSymbolE-Bold9
  <10-12> MnSymbolE-Bold10
  <12->   MnSymbolE-Bold12
}{}

\let\llangle\@undefined
\let\rrangle\@undefined
\DeclareMathDelimiter{\llangle}{\mathopen}%
                     {MnLargeSymbols}{'164}{MnLargeSymbols}{'164}
\DeclareMathDelimiter{\rrangle}{\mathclose}%
                     {MnLargeSymbols}{'171}{MnLargeSymbols}{'171}
\makeatother

\def\be{ \begin{equation} }
\def\ee{ \end{equation}}

\def\scrI{{\mathscr{I}}}

\def\exp{{\rm exp}}

\def\log{{\rm log}}

\def\half{\frac{1}{2}}

\def\one{{\hbox{ 1\kern-.8mm l}}}

\def\rmk#1{\bigskip\noindent{\bf Remark} }
\def\cnj#1{\bigskip\noindent{\bf Conjecture:} }

\DeclareMathAlphabet{\mathpzc}{OT1}{pzc}{m}{it}

\def\t{\tilde}

\newcommand{\nc}{\newcommand}
\nc{\rnc}{\renewcommand} 

\rnc{\a}{\alpha}
\rnc{\b}{\beta}
\rnc{\d}{\delta}
\nc{\e}{\epsilon}
\nc{\z}{\zeta}
\nc{\f}{\phi}
\nc{\m}{\mu}
\nc{\n}{\nu}
\rnc{\r}{\rho}
\rnc{\k}{\kappa}
\rnc{\l}{\lambda}
\nc{\s}{\sigma}
\rnc{\t}{\tau}
\nc{\w}{\omega}
\nc{\x}{\chi}
\nc{\F}{\Phi}
\rnc{\L}{\Lambda}

\def\0{{(0)}}
\def\1{{(1)}}

\usepackage{ytableau}
\ytableausetup{centertableaux,boxsize=.8em}

\usepackage{genyoungtabtikz}
\Yboxdim{11pt}
\Ylinethick{.75pt}

\definecolor{darkgreen}{RGB}{50,150,0}

\newcommand{\rd}{\mathrm{d}}

\definecolor{tubeRed}{HTML}{D55E00}
\definecolor{tubeBlue}{HTML}{0072B2}
\definecolor{tubeGreen}{HTML}{009E73}
\definecolor{tubePurple}{HTML}{CC79A7}
\definecolor{tubeOrange}{HTML}{E69F00}
\definecolor{tubeGray}{HTML}{555555}

\usetikzlibrary{
  arrows.meta,
  decorations.markings,
  decorations.pathmorphing,
  positioning,
  patterns,
  patterns.meta,
  shapes.misc
}

\tikzset{
  heavy/.style={
    double,
    double distance=1.6pt,
    thick
  },
  graviton/.style={
    decorate,
    decoration={
      coil,
      aspect=0,
      segment length=5pt,
      amplitude=2pt
    },
    double,
    double distance=0.8pt
  },
  vtx/.style={
    circle,
    fill,
    inner sep=1.4pt
  }
}

\definecolor{darkblue}{rgb}{0.15,0.35,0.55}
\definecolor{reddish}{rgb}{0.65,0.2,0.2}

\newcommand{\papertitle}{
  Generalized Symmetries and Soft Gravitons}

\hypersetup{
  colorlinks=true,
  linktocpage=true,
  citecolor=darkblue,
  linkcolor=reddish,
  urlcolor=darkblue,
  pdftitle={\papertitle},
  pdfauthor={Saba Etezad-Razavi, Jaipratap Singh Grewal,
             Austin Joyce, Eric Y. Yang}
}

\allowdisplaybreaks

\makeatletter
\g@addto@macro\bfseries{\boldmath}
\makeatother

\makeatletter
\def\ps@plain{%
  \let\@oddhead\@empty
  \let\@evenhead\@empty
  \def\@oddfoot{\hfil\thepage\hfil}
  \let\@evenfoot\@oddfoot
}
\makeatother

\begin{document}

\newgeometry{top=2cm,bottom=2cm,left=2cm,right=2cm}

\begin{titlepage}

\thispagestyle{empty}
\setlength{\baselineskip}{15.5pt}

\begin{center}

  {\fontsize{21}{25}\selectfont\bfseries
    \papertitle\par}

  \vspace{20pt}

  {\fontsize{14}{18}\selectfont
    Saba Etezad-Razavi,$^{1}$
    Jaipratap Singh Grewal,$^{2}$\\[2pt]
    Austin Joyce,$^{1}$
    and Eric Y. Yang\,$^{2}$\par}

  \vspace{18pt}

  {\itshape
    $^{1}$Kavli Institute for Cosmological Physics,
    Department of Astronomy and Astrophysics,\\
    The University of Chicago, Chicago, IL 60637, USA
    \\[8pt]
    $^{2}$Department of Physics,
    University of California San Diego,\\
    9500 Gilman Drive, La Jolla, CA 92093-0319, USA\par}

\end{center}

\vspace{0.4cm}

\begin{center}
    \textbf{Abstract}
\end{center}

\noindent
We study the emergence of biform symmetries in the interactions of soft gravitons in nonlinear Einstein gravity, and their consequences.
We first show that the effective field theory descriptions of soft gravitons interacting with heavy matter, or with highly energetic particles, display higher-form symmetries, which are effectively the same as those that appear in linearized gravity.
We use the Ward identities of these symmetries to derive the leading and subleading soft graviton theorems.
We then show that the conserved currents of these generalized (biform) symmetries can be integrated over null infinity to produce asymptotic symmetry charges, providing a link between the generalized symmetries of the graviton and asymptotic symmetries.
These developments illustrate how generalized symmetries control the infrared of graviton scattering, and sharpen the sense in which the graviton can be viewed as a Goldstone.

\end{titlepage}

\restoregeometry

\setcounter{page}{2}

\begingroup
  \setstretch{1.3}
  \tableofcontents
  \clearpage
\endgroup


\section{Introduction}\label{sec:intro}

Physics typically simplifies at very long distances. At a philosophical level, this underlies much of the utility of effective field theory (EFT).
At long distances new symmetries often emerge that control and simplify the dynamics, and organize the degrees of freedom that arise.

\vskip4pt
A useful manifestation of the universality of the infrared is soft theorems satisfied by scattering amplitudes in the limit where one of the external particles has very low energy. Soft theorems describe the response of hard scattering to a long-wavelength background, which typically is controlled by the symmetries of the system.
A clear example of this is the Adler zero~\cite{Adler:1964um}, which is a consequence of the nonlinearly realized symmetries of the pion.
Similar soft theorems arise in many guises in particle physics and cosmology~\cite{Arkani-Hamed:2008owk,Cheung:2014dqa,Cachazo:2016njl,Maldacena:2002vr,Creminelli:2004yq,Creminelli:2012ed,Assassi:2012zq,Hinterbichler:2013dpa,Kehagias:2013yd,Peloso:2013zw,
Creminelli:2013mca}.
Perhaps the best-known examples are those of gauge theories~\cite{Low:1958sn,Weinberg:1965nx}, which constrain the interactions of massless particles, leading to charge conservation and the equivalence principle.
Despite their obvious similarities, soft pion theorems and soft photon and graviton theorems have typically been described in somewhat different terms.

\vskip4pt
These threads were recently unified beautifully by~\cite{Berean-Dutcher:2025ohp,Tizzano:2026rgr}, who showed how the soft photon theorems of electromagnetism  can be understood as a consequence of the same spontaneously broken symmetries of which the photon is the Nambu--Goldstone mode~\cite{Rosenstein:1990py,Kovner:1992pu,Gaiotto:2014kfa,Lake:2018dqm}. These developments also naturally connect to recent advances that have greatly enlarged our conceptions of symmetries in quantum field theory~\cite{Cordova:2022ruw}. An astute observation of~\cite{Berean-Dutcher:2025ohp} is that the higher-form symmetries of electromagnetism do not need to be exact in order to have important consequences for observables. They can instead arise in particular kinematic regimes as symmetries of an EFT description. These ideas were also used to make connections between higher-form and asymptotic symmetries~\cite{Tizzano:2026rgr,Brennan:2026agt}, and to non-invertible and higher-group symmetries~\cite{Berean-Dutcher:2025ohp,Berean-Dutcher:2026alg,Brennan:2026agt}.

\vskip4pt
It is natural to ask whether Weinberg's soft graviton theorem~\cite{Weinberg:1965nx} and the asymptotic symmetries of gravity~\cite{Bondi:1962px,Sachs:1962wk} can be understood similarly. In this paper we develop such an understanding by showing that Einstein gravity has emergent higher symmetries that control the scattering of soft gravitons.
These same symmetries have already been identified in the deep infrared.
In~\cite{Benedetti:2021lxj,Hinterbichler:2022agn,Hull:2024bcl}, it was pointed out that linearized gravity has nonlinearly realized higher symmetries, of which the graviton can be viewed as a Nambu--Goldstone particle.\footnote{Linearized gravity has an obvious shift symmetry by a symmetric tensor that satisfies the Einstein equations~\cite{Hinterbichler:2022agn,Hull:2024bcl}. Of these, there is a natural restricted subset---what were called biform symmetries in~\cite{Hinterbichler:2022agn}---whose Noether current is the (gauge-invariant) linearized Riemann tensor. By contracting this with a suitable antisymmetric tensor, one can produce ordinary two-form currents that can be integrated to obtain one-form symmetry operators~\cite{Benedetti:2021lxj,Hinterbichler:2022agn,Hull:2023iny,Hull:2024bcl,Hull:2024xgo,Hull:2024mfb,Hull:2024ism,Hull:2024qpy}---these were shown in \cite{Hull:2024ism} to be Noether currents of a further subset of the biform symmetries.}
These are symmetries of the deep infrared of gravity, and so 
can be used to argue for the existence of a massless graviton in the spectrum~\cite{Benedetti:2021lxj,Hinterbichler:2022agn,Hull:2024ism}. But, since the symmetries only formally arise in the linear theory, their consequences for dynamics were not obvious.
Recall that the interactions of Einstein gravity and its couplings to matter are of the schematic form
\be
{\cal L} = h\partial^2h+\frac{1}{M_{\rm Pl}} h^2\partial^2h+\cdots +\frac{1}{M_{\rm Pl}} h_{\mu\nu}T^{\mu\nu}+\cdots\,.
\ee
These interactions are manifestly irrelevant, so it is clear that in some sense the biform symmetries of linear gravity must be approximate symmetries of gravity at long distances.\footnote{Note that nonlinear Einstein gravity has a different set of (discrete) higher-form symmetries that does not require any kinematic limit~\cite{Cheung:2024ypq}.}
The whole challenge is making this intuition precise.
In this regard we can draw inspiration from~\cite{Berean-Dutcher:2025ohp}, who pointed out that higher symmetries can arise in the kinematic regions describing the scattering of very soft gauge fields with harder particles.
In particular, we will be interested in the interactions of very soft gravitons with either heavy or energetic particles, so that there is a hierarchy of scales.
In these regimes, gravitational interactions have an EFT description in terms of Heavy Black Hole Effective Theory (HBET)~\cite{Sundrum:2003jq,Damgaard:2019lfh} (an analogue of Heavy Quark Effective Theory~\cite{Isgur:1989vq,Georgi:1990um}) or in terms of Soft Collinear Effective Theory (SCET)~\cite{Bauer:2000ew,Bauer:2001yt}, adapted to gravity~\cite{Okui:2017all,Beneke:2021aip,Beneke:2021umj,Beneke:2022pue,Beneke:2012xa}.
We show that these (interacting) effective descriptions have exactly the same higher symmetries as linearized gravity.
The essential feature is that in these kinematic regimes, soft gravitons do not have enough energy to appreciably alter the trajectories of the hard particles, and so the coupling between the hard particles and soft gravitons can be removed by dressing the worldlines of the hard particles with gravitational Wilson lines.

\vskip4pt
As a result of the Wilson line dressing, hard particles involved in scattering effectively behave like charged defects in linearized gravity. This---along with the manifest decoupling of soft gravitons---makes the emergence of the biform symmetries of linearized gravity apparent.
A nice feature of this perspective is that we can view soft graviton theorems as Ward identities for these symmetries.
In the regime of interest, nontrivial scattering is localized in a small spacetime region, and hard particles travel outward to infinity from this region. As a result, scattering amplitudes are effectively just (LSZ-reduced) correlators of Wilson lines (the hard particles' worldlines)~\cite{White:2011yy,Beneke:2012xa,Bonocore:2021qxh,Fernandes:2025cog,Berean-Dutcher:2025ohp,Tizzano:2026rgr}
\begin{equation}
    i \mathcal{A}_n = \big\langle W_{1}[C_1] \cdots W_{n}[C_n]\, O_H \big\rangle \,,
\end{equation}
where $O_H$ is an operator that prepares the initial state arising from nontrivial hard processes in the ultraviolet.
It is then clear that we can link the Wilson lines with the higher-form charges of the graviton to find interesting Ward identities that relate the insertion of a soft graviton to the action of the symmetries on the Wilson lines.
In this regard, the fact that the Wilson lines end on the hard region is essential. 
An infinite straight trajectory does not radiate, but a line that ends can. In momentum space its charge comes multiplied by the eikonal pole $1/(q\cdot p_a)$, which is the common kinematic factor at every order in the soft expansion. Furthermore, the fact that any deflection of the hard particle trajectories must be compensated by the hard stress tensor precisely reproduces the conservation of momentum and angular momentum in the hard process~\cite{Bern:2014vva}, and these pieces lead to the nontrivial soft factors~\cite{Weinberg:1965nx,Gross:1968in,Jackiw:1968zza,White:2011yy,Cachazo:2014fwa,Bern:2014vva,Beneke:2021umj}
\begin{equation} \label{eq: saba_soft_thm}
i\,\mathcal A_{n+h}(q)=\frac{\kappa}{2}\sum_{a=1}^n \left(\frac{\eta_a\,\epsilon^*_{\nu\sigma}\,p_a^\nu p_a^\sigma}{q\cdot p_a}+\frac{\epsilon^*_{\nu\sigma}\,p_a^\sigma\,q_\rho\, \hat L_a^{\rho\nu}}{q\cdot p_a} + \frac{\eta_a}{2}\, \frac{\epsilon^*_{\nu\sigma}\, q_\alpha \hat{L}^{\alpha\nu}_a\, q_\beta \hat{L}^{\beta\sigma}_a}{q\cdot p_a} \right)i\mathcal A_n+O(q^2)\,,
\end{equation}
where $\epsilon^*$ is the polarization tensor of the soft graviton, $q$ is the momentum of the soft graviton, $p_a$ are the momenta of the hard particles, $\eta_a = \pm1$ denotes whether particles are incoming or outgoing, and $\hat L_{\mu\nu}$ is the angular momentum operator.
From this point of view,  the nontrivial constraints on the interactions of soft gravitons with hard particles are a consequence of the higher symmetries of the graviton. We see that there are nontrivial soft factors associated to the energy-momentum charge (at leading order), the angular momentum charge (at subleading order), and a factor that captures redundant information related to the first two (at subsubleading order). 
A related perspective was provided by~\cite{Beneke:2021umj}, who showed how the emergent gauge symmetries in the soft sector lead to this universality of soft theorems. Here the novelty is that
the fact that there are no further constraints beyond this order (and correspondingly the theorems cease to be universal) follows from the global symmetries of the EFT.\footnote{Perhaps the most provocative way to phrase this is that, from this perspective, the equivalence principle is a consequence of the higher symmetries of the graviton.}

\vskip4pt
Another important perspective on the infrared of gravity and symmetries is to consider transformations of gravity that preserve the asymptotic structure of spacetime---so-called asymptotic symmetries. There has been a large measure of progress in recent years in this direction~\cite{Bondi:1962px,Sachs:1962wk,Sachs:1962zza,Barnich:2009se,Barnich:2011mi}, much of it associated with celestial holography~\cite{Strominger:2013jfa,He:2014laa,Strominger:2014pwa,Cachazo:2014fwa}.
In electromagnetism, these asymptotic symmetries are closely related to higher symmetries~\cite{Hofman:2018lfz,Lake:2018dqm,Tizzano:2026rgr,Brennan:2026agt}, and the same is true in gravity. Concretely, we show that by suitably smearing the two-form conserved currents present in linearized gravity we can produce ordinary conserved charges that when evaluated on null infinity reproduce the BMS charges considered in the asymptotic symmetry literature. 
We further show how to recover soft graviton theorems in celestial language from this perspective.
Together these features build a bridge between graviton scattering and higher symmetries that we expect to lead to new insights into the structure of celestial infinity, extended operators, and phases of gravity itself.

\paragraph{Outline:} 
We summarize the generalized symmetries of linear gravity in Section~\ref{sec: review}, reviewing the sense in which one can think of the graviton as a Nambu--Goldstone mode, the higher-form symmetries and charges in the theory, the operators charged under these symmetries, and the mixed anomaly between them. In Section~\ref{sec: matter-gravity}, we describe how these symmetries emerge in the dynamics of soft gravitons with heavy particles and with energetic collinear particles, and give their EFT description.
In Section~\ref{sec:soft-theorems} we (re)derive soft graviton theorems using Ward identities of the biform symmetries.
In Section~\ref{sec: celestial sphere} we describe the relation between higher-form symmetries and asymptotic symmetries in the Bondi--van der Burg--Metzner--Sachs (BMS) context, and discuss soft gravitons in this language. We conclude in Section~\ref{sec:conclusion}.

\paragraph{Conventions:}  Throughout we work in $D=4$ spacetime dimensions, and use mostly plus metric signature $(-,+,+,+)$. We define the Planck mass by $M_{\text{Pl}} = (8\pi G)^{-1/2}$, and often use the gravitational parameter $\kappa\equiv 2/ M_{\text{Pl}}$. When applicable, we expand the metric in the (canonically normalized) parameterization $g_{\mu\nu} = \eta_{\mu\nu} + \kappa h_{\mu\nu}$.
We (anti)symmetrize tensors with weight $1$, e.g., $S_{(\mu\nu)} \equiv \frac{1}{2}(S_{\mu\nu}+S_{\nu\mu})$ and denote the symmetrized traceless part of tensors by $(\cdots)_T$. Spacetime indices are denoted by Greek letters $\mu,\nu,\rho,\cdots$. Particles are labeled by lowercase Latin letters, $a,\cdots$. Celestial sphere indices are denoted by uppercase Latin letters, $A,\cdots$.

\newpage
\section{Generalized Symmetries in Linearized Gravity} \label{sec: review}

We begin by reviewing the appearance of higher symmetries in linearized gravity, their realization on the graviton, and the corresponding conserved charges. We then describe the operators and defects charged under these symmetries and their Ward identities.

\subsection{The Graviton as a Goldstone}
\label{sec:gravgold}

The graviton in linearized gravity can be interpreted as a Nambu--Goldstone boson. This can be made precise by noting that the linearized Weyl tensor interpolates between
the vacuum and a single graviton state with momentum $\vec p$ and helicity $h$, which we denote as $\lvert \vec p, h\rangle$. The corresponding matrix element is
\begin{equation}
\langle 0 | W^{(L)}_{\mu\nu\alpha\beta}(x) | \vec p, h  \rangle
= \frac{1}{M_{\mathrm{Pl}}} \left(
     p_\mu p_\alpha \, \epsilon^{(h)}_{\nu\beta}(p)
    - p_\nu p_\alpha \, \epsilon^{(h)}_{\mu\beta}(p) - p_\mu p_\beta \, \epsilon^{(h)}_{\nu\alpha}(p)
    + p_\nu p_\beta \, \epsilon^{(h)}_{\mu\alpha}(p)
\right)e^{i p \cdot x}\,.
\label{eq:currentmatrix}
\end{equation}
This captures the fact that acting on the vacuum with the linearized Weyl tensor produces a graviton.
Additionally, in the absence of matter, the equations of motion of linear gravity imply 
\begin{equation}
 \partial^\mu W_{\mu\nu\alpha\beta}=0\,, \qquad\qquad
\partial_{[\rho}W_{\mu\nu]\alpha\beta} = 0\,.
\label{eq:weylconservation}
\end{equation}
These facts make it natural to view $W_{\mu\nu\alpha\beta}$ as a current for a spontaneously broken symmetry.

\vskip4pt
The fact that the Weyl tensor has many indices with nontrivial permutation symmetries means that it has to be a current for an interesting kind of symmetry.\footnote{Recall that the Riemann tensor $R_{\mu\nu\alpha\beta}$ has the index symmetries of the GL$(D)$ ``window" Young diagram
which is antisymmetric under interchanging $\mu$ with $\nu$ or separately $\alpha$ with $\beta$, but is symmetric under interchanging the pair $\mu\nu$ with the pair $\alpha\beta$. The Riemann tensor and Weyl tensor coincide on shell, where the vanishing of the trace of the Riemann tensor is precisely the Einstein equations.
}
Indeed, given 
\begin{equation}
S_{\rm FP} = -\int \rd^4x \,\frac{1}{2}h^{\mu\nu}G_{\mu\nu}\, ,
\label{eq:FP2}
\end{equation}
where the linearized Einstein tensor is 
\begin{equation}
G\left[h\right] _{\mu\nu}= 2\partial_\sigma \partial_{(\mu} h\indices{_{\nu)}^\sigma}-\partial_\mu\partial_\nu h-\square h_{\mu\nu}-\eta_{\mu\nu}\left(\partial_\alpha \partial_\beta h^{\alpha\beta}-\square h\right)\, ,
\label{eq:linGtensor}
\end{equation}
it is easy to see that linearized gravity is invariant under a shift of the graviton field $\delta h_{\mu\nu} = b_{\mu\nu}$ as long as $G[b]_{\mu\nu} = 0$~\cite{Hinterbichler:2022agn,Hull:2024bcl}. Only some of these transformations are actually symmetries. For example $b_{\mu\nu} = \partial_{(\mu}\xi_{\nu)}$ is pure gauge, and so at minimum we do not want to consider these shifts. For our purposes, it is convenient to consider shifts of the form~\cite{Hinterbichler:2022agn}
\begin{equation}
\delta h_{\mu\nu} = 2\partial^\alpha\Lambda_{\alpha(\mu\,\nu)} - \eta_{\mu\nu}\partial^\alpha\Lambda_{\alpha\beta}^{~~~\,\beta}\,,
\label{eq:lhfsymm}
\end{equation}
where $\Lambda_{\alpha\mu\nu}$ is a mixed-symmetry tensor so that $\Lambda_{\alpha\mu \nu} = -\Lambda_{\mu\alpha\nu}$ and $\Lambda_{[\alpha\mu\nu]} = 0$.
In addition, it must satisfy a flatness condition. 
 If we take $b_{\mu\nu} \equiv 2\partial^\alpha\Lambda_{\alpha(\mu\nu)}- \eta_{\mu\nu}\partial^\alpha\Lambda_{\alpha\beta}^{~~~\,\beta}$, we require
 the linearized Riemann tensor built from $b_{\mu\nu}$ to vanish, $R[b]_{\mu\nu\alpha\beta} =0$.\footnote{As mentioned previously, actually only the weaker condition that the linearized Einstein tensor built from $b$ vanishes is needed, but it is useful to consider this stronger flatness condition because the transformations that satisfy it will continue to be symmetries of interactions built from the linearized Riemann tensor, which will arise in the effective description of soft gravitons coupled to matter.}
Given this symmetry, the corresponding Noether current is precisely the Riemann tensor\footnote{The desire for the Noether current to be a gauge-invariant operator that exists in the theory is the motivation to consider shifts of the form~\eqref{eq:lhfsymm}. One can instead consider the Noether current for a general $b_{\mu\nu}$ shift, which will not be gauge invariant, though will lead to equivalent charges when integrated~\cite{Hinterbichler:2022agn,Hull:2024ism}.}
\be
R[h]_{\mu\nu\rho\sigma} = \partial_\rho \partial_\nu h_{\mu\sigma}+\partial_\sigma \partial_\mu h_{\nu\rho}-\partial_\sigma \partial_\nu h_{\mu\rho}-\partial_\rho \partial_\mu h_{\nu\sigma}\,,
\ee
which indeed coincides with the Weyl tensor on shell.
The combined facts that the graviton shifts nonlinearly under~\eqref{eq:lhfsymm} and that the Noether current for this transformation is an interpolating current in the sense of~\eqref{eq:currentmatrix} make it right to think of the (linearized) graviton as the Goldstone of this symmetry. In~\cite{Hinterbichler:2022agn} such symmetries were called biform symmetries, and can be simply treated with the mathematical apparatus of biforms~\cite{Dubois-Violette:2000fok,Bekaert:2002cz,Bekaert:2002dt,deMedeiros:2002qpr}.

\subsection{Higher-Form Symmetries and Charges}
\label{sec:charges}

While $W_{\mu\nu\alpha\beta}$ can be thought of as a conserved current, its mixed symmetry means that we cannot simply integrate it to produce conserved charges. However, we can contract half its indices with an auxiliary tensor to produce a two-form that we can integrate, an exercise first done by Penrose~\cite{Penrose:1982wp}.
In practice, it is convenient to consider the on-shell equivalent current
\begin{equation}
J_{\mu\nu\alpha\beta} = -\star R\star{}_{\mu\nu \alpha\beta} \sim W_{\mu\nu\alpha\beta}\,,
\label{eq:currentrepresentative}
\end{equation}
where $\star R\star_{\mu\nu \alpha\beta}$ denotes the double dual of the Riemann tensor. This current has two nice properties: it is identically conserved (off-shell), and its trace is (minus) the linearized Einstein tensor.

\vskip4pt
We can construct a two-form by contracting two indices with an auxiliary tensor
\be
J_{\mu\nu}^{(\zeta)} = -\star R\star_{\mu\nu \alpha\beta} \zeta^{\alpha\beta}\,.
\label{eq:currentoffshell}
\ee
For $J_{\mu\nu}$ to be conserved on shell, we need $\zeta^{\alpha\beta}$ to  satisfy the conformal Killing equation~\cite{Penrose:1982wp,Jezierski:1994cj,Hinterbichler:2022agn}
\be \partial^{\nu} \zeta^{\alpha\beta}-\partial^{[\alpha} \zeta^{\beta]\nu}+\eta^{\nu[\alpha}\partial_\rho \zeta^{\beta]\rho} =0 \, .
\label{eq:CKYeq}
\ee
This implies that the conserved two-form currents that we can build are in correspondence with conformal Killing--Yano (CKY) tensors. Currents built in this way satisfy the (off-shell) identity~\cite{Hull:2024ism}
\be \label{eq:div_J}
\partial^\mu J_{\mu\nu}^{(\zeta)} = -\frac{2}{3} G_{\nu\beta}\, \partial_\alpha \zeta^{\alpha\beta}\,,
\ee
which obviously implies that they are conserved on shell. In this way we are able to build ordinary one-form symmetries $J_{\mu\nu}^{(\zeta)}$ from the biform symmetry of the linearized action.

\vskip4pt
It is possible to enumerate all the solutions to~\eqref{eq:CKYeq}, and hence all the conserved quantities in linearized gravity. They can be organized into two types: electric
\be  
\label{eq:electricCKY}
\zeta_e^{\alpha\beta}= a^{[\alpha}x^{\beta]}+a^{[\alpha}_{\ \ \rho} \,x^{\beta]}x^\rho-\frac{1}{4} a^{\alpha\beta}x^2 \,,
\ee
with $a^\mu$ and $a^{\mu\nu}$ constant and antisymmetric,
and magnetic
\be  
\label{eq:magneticCKY}
\zeta_m^{\alpha\beta}=b^{\alpha\beta}+b^{\alpha\beta\rho}x_\rho \,,
\ee
with $b^{\mu \nu}$, $b^{\mu\nu\rho}$ constant and fully antisymmetric.
The distinction between electric and magnetic conformal Killing--Yano tensors is that the magnetic tensors are transverse, while the electric ones are not
\be
\partial_\alpha \zeta_e^{\alpha\beta} = -\frac{3}{2}\left( a^\beta+a^{\beta\nu}x_\nu\right) \, , \qquad\qquad\partial_\alpha \zeta_m^{\alpha\beta} = 0\,.
\ee
This implies that the electric two-form current of the form~\eqref{eq:currentoffshell} is conserved on shell, while the magnetic one is conserved even off-shell.\footnote{This is of course a consequence of expressing the currents in terms of graviton variables. If we represent the theory in terms of the {\it dual} graviton, then the roles of these currents would be interchanged.}
It is also illuminating to note that the divergence of $\zeta$
\be
K^\nu \equiv -\frac{2}{3}\partial_\mu \zeta^{\mu\nu}\,,
\ee
satisfies the Killing equation $\partial_{(\mu} K_{\nu)} = 0$ as a consequence of~\eqref{eq:CKYeq}. So, we see that the electric currents are naturally associated to Killing vectors of the spacetime.\footnote{Indeed, as pointed out in~\cite{Hull:2024ism}, we can equally well view the electric currents~\eqref{eq:currentoffshell} as Noether currents of the shift $\delta h_{\mu\nu} = K_{(\mu}\lambda_{\nu)}$, with $\lambda_\nu$ a closed one-form.}

\vskip4pt
We can then construct conserved charges by integrating the currents~\eqref{eq:currentoffshell} over a codimension-two surface to obtain
\be 
Q^{(\zeta)}(\Sigma_{2})=\int_{\Sigma_{2}} \star J^{(\zeta)} = \int \rd\Sigma^{\mu\nu}\,R_{\mu\nu\alpha\beta}\star\zeta^{\alpha\beta}\, .\label{eq:charges}
\ee
This defines $10$ electric charges when we contract with $\zeta_e^{\alpha\beta}$ and $10$ magnetic charges when we contract with $\zeta_m^{\alpha\beta}$. These charges have a natural interpretation: the charged defects are the worldlines of particles, and the electric charges labeled by $a^\mu$ and $a^{\mu\nu}$ measure the four-momentum and (boost) angular momentum of these particles, respectively. The magnetic charges measure the dual mass (NUT charge~\cite{Taub:1950ez,Newman:1963yy}) and magnetic angular momentum~\cite{Penrose:1982wp,Jezierski:1994cj,Hinterbichler:2022agn,Hull:2023iny,Gomez-Fayren:2023qly,Hull:2024mfb,Hull:2024xgo,Hull:2024qpy}.\footnote{In some cases it is convenient to organize the charges by helicity rather than splitting them into electric/magnetic components. To do this, we consider the linear combinations
$
\zeta_\pm^{\alpha\beta} = \frac{1}{2}\left(\zeta^{\alpha\beta}\pm i\star\zeta^{\alpha\beta}\right)
$
which are eigentensors of the Hodge dual: $\star\zeta_\pm^{\alpha\beta} = \mp i\zeta_\pm^{\alpha\beta}$. This means the combinations of charges
$
Q_\pm^{(\zeta)}(\Sigma) = \frac{1}{2}\big(Q^{(\zeta)}(\Sigma)\pm iQ^{(\star\zeta)}(\Sigma)\big)
$
are integrals of (anti) self-dual currents on shell.}

\subsection{Charged Operators}
\label{sec:chargedops}

It will be important to consider the objects charged under the higher-form symmetries~\eqref{eq:charges}. These are gravitational Wilson lines~\cite{Weinberg:1965nx,Green:2008kj,Naculich:2011ry,White:2011yy,Akhoury:2011kq,Bonocore:2021qxh,Fernandes:2025cog}
\begin{equation} \label{eq:gen_wilson_line}
    W[C] = \exp \left( \frac{i\kappa}{2} \int_C {\rm d}\tau \; p^{\mu} p^\nu\, h_{\mu\nu}(b + p\tau) \right),
\end{equation}
where $C$ is a geodesic of the background metric. In order to think of these lines as charged defect operators, we can write them in terms of a stress tensor
\begin{equation}\label{eq:wilson-Tmunu}
    W[C] = \exp \left( \frac{i\kappa}{2} \int {\rm d}^4 x \; h_{\mu\nu}(x)\, T^{\mu\nu}_C(x) \right), \quad{\rm with}\quad T^{\mu\nu}_C = p^\mu p^\nu \int_C {\rm d}\tau \; \delta^{(4)}(x-b-p\tau)\,.
\end{equation}
In the cases of interest, $p^\mu$ will be a timelike or null momentum, and so the Wilson lines will be (semi) infinite lines, which ultimately will correspond to asymptotic particle trajectories.
Written this way, we see that a charged defect sources the metric via the stress tensor it carries. 

\vskip4pt
Here we show that the Wilson lines are charged under the Penrose charges discussed in Section~\ref{sec:charges}. Using the Schwinger--Dyson equations satisfied by the lines, we derive the action of the charges when they link with the Wilson lines. We then consider Wilson lines that end on hard vertices. This will require us to account for the endpoints. Eventually these semi-infinite lines will be related to soft graviton emission in Section~\ref{sec:soft-theorems}.

\paragraph{Schwinger--Dyson Equation}~\\
We first derive the analogue of the equation of motion for the gravitational Wilson lines.
The Schwinger--Dyson equation can be obtained from the path integral, starting from the expectation value of the Wilson line $W[C]$,
\begin{equation} \label{eq:exp_value}
    \langle W[C] \rangle = \frac{1}{Z} \int \mathcal{D}h \, e^{iS[h]}\, W[C]\,.
\end{equation}
The path integral is invariant under the shift of the integration variables $h_{\mu\nu}\mapsto h_{\mu\nu}+\delta h_{\mu\nu}$, which implies the identity
\begin{equation} \label{eq:functional_stokes}
    \left \langle i\frac{\delta S}{\delta h_{\mu\nu}(x)}\, W[C] \right \rangle + \left \langle \frac{\delta W[C]}{\delta h_{\mu\nu}(x)} \right \rangle = 0.
\end{equation}
The action for the graviton is just the linearized Fierz--Pauli action, so that the variation of the action is just the Einstein tensor. 
From the definition of the Wilson line~\eqref{eq:wilson-Tmunu} we obtain the variation
\begin{equation}
  \frac{\delta W[C]}{\delta h_{\mu\nu}(x)}
  =\frac{i\kappa}{2}\, T_C^{\mu\nu}(x)\,W[C]\,.
  \label{eq:derivative-W}
\end{equation}
Putting these together, we obtain the Schwinger--Dyson equation
\begin{equation} \label{eq:schwinger_dyson}
  \langle G^{\mu\nu}(x) \, W[C] \rangle
  =\frac{\kappa}{2}\, T_{C}^{\mu\nu}(x)\,\langle W[C]\rangle\,,
\end{equation}
which of course is just the linearized Einstein equation, in the presence of the charged defect. Next we use this equation to derive the local Ward identities and the linking action.

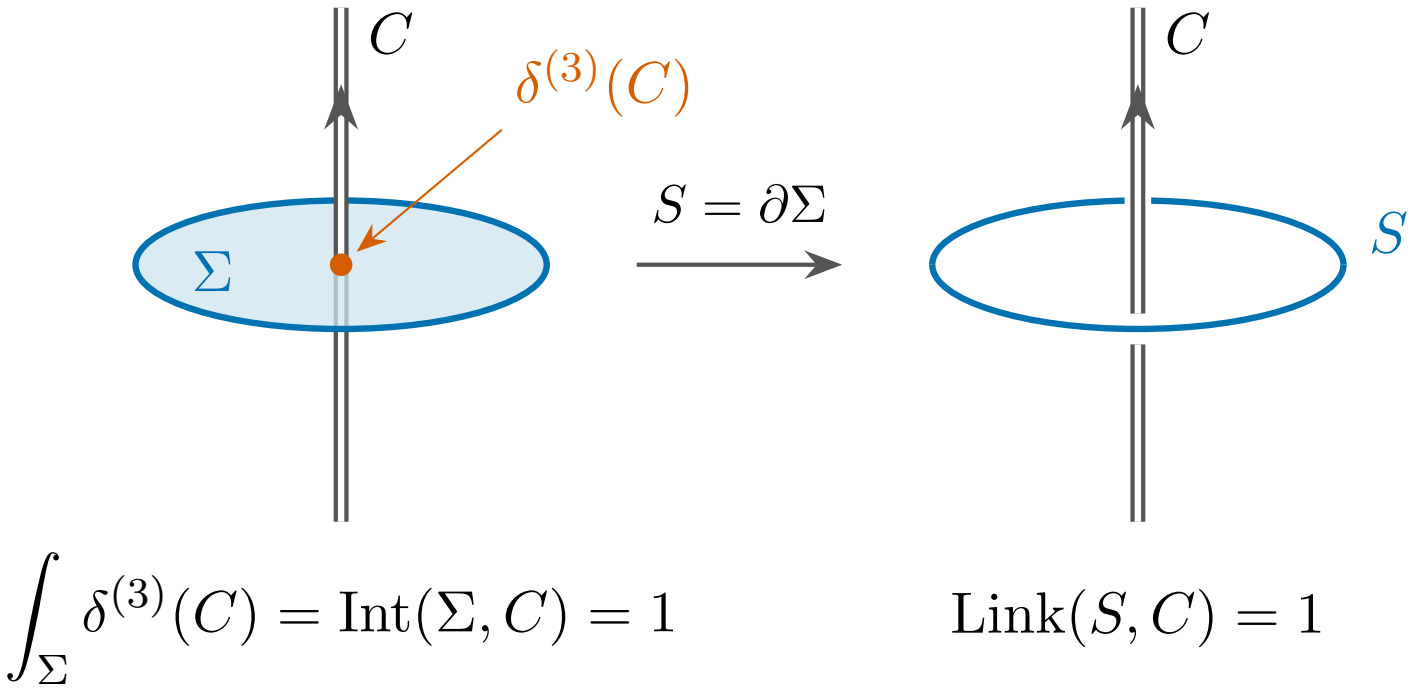
\begin{figure}[t]
\centering
\begin{tikzpicture}[scale=0.85,
  wline/.style={tubeGray, thick, double=white, double distance=1.2pt},
  rim/.style={very thick, tubeBlue},
  arr/.style={decorate, decoration={markings,
    mark=at position #1 with {
      \arrow[tubeGray]{Stealth[length=3mm]}}}},
  pt/.style={circle, fill=tubeRed, inner sep=1.5pt}
]
\begin{scope}

  \draw[wline] (0,-2) -- (0,0);

\fill[tubeBlue!18.75, fill opacity=.75]
  (0,0) ellipse (1.6 and .5);
  \draw[rim] (0,0) ellipse (1.6 and .5);

  \draw[wline] (0,0) -- (0,2);

  \node[pt] at (0,0) {};
  \node[right] at (.05,1.8) {$C$};
  \node[tubeBlue] at (-1,-.05) {$\Sigma$};

  \node at (0,-2.75)
    {$\displaystyle\int_\Sigma \delta^{(3)}(C)
    =\text{Int}(\Sigma,C)=1$};

\end{scope}
\begin{scope}[xshift=6.2cm]

  \draw[rim] (1.6,0) arc (0:180:1.6 and .5);

  \draw[wline] (0,-2) -- (0,-.62);
  \draw[white, line width=5pt] (0,.2) -- (0,.8);
  \draw[wline] (0,-.38) -- (0,2);

  \draw[rim] (-1.6,0) arc (180:360:1.6 and .5);

  \node[right] at (.05,1.8) {$C$};
  \node[tubeBlue] at (1.95,.25) {$S$};

  \node at (0,-2.75) {$\text{Link}(S,C)=1$};

\end{scope}
\draw[-{Stealth[length=2mm]}, tubeRed]
  (1.25,1.05) node[above right=-2pt] {$\delta^{(3)}(C)$}
  -- (.12,.1);

\draw[-{Stealth[length=2.5mm]}, thick, tubeGray]
  (2.3,0) -- (3.9,0)
  node[midway, above=4pt, text=black]
  {\small $S=\partial\Sigma$};

\path[arr=.75] (0,-.38) -- (0,2);
\path[arr=.75] (6.2,-.38) -- (6.2,2);

\end{tikzpicture}
\caption{\small Linking of charged operators and charges. \textit{Left}: The three-surface $\Sigma$ is pierced once by the Wilson line $C$. The three-form $\delta^{(3)}(C)$ is supported at the intersection point, so its integral over $\Sigma$ counts the (oriented) intersections. \textit{Right}: The boundary $S=\partial\Sigma$ enters the definition of the charge $Q^{(\zeta)}[S]$. Deforming $\Sigma$ while keeping $S$ fixed and away from $C$ does not change the intersection number, so it depends only on how $S$ winds around $C$, hence $\text{Int}(\Sigma,C)=\text{Link}(S,C)$. (One spatial dimension is suppressed.)}
\label{fig:int-linking}
\end{figure}

\paragraph{Linking and Ward Identities}~\\
We can use~\eqref{eq:schwinger_dyson} to derive a Ward identity for the Penrose charges constructed in Section~\ref{sec:charges}. 
Starting from the electric current $J_{\mu\nu}^{e} = -\star R_{\mu\nu \alpha\beta} \star\zeta_e^{\alpha\beta}$, we note that the divergence is given by
\be
  \partial^\mu J^{e}_{\mu\nu}
  = K^{\rho}G_{\nu\rho}\,,
\ee
where $K_\mu$ is a Killing vector  
\be
\label{eq:electrickilling}
K_\mu  = a_\mu+a_{\mu\nu}x^\nu\,,
\ee
with $a_\mu$ a translation parameter and $a_{\mu\nu}$ a Lorentz transformation parameter.
From this, we see that if we insert the current $J_{\mu\nu}^e$ into a correlator and use~\eqref{eq:schwinger_dyson}, we obtain
\begin{equation}
\label{eq:ward1}
    \partial^\mu \langle J^{e}_{\mu\nu}(x)  \, W[C]\rangle  = \frac{\kappa}{2} K^\mu \,T^{C}_{\mu\nu} \langle W[C] \rangle\,.
\end{equation}
We can extract a factor of $p^\mu$ from the stress tensor to write $T_C^{\nu\rho} = p^\rho j_C^\nu$ with the current
\begin{equation}
\label{eq:currentwilsonlines}
    j^\nu_C(x) \equiv p^\nu \int_C {\rm d}\tau\, \delta^{(4)}(x-b-p\tau).
\end{equation}
This allows us to rewrite~\eqref{eq:ward1} in the more familiar form 
\begin{equation} \label{eq:local_ward}
   \partial_\mu \langle J_{e}^{\mu\nu}(x)  \, W[C]\rangle = \frac{\kappa}{2} \, (p\cdot K) \, j_C^{\nu}(x) \,\langle W[C] \rangle.
\end{equation}
In order to facilitate integration, 
it is useful to write this in differential form notation:
\begin{equation} \label{eq:local_ward_diff}
    {\rm d} \langle \star J^{e} \,W[C] \rangle = -\frac{\kappa}{2} \,(p\cdot K)\, \delta^{(3)}(C)\, \langle W[C] \rangle\,,
\end{equation}
with $\delta^{(3)}(C) \equiv \star j_C$ the Poincar\'e-dual three-form to the curve $C$, normalized such that $\int_\Sigma \delta^{(3)}(C) = \text{Int}(\Sigma,C)$. This is the local current Ward identity (see Figure~\ref{fig:int-linking}).

\vskip4pt
Integrating both sides of~\eqref{eq:local_ward_diff} over a three-surface $\Sigma$ with boundary $\partial \Sigma = S$ that is disjoint from $C$ and using Stokes' theorem for the exact terms gives
\begin{equation}
\label{eq:JW2pt}
    \int_{S} \langle \star J^{e} \,W[C] \rangle = -\frac{\kappa}{2} \, (p\cdot K) \,\text{Int}(\Sigma,C) \langle W[C] \rangle.
\end{equation}
The integral of the current on the left-hand side is the charge~\eqref{eq:charges}, $Q^{(\zeta_e)}[S]$. Using $\text{Int}(\Sigma,C) = \text{Link}(S,C)$ gives the linking action of the charge on the  Wilson line\footnote{The most intuitive way to think about this is to assume the line operator sits along the time direction. Then the statement of linking is just the usual Gauss law on a Cauchy slice.}
\begin{equation} \label{eq:global_ward}
    \langle Q^{(\zeta_e)}[S] \,W[C] \rangle = -\frac{\kappa}{2} \, (p\cdot K) \,\text{Link}(S,C)\, \langle W[C] \rangle.
\end{equation}
Using $x^\nu = b^\nu+ \tau p^\nu$ for the coordinates of the Wilson line, the measured charges become
\begin{equation} \label{eq:linking_charge}
    p\cdot K = a\cdot p - \frac12\, a_{\mu\nu}L^{\mu\nu}, \qquad L^{\mu\nu} = b^\mu p^\nu - b^\nu p^\mu,
\end{equation}
which are exactly the four-momentum and (orbital) angular momentum of the line, contracted with the parameters of the Killing vector. 

\vskip4pt
We have thus derived the action of Penrose charges on gravitational Wilson lines that they link with. These charges $Q^{(\zeta)}[S]$ are topological, meaning that they depend on $S$ only through its linking number with $C$, and they measure the Poincar\'e charges of the line---its four-momentum and angular momentum---through $p\cdot K$ in~\eqref{eq:linking_charge}. 
Note that~\eqref{eq:global_ward} only holds for Wilson lines without endpoints. However, in real-world scenarios we will be interested in coupling gravity to dynamical matter, which in general will allow the Wilson lines to end.
It will still be the case that these Wilson lines are charged defects in some low-energy EFT (as we explore in Section~\ref{sec: matter-gravity}), but they will be able to end on hard vertices. 
Wilson lines with endpoints are not gauge invariant, and their gauge transformation must be compensated by whatever the line ends on.
This will have the consequence  that the endpoints will give rise to contact terms in the Ward identities for observables. As we will see in Section~\ref{sec:soft-theorems} these contact terms lead to soft graviton theorems.\footnote{In contrast, theories where the biform symmetry is {\it exact} (so that Wilson lines cannot end) will have Adler zeroes, which expresses the decoupling of soft gravitons. An example of such a theory is pseudo-linear gravity, built from powers of the linearized Riemann tensor~\cite{Hinterbichler:2022agn,Benedetti:2023ipt,Wald:1986bj}.}

\vskip4pt
We can also use these charged operators to probe the phase of the theory. On the Euclidean cylinder of length $L$ we can consider a Wilson line around a closed loop
\be
 W[C] = \exp\left(
-\frac{\kappa m}{2}\int_0^L \rd T\, h_{00}(T,\vec 0)
\right)\,,
\ee
which corresponds to a massive particle at rest. We can compute the expectation value as\footnote{Here we used $\langle e^X\rangle = e^{\langle X^2\rangle/2}$ (in a Gaussian theory), along with the de Donder gauge propagator
\be
\langle h_{00}(T,\vec 0)\,
             h_{00}(T',\vec 0)\rangle
= \frac{1}{2L} \sum_{n} \int \frac{\rd^3k}{(2\pi)^3}\,
  \frac{e^{i\omega_n(T-T')}}
       {\omega_n^2 + k^2},
\ee
where the possible frequency modes are $\omega_n = 2\pi n/L$.
 }
\be
\begin{aligned}
\langle W[C] \rangle &=   \exp
\left(
\frac{\kappa^2 m^2}{8} \int_0^L\rd T\int_0^L\rd T' \langle h_{00}(T,\vec 0)h_{00}(T',\vec 0)\rangle
\right) \\
&= \exp\left(
\frac{\kappa^2 m^2 L}{16}\int\frac{\rd^3k}{(2\pi)^3}\frac{1}{k^2}
\right)\,.
\end{aligned}
\label{eq:perimeterlaw}
\ee
The log of this expectation value is proportional to the length of the Wilson line, indicating that we are in a broken phase~\cite{Gaiotto:2014kfa,Lake:2018dqm,Hofman:2018lfz}. The expectation value~\eqref{eq:perimeterlaw} is of course UV divergent. As explained in~\cite{Lake:2018dqm,Hofman:2018lfz}, in the broken phase it can be renormalized (by renormalizing $m$) to give a finite value. In particular, we can choose $\langle W_{\rm R}[C]\rangle = 1$.\footnote{In contrast, in a phase with area law scaling, the renormalized expectation value would vanish for large loops.}
Now, we consider the Ward identity~\eqref{eq:JW2pt}, with $S$ a sphere of radius $R$ that links with the curve $C$. The area of this sphere scales like $R^2$, so we must have
\be\label{eq:newotonian}
\langle J_e\, W_{\rm R}[C]\rangle \sim \frac{\kappa (p\cdot K)}{R^2}\,.
\ee
This power-law correlator between the current $J_e$ and the charged operator is another way to see that there must be a massless particle in the spectrum~\cite{Lake:2018dqm,Hofman:2018lfz}. This is of course the graviton, and is another way to see that the graviton is a Nambu--Goldstone mode.

\subsection{Mixed Anomaly}
\label{sec: mixed anomaly}

The electric and magnetic biform symmetries (for which the Weyl tensor and its dual are the on-shell currents) share a mixed 't Hooft anomaly~\cite{Hinterbichler:2022agn}. In a sense linear gravity is governed by this incompatibility between the electric and magnetic symmetries.
One presentation of this anomaly is that if we turn on a background gauge field for the electric biform shift~\eqref{eq:lhfsymm}, the magnetic current will necessarily fail to be conserved. We can see this by gauging the symmetry~\eqref{eq:lhfsymm} by coupling the graviton to a background gauge field $A_{\mu\nu\alpha\beta}$, which sources the Riemann tensor.
Under a gauge transformation, this source shifts as $\delta A_{\mu\nu\alpha\beta}=\partial_\mu \Lambda_{\nu\alpha\beta}+\cdots$, with $\Lambda_{\nu\alpha\beta}$ a mixed-symmetry gauge parameter.

\vskip4pt
A gauge-invariant version of the current~\eqref{eq:currentrepresentative} is
\be
{\cal J}_{\mu\nu\alpha\beta} = -\star {\cal R}\star{}_{\mu\nu \alpha\beta} \,,
\label{eq:gaugeimprovedsRs}
\ee
where ${\cal R}_{\mu\nu\alpha\beta}$ is a gauge-invariant completion of the Riemann tensor
\be
{\cal R}_{\mu\nu\alpha\beta} = R[h+A^T]_{\mu\nu\alpha\beta}+(\eta\wedge {\cal A}^T)_{\mu\nu\alpha\beta}\,,
\ee
where $A_{\mu\alpha} \equiv \eta^{\nu\beta}A_{\mu\nu\alpha\beta}$ and ${\cal A}_{\mu\alpha} \equiv \partial^\nu\partial^\beta \star A\star_{\mu\nu\alpha\beta}$. 
Both $A^T$ and ${\cal A}^T$ denote the traceless part of the tensor, and we have defined
\be
(\eta\wedge {\cal A}^T)_{\mu\nu\alpha\beta} \equiv  \eta_{\mu\alpha} {\cal A}_{(\nu\beta)_T}-\eta_{\mu\beta} {\cal A}_{(\nu\alpha)_T}-\eta_{\nu\alpha} {\cal A}_{(\mu\beta)_T}+\eta_{\nu\beta} {\cal A}_{(\mu\alpha)_T}\,.
\ee
In the presence of the background $A$ field, the Einstein equations read
\be
{\cal G}_{\mu\nu} \equiv G[h+A^T]_{\mu\nu} + {\cal A}_{\mu\nu} = 0\,.
\ee
The gauge-improved Riemann tensor is still exactly conserved on shell, but its antisymmetric derivative satisfies
\be
\partial_{[\rho}{\cal R}_{\mu\nu]\alpha\beta} = \partial_{[\rho}(\eta\wedge {\cal A}^T)_{\mu\nu]\alpha\beta}\,,
\label{eq:maganomaly}
\ee
off shell. This equation expresses the mixed anomaly between the electric and magnetic biform symmetries---turning on a background source for the electric current (the Riemann tensor) causes the magnetic current (the dual of Riemann) to fail to be conserved. This mixed anomaly fixes the form of the two-point function of the Riemann tensor and forces it to have a pole at $p^2 = 0$. This implies the presence of a gapless excitation in the spectrum---the massless linearized graviton~\cite{Hinterbichler:2022agn}.

\paragraph{Charge Commutator}~\\
We can also understand the consequences of this anomaly for the conserved charges~\eqref{eq:charges} by computing their commutator,
following~\cite{Else_2021,Thorngren:2023ple}. Roughly the idea is that gauging the electric biform symmetry introduces a coupling in the action
\be
S_{\rm int} = \int\rd^4 x\, A_{\mu\nu\alpha\beta}R^{\mu\nu\alpha\beta}\,.
\ee
We treat the gauge field as an external source, and choose its form to be (projected onto the symmetries of the Riemann tensor)
\be
A^{\mu\nu\alpha\beta}  = f(t) \delta(\Sigma_e^{\mu\nu}) \,(\star\zeta_e)^{\alpha\beta}\,,
\label{eq:Asource}
\ee
where $\Sigma_e$ is a codimension-two surface, and we choose $f(t)$ to smoothly turn on and off between $t=-\epsilon$ and  $t=\epsilon$. The effect of this coupling is to perturb the Hamiltonian by
\be
H_{\rm int} = - f(t)\, Q_e^{(\zeta)}(\Sigma_e)\,.
\ee

Imagine measuring $Q_m(\Sigma_m)$ in the presence of this electric charge at two times: one at $t_-< -\epsilon$ and one at $t_+ > \epsilon$. The change in the magnetic charge is given by linear response theory
\be
\Delta\langle Q_m^{(\zeta)}(t_+,\Sigma_m)\rangle = -i\int \rd t\,f(t)\,\langle [Q_e^{(\zeta)}(t,\Sigma_e),Q_m^{(\zeta)}(t_+,\Sigma_m)] \rangle\,.
\label{eq:linearresponsecharge}
\ee
We can compute this change in the magnetic charge by considering the anomaly~\eqref{eq:maganomaly}. After contracting with $(\star\zeta_m)^{\alpha\beta}$, the magnetic flux satisfies
\be
\partial_{[\rho}\star{\cal J}^{(\zeta_m)}_{\mu\nu]} = \partial_{[\rho}(\eta\wedge {\cal A}^T)_{\mu\nu]\alpha\beta}(\star\zeta_m)^{\alpha\beta}\,.
\ee
This equation expresses the change in magnetic flux in terms of the background gauge field $A$. Integrating over the cylinder $[t_-,t_+]\times \Sigma_m$ and using Stokes' theorem, we get two types of contributions: those involving integrations along $\Sigma_m$ at times $t_-$ and $t_+$, and those involving integrals along the tube $[t_-,t_+]\times \partial\Sigma_m$. The integrals along the spacelike surfaces at the initial and final times are precisely $\Delta Q_m(t_+) = Q_m(t_+)-Q_m(t_-)$, while the integral involving the boundary $\partial\Sigma_m$ 
is
\be
\Delta Q_m(t_+,\Sigma_m) = \frac{1}{2}\int_{[t_-,t_+]\times \partial\Sigma_m}\rd x^{\mu}\wedge\rd x^\nu \,R[\Delta h+A^T]_{\mu\nu\alpha\beta}(\star\zeta_m)^{\alpha\beta}\,.
\label{eq:deltaQm}
\ee
To evaluate this integral, we can use the identity
\be
R[s]_{\mu\nu\alpha\beta}(\star \zeta_m)^{\alpha\beta} = \partial_\mu \left[
    2(\star\zeta_m)^{\alpha\beta}\partial_\beta s_{\nu\alpha}
    + \frac{2}{3}\,
      \partial_\rho(\star\zeta_m)^{\rho\alpha} s_{\nu\alpha}
\right] - (\mu\leftrightarrow \nu)\,,
\label{eq:riemanns}
\ee
where $s_{\mu\nu}$ is any symmetric tensor (including the sum $\Delta h+A^T$). Since this expresses the Riemann tensor contracted with $\star\zeta_m$ as a total derivative, we can localize the integral in~\eqref{eq:deltaQm} to an integral along $\partial\Sigma_m$ at the final and initial times. The source $A$ vanishes there, so we just need to integrate the change in the metric $\Delta h$ around the loops. Since the metric perturbation is assumed to be zero at the initial time $h_{\mu\nu} = 0$, we need to integrate around the loop $\partial\Sigma_m(t_+)$.
If the loop $\partial\Sigma_m(t_+)$ intersects the electric surface, then it shifts the metric by $h_{\mu\nu}  = \partial_{(\mu} \xi_{\nu)}$ with
\be
\xi^\mu = -\frac{2}{3} \theta(s) \int \rd t f(t)\, \partial_\nu \zeta_e^{\nu\mu}\,,
\ee
where we have placed the electric surface at $s=0$.
We can then use the fact that the term in brackets in~\eqref{eq:riemanns} is itself a total derivative\footnote{Explicitly we have
$
2(\star\zeta_m)^{\alpha\beta}\partial_\beta \partial_{(\mu}\xi_{\alpha)}
    + \frac{2}{3}\,
      \partial_\rho(\star\zeta_m)^{\rho\alpha}\partial_{(\mu}\xi_{\alpha)} = \partial_\mu \left[
    (\star\zeta_m)^{\alpha\beta}\partial_\beta \xi_\alpha
    + \frac{2}{3}\,\partial_\rho(\star\zeta_m)^{\rho\alpha}\xi_\alpha 
    \right]$,
which allows us to write the surface integral in~\eqref{eq:deltaQm} as a line integral over its boundary. We then obtain a nonzero answer if this loop intersects the electric surface $\Sigma_e$. (Or equivalently if it links with the boundary curve $\partial\Sigma_e$.)} to write the change in the magnetic charge as
\be
\Delta Q_m(t_+,\Sigma_m) = \int \rd t f(t)\, {\rm Link}(\partial\Sigma_m,\partial\Sigma_e) \left[
\frac{2}{3}(\star\zeta_m)^{\mu\nu}
       \partial_\mu\partial_\rho\zeta_e^{\rho}{}_{\nu}
       - \frac{4}{9}\,
       \partial_\mu(\star\zeta_m)^{\mu\nu}
       \partial_\rho\zeta_e^{\rho}{}_{\nu}
\right]\,.
\ee
Combining this calculation with~\eqref{eq:linearresponsecharge} and using the parameterization of the electric and magnetic charges, we find
\be \label{eq:2.51}
[Q_e^{(\zeta)}(\Sigma_e),Q_m^{(\zeta)}(\Sigma_m)] = i \, {\rm Link}(\partial\Sigma_m,\partial\Sigma_e)  \left[
       \frac{1}{2}a_{\mu\nu}\epsilon^{\mu\nu\rho\sigma}b_{\rho\sigma}
       - \frac{1}{3}a_\mu\epsilon^{\mu\nu\rho\sigma}b_{\nu\rho\sigma}
   \right]\,,
\ee
which matches the commutator found in~\cite{Benedetti:2021lxj}. The linking in~\eqref{eq:2.51} is on a three-dimensional Cauchy slice, which is why two 1-surfaces can have non-zero linking.

\newpage
\section{Emergent Symmetries in Nonlinear Gravity}
\label{sec: matter-gravity}

The higher symmetries of linearized gravity are broken both by couplings to dynamical matter and by the nonlinear interactions present in Einstein gravity.\footnote{It is possible to introduce (higher-derivative) interactions built from contractions of the linearized Riemann tensor that preserve the symmetries discussed in Section~\ref{sec: review}~\cite{Hinterbichler:2022agn, Benedetti:2023ipt}. Though this is an interacting theory of a massless spin-2 field, it is not Einstein gravity~\cite{Wald:1986bj}.} One perspective on this is that matter (or the graviton itself) carries stress energy, and so is charged under the generalized symmetries. The Wilson lines of the theory can therefore end on these charged operators, breaking the symmetry.
However, all the couplings that break the higher symmetries of the linear theory are irrelevant in the technical sense, so it is clear that these symmetries must somehow emerge in the infrared of nonlinear gravity. Here we wish to make this emergence precise in the interactions of soft gravitons. 

\vskip4pt
To understand the emergence of higher symmetries in gravity, we follow the philosophy of~\cite{Berean-Dutcher:2025ohp,Tizzano:2026rgr}. By considering appropriate kinematic regimes, we derive an effective field theory description of the dynamics that makes the symmetries of soft gravitons manifest and shows that the objects charged under them are gravitational Wilson lines that describe the trajectories of particles.
There are two kinematic regimes of interest: that of heavy (or energetic) particles coupled to gravity, and the self-interactions of soft gravitons with highly boosted hard gravitons.
In Section~\ref{sec:soft-theorems} we will use this perspective to (re)derive soft theorems for the scattering of gravitons.

\subsection{Warm-up: A Heavy Point Particle}

As an illustration of how the symmetries of linearized gravity can emerge even in an interacting theory, it is useful to consider the dynamics of a point particle coupled to gravity.
Specifically, we consider the action
\be
S = \frac{M_{\rm Pl}^2}{2}\int\rd^4 x\sqrt{-g}R - m\int \rd\tau\,,
\ee
where $\tau$ is the proper time experienced by the (massive) particle. It is convenient to express the point particle action in terms of an affine parameterization
\be
S_{\rm pp} = - m\int\rd\lambda \sqrt{-g_{\mu\nu}
\frac{\rd x^\mu}{\rd\lambda}\frac{\rd x^\nu}{\rd\lambda}
}\,,
\ee
where $x^\mu(\lambda)$ labels the position of the particle as a function of the affine parameter $\lambda$. If we parameterize the metric as 
\be
g_{\mu\nu} = \eta_{\mu\nu}+\frac{2}{M_{\rm Pl}}h_{\mu\nu}\,,
\ee
then clearly both the terms nonlinear in $h$ inside the Einstein--Hilbert term and the interactions between $h$ and the worldline break the biform symmetries of the linear theory. However, we can see these symmetries reemerge by taking the limit
\be
M_{\rm Pl} \to \infty\,,\qquad\qquad m\to \infty\,,\qquad\qquad \frac{m}{M_{\rm Pl}} = {\rm fixed}\,.
\ee
All the self-interactions of the graviton are suppressed by powers of $M_{\rm Pl}$, so in this limit the Einstein--Hilbert action reduces to the linearized Fierz--Pauli action. 
\be
S_{\rm FP} = \int\rd^4 x\left(
 -\frac{1}{2}\partial_\lambda h_{\mu\nu} \partial^\lambda h^{\mu\nu}+\partial_\lambda h_{\mu\nu} \partial^\nu h^{\mu\lambda}-\partial_\mu h\partial_\nu h^{\mu\nu}+\half \partial_\mu h\partial^\mu h 
\right)\,.
\label{eq:FPaction}
\ee
Since we are also scaling the mass of the particle to infinity, it does not decouple (even though we are taking $G_{\rm N}\to 0$), and the point particle action takes the form
\be
S_{\rm pp} = -\int\rd \tau\left( m-\frac{m}{M_{\rm Pl}} \,h_{\mu\nu} u^\mu u^\nu\right)\,.
\label{eq:ppaction}
\ee
We have written things in terms of the particle's flat-space proper time $\rd\tau  = \rd\lambda \sqrt{-\eta_{\mu\nu}\frac{\rd x^\mu}{\rd\lambda}\frac{\rd x^\nu}{\rd\lambda}
}$, where $u^\mu$ is its four-velocity.
In the limit $m\gg 1$, the first term in~\eqref{eq:ppaction} governs the motion of the particle, which therefore moves along a straight line, undeflected by gravity
\be
x^\mu = x_0^\mu + u^\mu \tau \,,
\label{eq:xtraj}
\ee
with $u^\mu$ a constant. This is consistent with the fact that a linear coupling to a point particle is only invariant under linearized diffeomorphisms if the particle moves along a geodesic of the background metric (in this case flat space)~\cite{Feynman:1996kb}.

\vskip4pt
It is illuminating to evaluate the action on the on shell trajectory~\eqref{eq:xtraj}
\be
e^{iS_{\rm pp}[x,h]} =  e^{-im\tau}\, \exp\left(
i\frac{m}{M_{\rm Pl}}\int_0^\tau
\rd\tau'\,h_{\mu\nu} u^\mu u^\nu
\right)\,,
\label{eq:propagatormassive}
\ee
which is effectively the propagator for the particle.
This tells us that the effect of the coupling to $h_{\mu\nu}$ is to provide a phase shift of the propagating particle, where the additional phase is precisely a Wilson line connecting the points $x^\mu_0$ and $x^\mu(\tau)$
\be\label{eq:HBET-wilson-line}
W[x(\tau),x_0]  = \exp\left( i\frac{m}{M_{\rm Pl}}\int_0^\tau
\rd\tau'\,h_{\mu\nu}(x_0+\tau' u) u^\mu u^\nu
\right)\,.
\ee
This eikonal phase can be absorbed by redefining the particle's trajectory as
\be
X^\mu \equiv x^\mu - \frac{u^\mu}{M_{\rm Pl}} \int_0^\tau\rd\tau'\,h_{\alpha\beta} u^\alpha u^\beta\,.
\label{eq:Xdef}
\ee
With this redefinition the action takes the free form, with the gravitational coupling removed
\be
S_{\rm 0}[X] = -m\int\rd\lambda \sqrt{-\eta_{\mu\nu}\frac{\rd X^\mu}{\rd\lambda}\frac{\rd X^\nu}{\rd\lambda}}\,,
\ee
up to terms of order $m/M_{\rm Pl}^2$, which vanish in the limit we are taking.
In these variables, it is apparent that the combined linearized Einstein plus point particle action has the same symmetries described in Section~\ref{sec: review} in the limit of heavy undeflected particles.
In particular, we see that coupling to gravity is equivalent to dressing a particle propagating from $x_0$ to $x$ with a Wilson line that is charged
under the higher-form symmetries.
In order to make a connection to particle scattering, it will be useful to take a second-quantized perspective on this kinematic limit.

\begin{figure}[t]
\centering
\begin{tikzpicture}[scale=0.75,
  topLabel/.style={
    midway, above=2pt, xshift=0pt, font=\small, text=black},
  bottomLabel/.style={
    midway, below=2pt, xshift=0pt, font=\small, text=black},
  wline/.style={tubeGray, thick, double=white, double distance=1.2pt},
  graviton/.style={decorate, decoration={snake,
    amplitude=0.8mm, segment length=3mm, pre length=0.6mm},
    double, double distance=0.5pt, thin},
  arr/.style={decorate, decoration={markings,
    mark=at position #1 with {
      \arrow[tubeGray]{Stealth[length=2.75mm]}}}}
]

\coordinate (a0) at (0,-2);
\coordinate (a1) at (0.12,-0.8);
\coordinate (a2) at (-0.15,0.2);
\coordinate (a3) at (0.12,1);
\coordinate (a4) at (0.03,2);

\draw[graviton] (a1) -- ++(-15.26:1.25);
\draw[graviton] (a2) -- ++(167.2:1.25);
\draw[graviton] (a3) -- ++(19.98:1.25);

\draw[line width=1.2pt, tubeGray]
  (a0) -- (a1) -- (a2) -- (a3) -- (a4);

\node[left] at (-0.05,-1.5) {$m$};

\begin{scope}[xshift=5.2cm]

  \coordinate (w0) at (0,-2);
  \coordinate (w1) at (0,2);

  \draw[graviton] (0,0.2) -- ++(-9.73:2);

  \draw[wline] (w0) -- (w1);

  \node[anchor=north west, inner sep=0pt, xshift=5pt]
    at (w1) {$W[C]$};

\end{scope}

\begin{scope}[xshift=3.21cm]

  \draw[tubeGray, thick, -{Stealth[length=2.5mm]}]
    (-0.9,0) -- (0.9,0)
    node[topLabel] {$M_{\rm Pl}\to\infty$}
    node[bottomLabel] {$m/M_{\rm Pl}$ fixed};

\end{scope}

\path[arr=0.6] (a0) -- (a1);
\path[arr=0.75] (a3) -- (a4);
\path[arr=0.25] (w0) -- (w1);

\end{tikzpicture}
\caption{\small In the limit $M_{\rm Pl}\to\infty$ with $m/M_{\rm Pl}$ fixed, a heavy particle moves along a straight trajectory and couples to $h_{\mu\nu}$ only through the gravitational Wilson line $W[C]$~\eqref{eq:HBET-wilson-line}.}
\label{fig:worldline-to-wilson}
\end{figure}
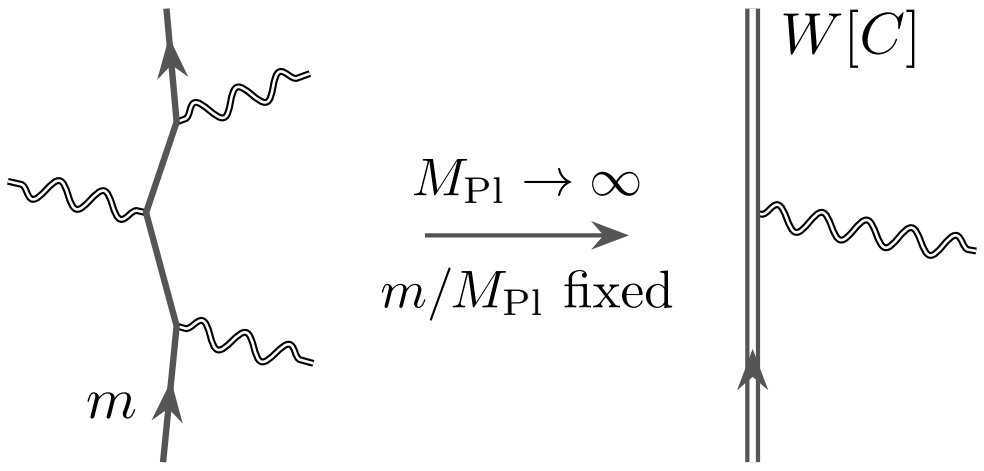

\subsection{Heavy Black Hole Effective Theory}

Next we consider the heavy particle limit in field theory.
This limit is of phenomenological interest. For example, it gives the leading description of a Schwarzschild black hole coupled to gravity~\cite{Goldberger:2004jt,Damgaard:2019lfh}.
The EFT in the kinematic limit we are interested in was first constructed in~\cite{Sundrum:2003jq} and repurposed for use in gravitational scattering in~\cite{Damgaard:2019lfh}. 
We briefly review this formalism in the spirit of the latter, and follow them in referring to this effective description as heavy black hole effective theory (HBET), in analogy with heavy quark effective theory (HQET)~\cite{Isgur:1989vq,Georgi:1990um}.

\vskip4pt
For concreteness we will consider a massive real scalar coupled to gravity, with action
\begin{equation}
S = \int\rd^4 x\sqrt{-g} \left( \frac{M_{\rm Pl}^2}{2}R - \frac{1}{2}g^{\mu\nu}\partial_\mu \phi\, \partial_\nu \phi - \frac{1}{2}m^2\phi^2\right)\,.
\end{equation}
We are interested in the limit where the $\phi$ particles are very heavy. We can therefore expand around their classical trajectory and derive an effective description.
Concretely, the heavy particle limit considers fluctuations about the mass shell $p^2 = -m^2$ with residual momentum~$|k| \ll 2m$. In this limit pair production is not possible, similar to HQET or non-relativistic field theory~\cite{Namjoo:2017nia}.
Indeed, in this regime, the momentum $p$ is non-relativistic and can be written 
\begin{equation}
    p^\mu = mv^\mu + k^\mu, \qquad\quad{\rm with}~~ \frac{|k|}{m} \ll 1\,.
\end{equation}
In order to integrate out hard fluctuations (which have energies of order~$2m$), we rewrite the real scalar in terms of complex fields charged under a ${\rm U}(1)$ particle number symmetry,
\begin{equation}
    \phi = \frac{1}{\sqrt{2m}} \left( e^{+imv\cdot x} \chi + e^{-imv\cdot x} \chi^* \right).
\end{equation}
We then substitute this change of variables into the action and neglect terms containing $e^{\pm 2imv\cdot x}$. 
These rapidly oscillating terms correspond to number-changing processes, which we wish to integrate out.
This leads to the action
\be
S = \int\rd^4 x\sqrt{-g}\left(
\frac{M_{\rm Pl}^2}{2}R +\frac{i}{2}(\chi^* v\cdot \partial \chi-\chi v\cdot \partial \chi^*) - \frac{m}{2}(1+g^{\mu\nu}v_\mu v_\nu)\,\chi^*\chi - \frac{1}{2m}g^{\mu\nu}\partial_\mu\chi^*\partial_\nu\chi
\right)\,,
\ee
where we have defined $v\cdot \partial \equiv g^{\mu\nu} v_\mu \partial_\nu$.
We now simultaneously take $M_{\rm Pl}\to\infty$ and consider the large mass limit by expanding in $|k|/m \ll 1$. To leading order the action becomes
\be
S = \int\rd^4 x\bigg(
{\cal L}_{\rm FP} +\chi^* \left[i v\cdot \partial +\frac{\kappa m}{2} h_{\mu\nu}v^\mu v^\nu\right]\chi
\bigg)\,  \, , 
\label{eq:hbet-leading}
\ee
where ${\cal L}_{\rm FP}$ is the Fierz--Pauli kinetic term of the graviton~\eqref{eq:FPaction} and now $v\cdot \partial \equiv \eta^{\mu\nu} v_\mu \partial_\nu$, with $\kappa = 2/M_{\rm Pl}$.

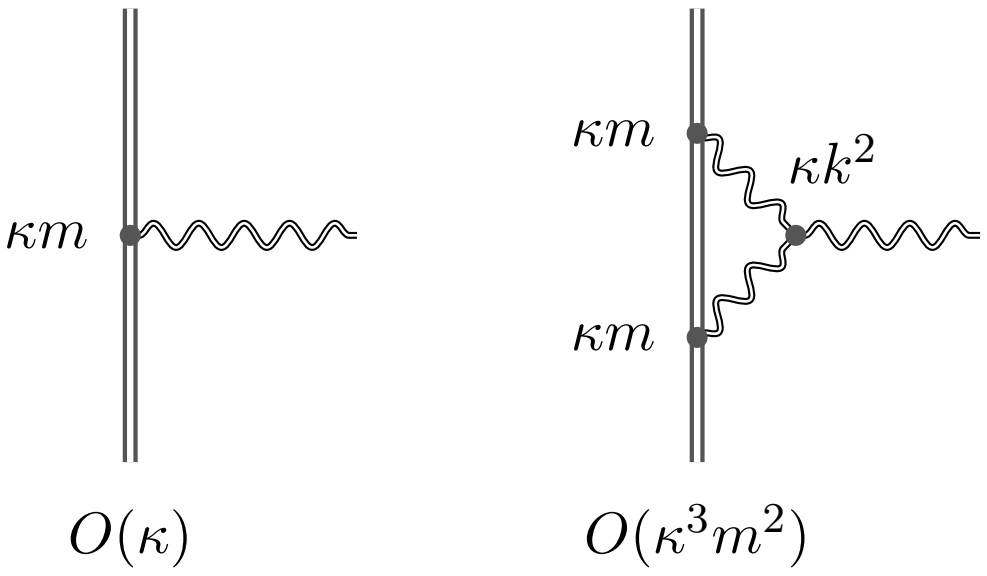
\begin{figure}[t]
\centering
\begin{tikzpicture}[scale=0.75, baseline=0pt,
  wline/.style={tubeGray, thick, double=white,
    double distance=1.2pt, -},
  graviton/.style={decorate, decoration={snake,
    amplitude=0.8mm, segment length=3mm, pre length=0.6mm},
    double, double distance=0.5pt, thin},
  internal/.style={graviton, decoration={
    pre length=0.3mm, post length=0.3mm}},
  vtx/.style={circle, fill=tubeGray, inner sep=1.4pt}
]

\begin{scope}

  \coordinate (c) at (0,0);

  \draw[graviton] (c) -- (2,0);

  \draw[wline] (0,-2) -- (0,2);

  \node[vtx] at (c) {};

  \node[left=4pt] at (c) {$\kappa m$};

  \node[anchor=base] at (0,-2.8) {$O(\kappa)$};

\end{scope}

\begin{scope}[xshift=5cm]

  \coordinate (v1) at (0,0.9);
  \coordinate (v2) at (0,-0.9);
  \coordinate (t) at (0.87,0);

  \draw[internal] (v1) -- (t);
  \draw[internal, decoration={mirror}] (v2) -- (t);

  \draw[graviton] (t) -- ++(1.625,0);

  \draw[wline] (0,-2) -- (0,2);

  \node[vtx] at (v1) {};
  \node[vtx] at (v2) {};
  \node[vtx] at (t) {};

  \node[left=4pt] at (v1) {$\kappa m$};
  \node[left=4pt] at (v2) {$\kappa m$};
  \node[above=6pt, xshift=7pt] at (t) {$\kappa k^2$};

  \node[anchor=base] at (0,-2.8) {$O(\kappa^3 m^2)$};

\end{scope}

\end{tikzpicture}
\caption{\small Soft graviton emission from a heavy particle (double line). {\it Left:} Direct emission from a single matter--graviton vertex, which is $O(\kappa)$. {\it Right:} Emission through the three-graviton vertex, which must connect to two matter--graviton vertices and is therefore higher order in $\kappa$.}
\label{fig:hbet-three-graviton}
\end{figure}

\vskip4pt
The action~\eqref{eq:hbet-leading} is the leading-power HBET effective action.
In writing it, we have truncated the gravitational sector to keep only the linearized gravity action, but have retained the cubic coupling between the graviton and the scalar $\chi$.
The astute reader may worry that this is inconsistent because the cubic graviton self-interaction that we have dropped is of the same order in $\kappa$ as the cubic coupling we have kept. 
However, this choice is consistent for the observables of interest, and in fact there are two sources of suppression.
First, at $O(\kappa)$ in matter--graviton amplitudes, such as the single soft emission that we study in Section~\ref{sec:soft-theorems}, any diagram involving a three-graviton vertex requires an additional matter--graviton vertex and therefore it enters at $O(\kappa^3)$. 
Another important feature of HBET is that the matter coupling scales as $\kappa m$ whereas the three-graviton vertex scales as $\kappa k^2$, so the latter is further suppressed in the heavy-mass limit (see Figure~\ref{fig:hbet-three-graviton}).
The cubic graviton coupling is of course critical when considering the scattering of soft gravitons off other gravitons. 
However, this corresponds to a different kinematic limit, and is instead described by Soft Collinear Effective Theory (SCET), which we discuss in Section~\ref{sec: scet}.

\vskip4pt
The leading coupling that appears in~\eqref{eq:hbet-leading} involves a single graviton and two massive scalars. This is superficially similar to the coupling between quarks and gluons in HQET, and so it is natural to search for a field redefinition that removes this interaction and absorbs it into the scalar field itself. In particular, we define
\begin{equation}
    \chi(x) = W[C] \tilde{\chi}(x) 
    = \exp\left( i \frac{\kappa m}{2} \int_{-\infty}^0 \rd s \ v^\mu v^\nu h_{\mu\nu} (x + sv) \right) \tilde{\chi}(x)\,,
    \label{eq:wilsonredef}
\end{equation}
which dresses the scalar $\tilde\chi$ with a gravitational Wilson line $W[C]$ extending from the point $x$ off to infinity. Making this field redefinition in the action removes the gravitational coupling\footnote{In passing between~\eqref{eq:hbet-leading} and~\eqref{eq:hbet-leading2} it is convenient to use the identity
\be
v\cdot \partial \int_{-\infty}^0 \rd s \, f(x + vs) = f(x)\,,
\ee
when $f(-\infty) = 0$ (as we are assuming in the case of interest). Note that this implies that the operator $\int_{-\infty}^0 \rd s \equiv (v\cdot\partial)^{-1}$ is the (formal) inverse of the worldline derivative $v\cdot\partial$.
}
\be
S_{\rm HBET} = \int\rd^4 x\bigg({\cal L}_{\rm FP}+
\tilde\chi^* i v\cdot\partial\tilde\chi
\bigg)\,,
\label{eq:hbet-leading2}
\ee
up to terms suppressed by powers of $m^{-1}$ or $\kappa$, much like the point particle case.
Note that we have dropped a boundary term at $s\to-\infty$. This is valid assuming that the interaction is adiabatically switched off in the far past.\footnote{This is the same prescription that produces the $i0^+$ in the eikonal propagators of Section~\ref{sec:soft-theorems}.}

\paragraph{Linearized Diffeomorphism Invariance}~\\
Since we are effectively linearizing gravity by taking the $M_{\rm Pl}\to\infty$ limit, it is useful to see how linear diffeomorphisms act on the HBET fields. Explicitly under an infinitesimal diffeomorphism $\delta x^\mu  = \kappa \xi^\mu$ the graviton shifts in the expected way  $\delta_\xi  h_{\mu\nu} =  2\partial_{(\mu}\xi_{\nu)}$
and the scalar transforms as
\be
    \delta_\xi\chi(x) =  \kappa im\,v\cdot\xi \, \chi  + \kappa \xi\cdot\partial\chi \,.
    \label{eq:HBETdiff}
\ee
This transformation for $\chi$  is derived by using the transformation of the full theory field $\phi(x) \mapsto \phi(x + \kappa\xi) = \phi + \kappa \xi^\mu\partial_\mu\phi$ and then expanding in powers of $1/m$. Since $\partial \sim k$, the second term in $\delta \chi$ is suppressed by $k/m$ so that to leading order in the heavy mass counting we have $\delta_\xi\chi = \kappa i m v\cdot \xi \chi$. Notice that this is exactly the leading transformation of the Wilson line in~\eqref{eq:wilsonredef}, which explains why it can cancel the transformation of $\chi$, leaving behind a gauge-invariant field and Lagrangian.

\paragraph{Emergent Biform Symmetry}~\\
Since the redefinition~\eqref{eq:wilsonredef} removes the coupling between the graviton and $\tilde\chi$ in~\eqref{eq:hbet-leading2}, this leading-order action is manifestly invariant under the biform symmetries of linearized gravity discussed in Section~\ref{sec: review}, which act as 
\begin{equation}
    \tilde{\chi} \mapsto \tilde{\chi} \,, \qquad\qquad\quad h_{\mu\nu} \mapsto h_{\mu\nu} + b_{\mu\nu}\,,
\end{equation} 
with $b_{\mu\nu}$ satisfying the flatness condition that the Riemann tensor built from it vanishes. (In particular we are interested in shifts of the form~\eqref{eq:lhfsymm}.)
This is manifest at leading order from~\eqref{eq:hbet-leading2}, but this symmetry is actually present to all orders in $k/m$ at leading order in $M_{\rm Pl}\to\infty$, much like HQET~\cite{Berean-Dutcher:2025ohp}.
This is because the couplings of the scalar to gravity at higher order can be written in terms of the linearized Riemann tensor and $(v\cdot \partial)^{-1}$, which are gauge and biform shift invariant. In the gauge $ v^\mu h_{\mu\nu} = 0$ we can write the graviton field as
\begin{equation} \label{eq:C.2}
    h_{\mu\nu}(x) = - (v\cdot\partial)^{-2} v^\alpha v^\beta R_{\mu\alpha\nu\beta}(x)\,,
\end{equation}
so that the HBET action to subleading order in $1/m$ is given by\footnote{The subtlety in deriving this is that we should perform the field redefinition~\eqref{eq:wilsonredef} with $\tilde \chi$ evaluated at the point $x+\kappa\xi$, with  $\xi_\mu(x) = (v\cdot\partial)^{-1}v^\alpha h_{\mu\alpha}(x) - \frac{1}{2}\partial_\mu (v\cdot\partial)^{-2} v^{\alpha}v^\beta h_{\alpha\beta}$. The purpose of this additional diffeomorphism is to keep us in the gauge $v^\mu h_{\mu\nu} = 0$ at subleading order in $1/m$.
}
\begin{align}
S_{\rm HBET}
= &\int \rd^4 x\, \bigg(
    i \tilde\chi^* v^\mu \partial_\mu \tilde\chi
      - \frac{1}{2m}
    \bigl(\eta^{\mu\nu} + v^\mu v^\nu\bigr)
    \partial_\mu \tilde\chi^* \partial_\nu \tilde\chi
\\\nonumber
& - \frac{1}{m M_{\rm Pl}}
    \left[
      \frac{v^\alpha v^\beta}{(v \cdot \partial)^2}
      R_{\mu\alpha\nu\beta}[h]
    \right]
    \partial^\mu \tilde\chi^* \partial^\nu \tilde\chi
    + \frac{1}{4m M_{\rm Pl}}
    \left[
      \frac{\Box\, v^\alpha v^\beta}{(v \cdot \partial)^2}
      R_{\alpha\beta}[h]
    \right]
    |\tilde\chi|^2+\cdots
\bigg),
\end{align}
which is indeed expressed in terms of the Riemann tensor.
(Note also that this is consistent with the idea that HBET is the double copy of HQET~\cite{Haddad:2020tvs} and that the HQET action can be written using only $F_{\mu\nu}$ or integrals of $F_{\mu\nu}$ \cite{Berean-Dutcher:2025ohp}.)

\vskip4pt
The field redefinition~\eqref{eq:wilsonredef} allows us to introduce Wilson lines into the theory, which are the extended objects that can carry charge under higher-form symmetries. These symmetries emerge in the IR because the EFT at leading order in $\kappa$ can be written entirely in terms of gauge-invariant building blocks. Note that this is true starting from  nonlinear Einstein gravity coupled to matter.

\subsection{Soft Collinear Effective Theory for Gravity}
\label{sec: scet}

Importantly, Einstein gravity is nonlinear. So, we need to consider the self-interactions of the graviton.
The full Einstein--Hilbert cubic vertex for the graviton does not preserve the symmetries of Section~\ref{sec: review}. However, the symmetry is effectively restored in the interaction of soft gravitons with hard gravitons in a scattering process. This can be made precise in the gravitational analogue of Soft Collinear Effective Theory~\cite{Bauer:2000ew,Bauer:2001yt}, which was constructed in~\cite{Beneke:2012xa,Okui:2017all,Beneke:2021aip,Beneke:2022pue}.
The SCET description gives a systematic way to describe the coupling of soft gravitons to highly boosted particles, which will also allow us to consider soft gravitons coupling to more energetic massless matter fields.

\vskip4pt
We want to describe the coupling of (ultra)soft gravitons, with energy $q$, to energetic particles, with energy $Q$. The small parameter in the theory is the ratio of these two energy scales\footnote{The power-counting parameter is properly defined as the ratio between the transverse and lightcone momenta of collinear particles, $\lambda \sim p_\perp/Q$. The expression~\eqref{eq:3.24} is just the statement that the ultrasoft gravitons have momentum $q^\mu \sim \lambda^2 Q$.}
\be \label{eq:3.24}
\lambda^2 = \frac{q}{Q} \ll 1\,.
\ee
The EFT expansion is then organized in terms of $\lambda$ at a fixed order in the gravitational coupling $\kappa$. If the masses of particles are also small compared to the hard scale $m \ll Q$, then the particles can be approximated as massless.

\vskip4pt
As a minimal example that captures the details of interest, we consider Einstein gravity coupled to a massless scalar field
\be
S = \int\rd^4x\sqrt{-g}\left(
\frac{M_{\rm Pl}^2}{2} R-\frac{1}{2}(\partial\phi)^2
\right)\,.
\ee
We want to consider a scattering process in this theory involving $n$ particles, which can be either matter or gravitons. In order to simplify the kinematics, for each particle we introduce a pair of lightlike vectors $n_a^\mu = (1,\hat{\boldsymbol{n}}_a)$ and $\bar n_a^\mu = (1,-\hat{\boldsymbol{n}}_a)$, which satisfy $n_a\cdot \bar n_a = -2$. The momentum of particle $a$ points along $\bar n_a$ so that in lightcone coordinates we have
\be
p^\mu = ( n_a\cdot p, \bar n_a\cdot p, p_\perp)\,,
\ee
where $p_\perp$ is the momentum transverse to the lightcone.

\paragraph{Power Counting}~\\
Next we want to decompose the kinematics into  regions that exhibit different scalings of these various momentum components. Ultimately these different regions will be matched by different fields in the EFT.
Concretely, we separate the momentum modes into three regions of interest\footnote{This can be computed using, for example, the method of regions~\cite{Beneke:1997zp}.}
\begin{equation}\label{eq:scet-modes}
\begin{aligned}
    &\text{Collinear:} & ~~~p &\sim Q\,(1,\lambda^2,\lambda), & ~~~p^2&\sim \lambda^2 Q^2,\\
    &\text{Soft:}          & p &\sim Q\,(\lambda,\lambda,\lambda), & p^2&\sim \lambda^2 Q^2,\\
    &\text{Ultrasoft:}     & p &\sim Q\,(\lambda^2,\lambda^2,\lambda^2), & p^2&\sim \lambda^4 Q^2.
\end{aligned}
\end{equation}
There is a collinear sector for each hard direction, which describes the energetic particle together with radiation nearly parallel to it. The soft and ultrasoft sectors have a homogeneous scaling of all the components.

\vskip4pt
We now want to understand what fields will be present in the EFT and how they couple.
We will be interested in scattering processes involving gravitons with $q\sim\lambda^2 Q$ which are ultrasoft in this terminology. 
The emission of ultrasoft gravitons keeps collinear particles at collinear virtuality, which we can check by computing $(p_a+q)^2 = 2p_a\cdot q \simeq -(n_a\cdot p_a)(\bar n_a\cdot q) \sim \lambda^2 Q^2$, which has the collinear scaling.
Merely soft gravitons do not couple to collinear particles because this would require intermediate states to be off shell by
$2p_a\cdot q\sim\lambda Q^2$, which only scales as $\lambda$. These processes are therefore hard and should be absorbed into matching coefficients.
This means that the correct SCET of interest for gravity involves collinear and ultrasoft modes that differ in their virtuality and do not share a mass shell ($\lambda^2$ and $\lambda^4$ respectively). This is known in the QCD literature as $\text{SCET}_{\rm I}$~\cite{Bauer:2002aj}.\footnote{In the position-space formulation
of~\cite{Beneke:2012xa,Beneke:2021aip} the $p^2 \sim \lambda^4 Q^2$ modes which we call ultrasoft are called ``soft''.}

\vskip4pt
The effective Lagrangian can therefore be written in terms of two sets of fields for both the scalar and the graviton---one for the ultrasoft sector and one for the collinear sector (we introduce a collinear field for each momentum direction). We denote a collinear field with momentum mostly along the $\bar{n}_a$-direction as $\phi^{a}$ ($h_{\mu\nu}^{a}$ for a graviton). We denote the ultrasoft particles by $\phi^{\rm us}$ and $h^{\rm us}_{\mu\nu}$ respectively.
We can understand how these fields couple by power counting. 
We organize the power counting by fixing the free action of each of the sectors to be leading order $O(\lambda^0)$, e.g.,
\be
S_\phi = \int\rd^4 x \left(-\frac{1}{2}(\partial\phi^{a/{\rm us}})^2\right)\,,
\ee
and similarly for the graviton. In order to extract the scaling of the field, we need to account for the different scaling of derivatives and the volume element for collinear and ultrasoft fields. For collinear fields, derivatives scale exactly like the corresponding collinear momentum, and volume scales like $\rd^4 x\sim \lambda^{-4}$ (both in units of $Q$). In contrast, for ultrasoft fields we have $\partial\sim \lambda^2$ and $\rd^4x\sim \lambda^{-8}$. This then implies the following scalings for the fields
\be
    \phi^a \sim \lambda, \qquad\qquad \phi^{\rm us}\sim\lambda^2,\qquad\qquad h^{\rm us}_{\mu\nu}\sim\lambda^2 .
    \label{eq:SCETpowercounting}
\ee
Each of these fields has mass dimension one, with size set by $Q$, and scales with the power-counting parameter in the EFT as in~\eqref{eq:SCETpowercounting}.

\vskip4pt
The next goal is to understand how these fields couple. We are particularly interested in the coupling between ultrasoft gravitons and other fields. The cubic interaction between collinear particles and ultrasoft gravitons is leading power
\be
    \kappa\int{\rm d}^4x\; h^{\rm us}_{\mu\nu}\,\partial^\mu\phi^a\,\partial^\nu\phi^a
    \;\sim\; (\kappa Q)\,\lambda^{-4}\cdot\lambda^2\cdot\lambda^{2} \;=\; (\kappa Q)\,\lambda^0 ,
\ee
and similarly for collinear gravitons. In contrast, the couplings of ultrasoft gravitons to ultrasoft fields (including ultrasoft gravitons) are power suppressed
\be
\begin{aligned}
    \kappa\int{\rm d}^4x\; h^{\rm us}_{\mu\nu}\,\partial^\mu\phi^{\rm us}\,\partial^\nu\phi^{\rm us}
    \;&\sim\;(\kappa Q)\,\lambda^{2},\\
    \kappa\int{\rm d}^4x\; h^{\rm us}\,\partial h^{\rm us}\,\partial h^{\rm us}
    \;&\sim\;(\kappa Q)\,\lambda^{2}.
\end{aligned}
\ee
Physically, the point is that gravity couples to the energy flowing through a vertex, which is $Q$ for a collinear-ultrasoft vertex, but $\lambda^2Q$ for a purely ultrasoft vertex.\footnote{Note that this is different from gauge theories where the ultrasoft gauge field {\it does} couple to ultrasoft fields at leading order. For example,
\be
e\int\rd^4x \,A^{\rm us}\phi^{\rm us}\partial\phi^{\rm us} \sim e \lambda^0\,.
\label{eq:usQED}
\ee
The physics of this is that the gauge field couples to charge, which is independent of the kinematic energy carried by the particles, in contrast to gravity.
}

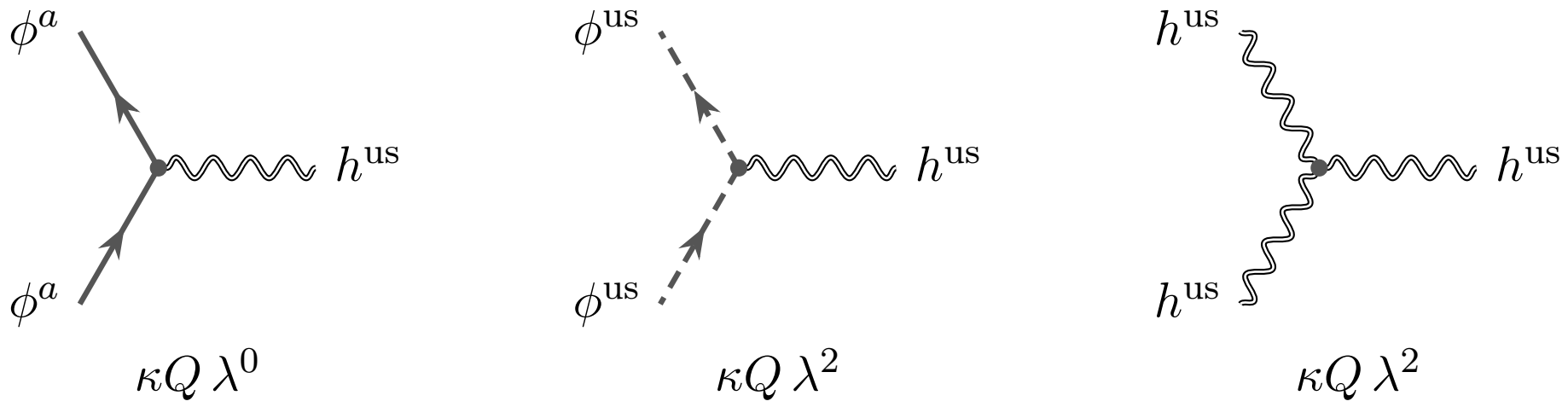
\begin{figure}[t]
\centering
\begin{tikzpicture}[scale=0.75,
  scalar/.style={tubeGray, line width=1.2pt},
  usScalar/.style={scalar, dash pattern=on 4.1pt off 2.5pt},
  graviton/.style={thin, line join=round,
    double=white, double distance=0.5pt},
  flow/.style={decorate, decoration={markings,
    mark=at position 0.57 with {
      \arrow[tubeGray]{Stealth[length=2.5mm]}}}},
  vtx/.style={circle, fill=tubeGray,
    inner sep=0pt, minimum size=3.8pt},
  field/.style={inner sep=0pt,
    text height=1.6ex, text depth=0.4ex}
]

\def\legLength{1.625}

\def\waveStart{0.085}
\def\waveHeight{0.10667}
\pgfmathsetmacro{\quarterWave}{(\legLength-\waveStart)/16}

\def\gravitonLeg#1#2{%
  \draw[graviton,rotate=#1,yscale=#2]
    (0,0) -- (\waveStart,0)
    .. controls +(\quarterWave*0.45,0)
            and +(-\quarterWave*0.45,0)
    .. ++(\quarterWave,\waveHeight)
    foreach \j in {1,...,3} {
      cos ++(\quarterWave,-\waveHeight)
      sin ++(\quarterWave,-\waveHeight)
      cos ++(\quarterWave, \waveHeight)
      sin ++(\quarterWave, \waveHeight)
    }
    cos ++(\quarterWave,-\waveHeight)
    sin ++(\quarterWave,-\waveHeight)
    .. controls +(\quarterWave*0.45,0)
            and +(-\quarterWave*0.45,0)
    .. (\legLength,0);
}

\begin{scope}

  \draw[scalar] (240:\legLength) -- (0,0) -- (120:\legLength);
  \gravitonLeg{0}{1}

  \node[vtx] at (0,0) {};

  \node[field,left=4pt] at (120:\legLength) {$\phi^a$};
  \node[field,left=4pt] at (240:\legLength) {$\phi^a$};
  \node[field,right=4pt] at (0:\legLength) {$h^{\rm us}$};

  \node[anchor=base] at ({\legLength/4},-2.3)
    {$\kappa Q\,\lambda^0$};

  \path[flow] (240:\legLength) -- (0,0);
  \path[flow] (0,0) -- (120:\legLength);

\end{scope}

\begin{scope}[xshift=6cm]

  \draw[usScalar] (0,0) -- (120:\legLength);
  \draw[usScalar] (0,0) -- (240:\legLength);
  \gravitonLeg{0}{1}

  \node[vtx] at (0,0) {};

  \node[field,left=4pt] at (120:\legLength) {$\phi^{\rm us}$};
  \node[field,left=4pt] at (240:\legLength) {$\phi^{\rm us}$};
  \node[field,right=4pt] at (0:\legLength) {$h^{\rm us}$};

  \node[anchor=base] at ({\legLength/4},-2.3)
    {$\kappa Q\,\lambda^2$};

  \path[flow] (240:\legLength) -- (0,0);
  \path[flow] (0,0) -- (120:\legLength);

\end{scope}

\begin{scope}[xshift=12cm]

  \gravitonLeg{120}{1}
  \gravitonLeg{240}{-1}
  \gravitonLeg{0}{1}

  \node[vtx] at (0,0) {};

  \node[field,left=4pt] at (120:\legLength) {$h^{\rm us}$};
  \node[field,left=4pt] at (240:\legLength) {$h^{\rm us}$};
  \node[field,right=4pt] at (0:\legLength) {$h^{\rm us}$};

  \node[anchor=base] at ({\legLength/4},-2.3)
    {$\kappa Q\,\lambda^2$};

\end{scope}

\end{tikzpicture}
\caption{\small Scaling of interactions of ultrasoft gravitons in gravitational
$\text{SCET}_{\rm I}$. {\it Left:} The coupling to a collinear scalar. {\it Middle:} The coupling to ultrasoft matter. {\it Right:} Ultrasoft
graviton self-coupling. In gauge theories the analogues of the middle and right interactions are of the same order as the leftmost interaction involving collinear and ultrasoft particles.}
\label{fig:scet-power-counting}
\end{figure}

\paragraph{Effective Action}~\\
Now that we know how fields couple at leading order, we can construct the effective action, which consists of kinetic terms for the collinear and ultrasoft graviton and scalar, along with cubic interactions between the graviton and the collinear particles
\be
S_{\rm SCET} = S_{\rm FP}[h^{\rm us}]+S_{\rm FP}[h^a]+S_2[\phi^{\rm us}]+S_2[\phi^a]+ S_{\rm int}[h^{\rm us},h^a,\phi^a]\,.
\ee
Here we are suppressing the sum over the different collinear sectors, $a$.
The kinetic terms are the usual Fierz--Pauli action for the graviton:
\be
S_{\rm FP}[h] = -\int\rd^4 x\frac{1}{2}h^{\mu\nu}G_{\mu\nu}\,,
\ee
and the canonical kinetic term for the scalar.
For the collinear scalars, it is convenient to decompose this action in lightcone coordinates
\be
S_2[\phi^a] =  \int\rd^4x \left(\frac12\,(n_a\cdot\partial\phi^a)\,(\bar n_a\cdot\partial\phi^a)
    - \frac12\,\partial_\perp\phi^a\cdot\partial_\perp\phi^a\right)\,.
\ee
The interactions consist of cubic couplings between the ultrasoft gravitons and the collinear scalar and collinear gravitons:
\be
\begin{aligned}
{\cal L}_{\rm int}[h^{\rm us},\phi^a] &= \frac{\kappa}{8}\,h^{\rm us}_{\mu\nu}(x_{a}^-)\,\bar{n}_a^\mu \bar{n}_a^\nu ~ (n_a\cdot\partial \, \phi^a)^2 ,\\
{\cal L}_{\rm int}[h^{\rm us},h^a] &= \frac{\kappa}{8}\,h^{\rm us}_{\mu\nu}(x_{a}^-)\,\bar{n}_a^\mu \bar{n}_a^\nu \left[ (n_a\cdot\partial\, h^{a}_{\alpha\beta})(n_a\cdot\partial\, h^{a\,\alpha\beta}) - (n_a\cdot\partial \,h^{a})^2 \right].
\end{aligned}
\label{eq:ultrasoftcubic}
\ee
The position $x_{a}^-{}^\mu \equiv -(n_a\cdot x)\,\bar n_a^\mu/2$ is the location along the $a^{\rm th}$ collinear direction at which the ultrasoft graviton is evaluated (this is the usual multipole expansion of soft emission). We have also defined the trace of the collinear graviton $h^a\equiv \eta^{\mu\nu}h_{\mu\nu}^a$, and have written the interaction in collinear lightcone gauge where $n_a^\mu h_{\mu\nu}^a = 0$, for simplicity~\cite{Beneke:2012xa}.

\vskip4pt
We can remove the cubic couplings~\eqref{eq:ultrasoftcubic} as before by performing a field redefinition that extracts a Wilson line from the collinear fields as~\cite{Bauer:2001yt,Beneke:2012xa}
\be
\phi^a = Y_a\,\tilde\phi^a\,,\qquad\qquad\quad h_{\mu\nu}^a = Y_a\,\tilde h_{\mu\nu}^a\,.
\label{eq:scetcollinearredef}
\ee
In order for this redefinition to remove the coupling, we need~\cite{Bauer:2001yt,Beneke:2012xa}
\begin{equation}\label{eq:BPS}
    \bar n_a\cdot D\; Y_a = Y_a\;\bar n_a\cdot\partial ,
    \qquad {\rm with}\qquad
    \bar n_a\cdot D \equiv \bar n_a\cdot\partial + \frac{\kappa}{4}\,
    h^{\rm us}_{\alpha\beta}(x_{a}^-)\bar n_a^\alpha\bar n_a^\beta\; n_a\cdot\partial ,
\end{equation}
which is solved by the line operator
\begin{equation}\label{eq:Y-def}
    Y_a^{\rm out / in}(x) = \exp\left(\mp\frac{i\kappa}{4}\,\mathcal P_a\int_0^{\infty}\!{\rm d}s\;
    \bar n_a^\mu \bar n_a^\nu\, h^{\rm us}_{\mu\nu}(x_{a}^-\pm\bar n_a s)\right),
\end{equation}
with $+$ sign for ``out'' and $-$ sign for ``in'' (the choice is fixed by whether particle $a$ is outgoing or incoming). Here $\mathcal P_a\equiv i\,n_a\cdot\partial$ is the momentum operator in the $a$-collinear direction.
The line $Y_a^{\rm in}$, running from $-\infty$, has the same form as the Wilson line in the HBET case~\eqref{eq:wilsonredef}, but with $\kappa m/2 \to \kappa\,\mathcal P_a/4$. This reflects the fact that the ultrasoft gravitons couple to the energy carried by the collinear particles. The important consequence of this is that $Y_a$ is a translation operator: it shifts the collinear fields along $n_a$ by an amount that depends on $n_a \cdot x$. This is exactly an ultrasoft diffeomorphism, as required by the equivalence principle. 
Consequently, we see that~\eqref{eq:wilsonredef} and~\eqref{eq:Y-def} are fundamentally the same Wilson line, just evaluated on different momenta (either timelike or nearly null). 

\vskip4pt
For our purposes, the most interesting feature of the redefinition~\eqref{eq:scetcollinearredef} is that it removes the couplings to ultrasoft gravitons so that the leading-power action is just free:
\be
S_{\rm SCET}[h^{\rm us},\phi^{\rm us},\tilde h^a, \tilde \phi^a] = S_{\rm FP}[h^{\rm us}]+S_{\rm FP}[\tilde h^a]+S_2[\phi^{\rm us}]+S_2[\tilde\phi^a]\,,
\label{eq:freeSCET}
\ee
and the interactions with gravity have been shuffled into the Wilson line factors trailed by the collinear particles. 
As a consequence of this decoupling, the leading-order action is invariant under the linearized gravity biform symmetries of Section~\ref{sec: review}.

\paragraph{Linearized Diffeomorphisms}~\\
It is useful to understand how the diffeomorphism invariance of nonlinear GR reduces to linearized diffeomorphisms at leading order in SCET. We consider a coordinate transformation $x^\mu\mapsto x^\mu+\kappa \xi^\mu_{\rm us}$, where $\xi_{\rm us}$ is a diffeomorphism parameter chosen to shift the ultrasoft graviton. That is, it has scaling $\partial \xi_{\rm us} \sim \lambda^2\xi_{\rm us}$. Under this, the fields shift as
\be
\begin{aligned}
    \delta h^{\rm us}_{\mu\nu} & =  2\partial_{(\mu}\xi^{\rm us}_{\nu)} \,,\\
    \delta\phi^a &= \kappa\, \xi^{\mu}_{\rm us}\partial_\mu\phi^a\,.
\end{aligned}
\ee
In lightcone coordinates, the collinear fields shift as
\begin{equation}
    \xi^{\rm us}\cdot\partial\,\phi^a = -\frac12\,(\bar n_a\cdot\xi^{\rm us})\,n_a\cdot\partial\,\phi^a - \frac12\,(n_a\cdot\xi^{\rm us})\,\bar n_a\cdot\partial\,\phi^a + \xi^{\rm us}_\perp\cdot\partial_\perp\phi^a .
    \label{eq:usdiff}
\end{equation}
The various components scale as
$(n_a\cdot\partial,\,\bar n_a\cdot\partial,\,\partial_\perp)\phi^a\sim(1,\lambda^2,\lambda)\,\phi^a$, which implies that the second and third terms in~\eqref{eq:usdiff} are suppressed relative to the first. At leading order in $\lambda$ the field transforms as
\be
\label{eq:scet-diffeo-phi}
\delta\phi^a = -\frac{\kappa}{2}\,(\bar n_a\cdot\xi^{\rm us})\, n_a\cdot\partial\,\phi^a\,.
\ee
This takes a more familiar form in Fourier space
\be
\delta\phi^a = i\kappa\,p_a\cdot\xi^{\rm us}\,\phi^a\,,
\ee
which is the same as the HBET diffeomorphism~\eqref{eq:HBETdiff}, but with the momentum $mv\mapsto p_a$. This transformation is canceled by the Wilson line~\eqref{eq:Y-def}.
The component of the ultrasoft metric entering $Y_a$ transforms as
\begin{equation}
    \delta h^{\rm us}_{\bar n_a\bar n_a}(x_{a}^-+\bar n_a s) = 2\,\frac{{\rm d}}{{\rm d}s}\,(\bar n_a\cdot\xi^{\rm us})(x_{a}^-+\bar n_a s) \,,
\end{equation}
a total derivative. Since $\xi^{\rm us}\to 0$ at infinity, only the endpoint of the semi-infinite line contributes:
\be
Y_a \mapsto \left(1 - \frac{\kappa}{2}\,(\bar n_a\cdot\xi^{\rm us})(x_{a}^-)\; n_a\cdot\partial\right) Y_a \,.
\ee
Comparing with~\eqref{eq:scet-diffeo-phi}, we see that the collinear field with the Wilson line removed does not transform under linearized diffeomorphisms, $\tilde\phi^a\mapsto\tilde\phi^a$. (The same is true of the rescaled collinear graviton.)
Just as in the heavy-particle case, the gauge variation is carried entirely by the endpoint of the Wilson line, which is compensated by the hard vertex.

\paragraph{Emergent Symmetries}~\\
The fact that the interactions between the ultrasoft graviton and collinear particles can be removed by a redefinition involving the Wilson line~\eqref{eq:Y-def} implies that the leading-order action is 
invariant under the biform shift of the ultrasoft graviton:\footnote{As before, it is invariant under any shift of the form $\delta h_{\mu\nu} = b_{\mu\nu}$ that satisfies the flatness condition.}
\be
 \ h^{\rm us}_{\mu\nu} \mapsto h^{\rm us}_{\mu\nu} + 2\partial^\alpha\Lambda_{\alpha(\mu\nu)} - \eta_{\mu\nu}\partial^\alpha\Lambda_{\alpha\beta}{}^{\beta},
\ee
where the rescaled collinear fields do not transform. Similar to HBET, the theory effectively linearizes at leading order, and the biform symmetry emerges in the ultrasoft sector.
The operators charged under the symmetries are the semi-infinite Wilson lines $Y_a$, which end on the hard vertex. The Ward identities satisfied by these operators lead precisely to Weinberg's soft graviton theorem, as we will see in Section~\ref{sec:soft-theorems}.

\vskip4pt
There is an interesting novelty of the emergent higher symmetries in gravitational SCET, as compared to gauge theories.
As is discussed in~\cite{Tizzano:2026rgr}, in the QED/QCD case, the one-form symmetry is emergent in the restricted sector that describes interactions of collinear matter with ultrasoft photons/gluons. This restriction is needed because the interactions of ultrasoft gauge fields with ultrasoft matter are leading order, e.g.,~\eqref{eq:usQED}.
 This means that in the gauge field case, dynamical ultrasoft matter breaks the one-form symmetry and can in principle spoil the consequences. For example, this suggests there can be corrections to Weinberg's soft theorem, which was shown to be  the case in~\cite{Ma:2023gir}, where the soft photon factor at $O(q^{-1})$ gets a correction at $O(\alpha^3)$ due to a web of soft and collinear loops which end up contributing at $O(\lambda^0)$.
 In contrast, in the gravity case, the emergence of the symmetries is exact, because the interactions between the ultrasoft gravitons and ultrasoft matter are suppressed. As a consequence, it should not be possible to correct Weinberg's soft graviton theorem at any order in perturbation theory (which is consistent with our intuition from the equivalence principle).\footnote{See also \cite{Beneke:2021umj}.}

\newpage
\section{Soft Theorems}\label{sec:soft-theorems}

We would now like to understand the implications of the symmetries of low-energy gravitons for observables, following the general logic of~\cite{Berean-Dutcher:2025ohp,Tizzano:2026rgr}.
The ultimate consequences are of course known---soft graviton theorems~\cite{Weinberg:1965nx,Gross:1968in,Jackiw:1968zza,White:2011yy,Cachazo:2014fwa,Bern:2014vva}---but it will be illuminating to see them arise as Ward identities of the symmetry for which the graviton is a Goldstone.

\begin{figure}
    \centering
\scalebox{0.9}{%
\begin{tikzpicture}[
  wline/.style={tubeGray, thick, double=white,
    double distance=0.5pt},
  graviton/.style={thin, double=white, double distance=0.5pt,
    decorate, decoration={snake,
      amplitude=0.8mm, segment length=3mm,
      pre length=0.6mm}},
  arr/.style={decorate, decoration={markings,
    mark=at position #1 with {
      \arrow[tubeGray]{Stealth[length=2.5mm]}}}},
  hard/.style={draw=black, fill=tubeGray!9, line width=0.8pt},
  lab/.style={font=\small, inner sep=1.5pt}
]

\def\fanAngle{35}

\foreach \offset/\radiusH in {0/0,5.8/0.65}{
  \begin{scope}[xshift=\offset cm]

    \draw[graviton, decoration={mirror}]
      ({90-\fanAngle}:1.75)
      -- ++(18:1.3)
      node[lab,right=2pt] {$h(q)$};

    \foreach \i in {-1,0,1}{
      \pgfmathsetmacro{\ang}{90-\i*\fanAngle}
      \pgfmathsetmacro{\reach}{2.1/sin(\ang)}

      \draw[wline] (\ang:\radiusH) -- (\ang:\reach);
      \draw[wline] (-\ang:\radiusH) -- (-\ang:\reach);
    }

    \node[lab] at ({2.1*tan(\fanAngle)},2.4) {$p_1$};
    \node[lab] at (90:2.4) {$p_2$};
    \node[lab] at ({2.6*tan(\fanAngle)},-1.9) {$p_n$};

    \foreach \axisAngle in {90,270}{
      \foreach \deltaAngle in {-5,0,5}{
        \fill[black]
          ({\axisAngle+\fanAngle/2+\deltaAngle}:1.9)
          circle (0.65pt);
      }
    }

    \ifdim\radiusH pt=0pt

      \fill[black] (0,0) circle (2.9pt);

      \node[lab,anchor=west] at (0.24,0) {$O_H$};
      \node[lab] at (-1.07,0) {$b_a=0$};

    \else

      \draw[hard] (0,0) circle (\radiusH);

      \node[lab] at (0,0) {$O_H$};

      \node[lab,right=3.6pt,yshift=0.8pt]
        at ({90-\fanAngle}:\radiusH) {$b_1$};

      \node[lab,right=1.35pt,yshift=4.8pt]
        at (90:\radiusH) {$b_2$};

      \node[lab,right=3.6pt,yshift=-0.8pt]
        at ({\fanAngle-90}:\radiusH) {$b_n$};

    \fi

    \foreach \i in {-1,0,1}{
      \pgfmathsetmacro{\ang}{90-\i*\fanAngle}

      \ifdim\radiusH pt>0pt
        \fill[tubeGray] (\ang:\radiusH) circle (1.9pt);
        \fill[tubeGray] (-\ang:\radiusH) circle (1.9pt);
      \fi

      \path[arr=0.69] (0,0) -- (\ang:2.1);

      \path[arr=0.43] (-\ang:2.1) -- (0,0);
    }

  \end{scope}
}

\path (-2.9,0);

\end{tikzpicture}%
}
    \caption{\small Scattering of soft gravitons is captured by correlations between Wilson line operators in HBET/SCET.
 {\it Left:} At leading order the hard interaction $O_H$ is point-like and all lines emanate from the same point. {\it Right:} At subleading order, the hard scattering happens in an extended spacetime region, and the Wilson lines end on it at the points $b_a$, which are conjugate to the hard momenta: $\hat b_a^\mu=i\eta_a\partial^\mu_{p_a}$.}
\label{fig:scattering_event}
\end{figure}
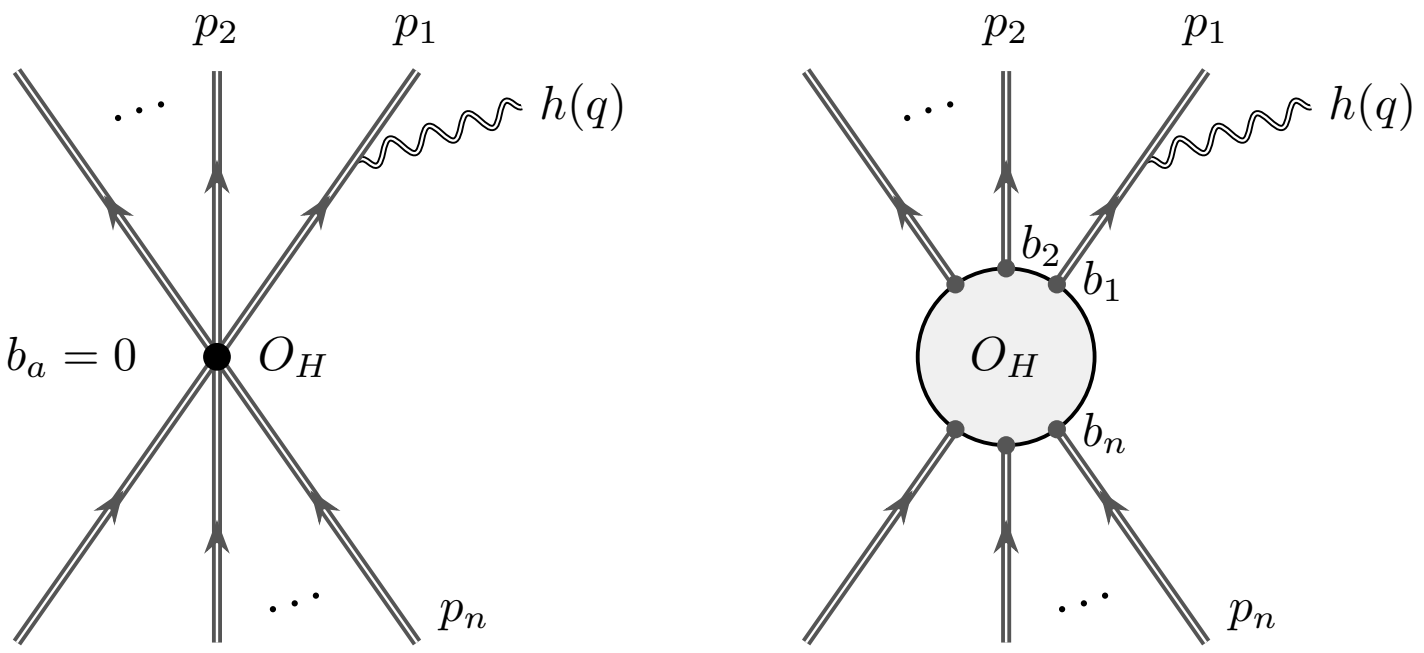

\vskip4pt
The relevant kinematic regime involves incoming and outgoing particles carrying large energy. The interactions between these particles take place in a relatively small spacetime region, after which the particles travel out to infinity, and are only weakly affected by gravity.
In fact, as we saw in Section~\ref{sec: matter-gravity}, in the EFT describing this situation we can remove the coupling to gravity by dressing the hard particles with Wilson lines. Consequently, scattering amplitudes are approximately computed by correlation functions of Wilson lines~\cite{White:2011yy,Beneke:2012xa,Bonocore:2021qxh,Fernandes:2025cog,Berean-Dutcher:2025ohp,Tizzano:2026rgr}
\begin{equation}\label{eq:amp-wilson}
    i \mathcal{A}_n = \big\langle W_{1}[C_1] \cdots W_{n}[C_n]\, O_H \big\rangle \,.
\end{equation}
The $W_a$ are the Wilson lines associated to the (essentially free) propagation of the hard particles in the infrared---which are correlated because of the scattering process---while $O_H$ is an operator that captures the localized interactions of these particles. Effectively we can think of $O_H$ as setting up the initial conditions, which are obtained by matching to the UV. (See Figure~\ref{fig:scattering_event}.)

\vskip4pt
Correlators of Wilson lines are constrained by Ward identities of the generalized symmetries. 
The key difference compared to the linearized case of Section~\ref{sec:chargedops} is that the 
Wilson lines match onto the hard region, and hence have endpoints. 
This does not make the lines topologically trivial. They all meet at the hard region and so if a charge links any of the lines, it cannot be trivialized by slipping off the end. It instead measures the total energy of the scattering process.

\subsection{Energy-Momentum Conservation at Endpoints}

The emission or absorption of soft gravitons can in principle alter the trajectories of the hard particles. We saw in Section~\ref{sec:chargedops} that this does not happen for infinite Wilson lines. Here, however, the endpoints can shift due to the soft gravitons, and must be compensated by the hard stress tensor, leading to constraints on its structure.

\vskip4pt
We are interested in a scattering process involving $n$ particles.
A particle with four-momentum $p_a^\mu$ that leaves (or arrives at) the hard region at the point $x^\mu = b_a^\mu$ moves along the trajectory
\be
y_a^\mu(s) = b_a^\mu+p_a^\mu\,s\,,
\label{eq:particletrajectories}
\ee
where for an incoming particle ($\eta_a = -1$) the parameter $s\in(-\infty,0]$, and for an outgoing particle ($\eta_a = +1$) we have $s\in[0,\infty)$.
For a massive particle with four-velocity $v_a^{\mu} = p_a^{\mu}/m_a$, we can write $s=\tau/m_a$, with $\tau$ the proper time.
For the (almost) null particles of SCET, $s$ is an affine parameter and the same expressions hold with $p_a^2\to 0$.

\vskip4pt
These Wilson lines are semi-infinite; they end on or emerge from the hard scattering region. At leading order, this hard region can be taken to be a point, while at subleading order it has finite extent so that not all the $b_a^\mu$ are equal.
Nothing in the derivation of~\eqref{eq:schwinger_dyson} relied on the detailed properties of the Wilson lines, so we can immediately adapt it to~\eqref{eq:amp-wilson}:
\begin{equation} \label{eq:schwinger_dyson_scattering}
  \big\langle G^{\mu\nu}(x) \prod_a W_a\, O_H \big\rangle
  =\frac{\kappa}{2}\, T_{\text{total}}^{\mu\nu}(x)\,\big\langle \prod_a W_a\, O_H\big\rangle \,.
\end{equation}
The energy-momentum tensor has two contributions: a hard piece, and a component from the Wilson lines, $T_{\text{total}}^{\mu\nu} = T^{\mu\nu} + T_{\text{hard}}^{\mu\nu}$, where $T^{\mu\nu}$ is the energy-momentum tensor of the Wilson lines.
For particles moving along the trajectories defined by~\eqref{eq:particletrajectories}, which we denote $C_a$, the product of Wilson lines can be written as
\begin{equation}
    \prod_{a=1}^n W_{a} 
    = \exp\left(\frac{i\kappa}{2}\int {\rm d}^4x\, h_{\mu\nu}(x)\,T^{\mu\nu}(x)\right)\,,
\end{equation}
where the stress tensor of the lines is
\begin{equation}
    T^{\mu\nu}(x) = \sum_{a=1}^n \int_{C_a} {\rm d}s \, p_{a}^{\mu}p_{a}^\nu \, \delta^{(4)}\big(x- y_a(s)\big)\,.
\end{equation}
The Fourier transform of this expression is illuminating.
Writing $\tilde T^{\mu\nu}(q)\equiv\int {\rm d}^4x\, e^{-iq\cdot x}\,T^{\mu\nu}(x)$ and representing the position as $b_a^\mu = i\eta_a\partial_{p_a}^\mu$, the stress tensor for each particle becomes the operator
\begin{equation}
\label{eq:fourierTmunu}
    \tilde T_a^{\mu\nu}(q) = -i\,\eta_a\,\frac{p_a^{\mu}p_a^{\nu}}{q\cdot p_a - i\eta_a 0^+}\; e^{\eta_a\, q\cdot \partial_{p_a}} \,.
\end{equation}
At leading order as $q\to 0$, this is local, and corresponds to setting $b_a^\mu = 0$. At subleading orders, however, the soft-momentum dependence is contained in the translation operator that shifts $p_a \mapsto p_a+\eta_a q$, which is exactly the momentum carried away by the soft graviton.

\vskip4pt
Energy-momentum conservation implies that on shell
\begin{equation} \label{eq:div_ward}
  \partial_\mu\big\langle G^{\mu\nu}(x) \prod_a W_a\, O_H \big\rangle
  =\frac{\kappa}{2}\, \partial_\mu T_{\text{total}}^{\mu\nu}(x)\,\big\langle \prod_a W_a\, O_H\big\rangle=0.
\end{equation}
Using~\eqref{eq:amp-wilson} and~\eqref{eq:fourierTmunu}, we see that this conservation implies the identity (see also~\cite{Fernandes:2025cog})
\begin{equation}
    \left( \sum_{a=1}^n \eta_a\, p_a^\nu\, e^{\eta_a q\cdot \partial_{p_a}} + i\, q_\mu \tilde T_{\text{hard}}^{\mu\nu}(q) \right) \mathcal A_n = 0.
\end{equation}
This fixes part of the hard stress tensor, which we can see by Taylor expanding around $q=0$.\footnote{This is the case at tree level. Including loop corrections introduces $\log(q)$ corrections to $\tilde T_{\text{hard}}(0)$ at one loop and to $\partial_q^\alpha\tilde T_{\text{hard}}(0)$ at both one and two-loop order  that are themselves universal. These can be thought of as IR corrections causing the Wilson line trajectories to drift logarithmically~\cite{Bern:2014oka,He:2014bga,Laddha:2018myi,Sahoo:2018lxl}. Consequently the subleading and subsubleading soft factors are one-loop and two-loop exact, respectively.}
At leading order in $q$ (or when $b=0$), the first term vanishes by momentum conservation $\sum \eta_a p_a^\mu = 0$, which means that $q_\mu\tilde T_{\rm hard}^{\mu\nu}$ also vanishes at this order.
At subleading order, we have
\begin{equation}\label{eq:zeroth-Thard}
    q_\mu \left( \sum_{a=1}^n p_a^\nu\, \partial^\mu_{p_a} + i\,\tilde T_{\text{hard}}^{\mu\nu}(0) \right) \mathcal A_n = 0 \,.
\end{equation}
The symmetric part fixes $T_{\rm hard}$, while the antisymmetric part is angular momentum conservation
\begin{equation}\label{eq:angular-p-cons}
    \sum_{a=1}^n\, \hat{L}^{\mu\nu}_a \mathcal{A}_n(p_1,\ldots,p_n) = 0, \qquad \hat{L}_a^{\mu\nu} = p_a^\nu\partial^\mu_{p_a} - p_a^\mu\partial^\nu_{p_a} \,.
\end{equation}
Note that these constraints on the hard stress tensor source do not rely directly on gauge invariance or source conservation. We have derived them from the Schwinger--Dyson equations associated to the generalized symmetries.

\vskip4pt
The lesson we want to draw is that---as far as the soft expansion is concerned---the hard energy-momentum tensor has no independent information, and is only visible through the ends of the Wilson lines.
In particular, it is required to compensate the energy or angular momentum carried away by the soft graviton, because these are conserved quantities.
The fact that the hard stress tensor is fixed up to $O(q)$ is
precisely the reason for the universality of the soft theorems. 
Beyond this order, the hard stress tensor is not completely determined, and the universality stops~\cite{Elvang:2016qvq}.

\subsection{Soft Graviton Theorems}

We now want to understand the consequences of the generalized symmetries of the graviton for scattering amplitudes. Since the graviton nonlinearly realizes these symmetries, the consequences will be soft theorems.
We consider the Ward identity involving an insertion of the two-form electric current $J_{\mu\nu}^{e} = -\star R_{\mu\nu \alpha\beta} \star\zeta_e^{\alpha\beta}$.\footnote{Any other off-shell representative of the current differs from the current $J_{\mu\nu}^{(\zeta)}$ by terms that are linear in $G_{\mu\nu}$, which just contribute contact terms, leading to the same Ward identities.}
The analogue of~\eqref{eq:ward1} is
\begin{equation}\label{eq:Ward-source-main}
    \partial^\mu \big\langle J^{e}_{\mu\nu}(x) \prod_a W_a\, O_H\big\rangle = \frac{\kappa}{2}\, K^\beta\, T_{\text{total},\nu\beta}(x)\big\langle \prod_a W_a\, O_H\big\rangle\,,
\end{equation}
where $K_\mu$ is the Killing vector~\eqref{eq:electrickilling}. 
In Fourier space, the Killing vector becomes the differential operator $K^\beta(i\partial_q)=a^\beta+i\,a^{\beta\lambda}\partial_{q^\lambda}$, acting on everything to its right.
Note from~\eqref{eq:currentmatrix} that $J^{e}_{\mu\nu}$ produces a graviton from the vacuum. We can simplify this in correlators
by recalling that $\partial^\mu J^e_{\mu\nu} = K^\mu G_{\mu\nu}$, where $G_{\mu\nu}$ is the Fierz--Pauli kinetic operator. 
If we contract with a transverse-traceless polarization tensor in Fourier space: $\epsilon^{*\nu\sigma}\tilde G_{\nu\sigma}=q^2\,\epsilon^{*\nu\sigma}\tilde h_{\nu\sigma}$,  we can write the left-hand side of~\eqref{eq:Ward-source-main} as the contraction of $K^\nu$ with
\begin{equation}\label{eq:amputated}
    i\,\mathcal M_{\nu\sigma}(q)\equiv i\,\big\langle \tilde G_{\nu\sigma}(q)\prod_{a}W_a\,O_H\big\rangle \,.
\end{equation}
This is convenient because this effects LSZ reduction so that evaluating it on shell produces a scattering amplitude
$i\,\mathcal A_{n+h}(q)=\epsilon^{*\nu\sigma}\, i\,\mathcal M_{\nu\sigma}(q)\big|_{q^2=0}$. The net result is that the left-hand side of~\eqref{eq:Ward-source-main} contains a soft graviton.\footnote{Alternatively we can see this by integrating~\eqref{eq:Ward-source-main} over all space. We consider this perspective in Section~\ref{sec: celestial sphere}.}
After these manipulations, the Ward identity is
\begin{equation}\label{eq:soft-theorem-amputated}
K^\beta(i\partial_q)\Big[ i\,\mathcal M_{\nu\beta}(q)\Big]
    =\frac{i\kappa}{2}\,K^\beta(i\partial_q)\Big[\tilde T_{\text{total},\nu\beta}(q)\, i\mathcal A_n\Big].
\end{equation}
Different choices of $K$ lead to different soft theorems: translations contain no derivatives in $q$, producing the leading soft theorem, which effectively measures the momentum of the Wilson lines. Lorentz transformations, $K^\beta=i\,a^{\beta\lambda}\partial_{q^\lambda}$, have one derivative and give the subleading  theorem.

\paragraph{Leading Soft Theorem}~\\
The leading theorem is given by the current corresponding to translations. Stripping off the constant $a^{\beta}$ and contracting with the polarization tensor $\epsilon^{*\nu\sigma}$ yields
\begin{equation} \label{eq:constant-cky-soft}
    i\,\mathcal A_{n+h}(q)
=\frac{\kappa}{2}\sum_{a=1}^n\eta_a\,\frac{\epsilon^*_{\nu\sigma}\,p_a^\nu p_a^\sigma}{q\cdot p_a-i\eta_a0^+}\,e^{\eta_a\,q\cdot\partial_{p_a}}\,i\,\mathcal A_n
+\frac{i\kappa}{2}\,\epsilon^*_{\nu\sigma}\,\tilde T_{\text{hard}}^{\nu\sigma}(q)\, i\mathcal A_n .
\end{equation}
The hard part only generates analytic contributions in $q$, therefore at leading order as $q\to 0$, we obtain Weinberg's soft theorem
\begin{equation}
\label{eq:weinbergsoft}
    i\,\mathcal A_{n+h}(q)
=\frac{\kappa}{2}\sum_{a=1}^n\eta_a\,\frac{\epsilon^*_{\nu\sigma}\,p_a^\nu p_a^\sigma}{q\cdot p_a-i\eta_a0^+}\,i\,\mathcal A_n
+O(q^0).
\end{equation}
Here we see that this leading soft theorem is the Ward identity of the translation (or momentum/mass) generalized symmetry transformation.

\paragraph{Subleading Soft Theorem}~\\
At subleading order we can use $K^{\beta} = i\, a^{\beta \lambda} \partial_{q^\lambda}$, 
and write the amputated correlator as $\mathcal M_{\nu\beta}(q) = \mathcal M_{\nu\beta}^{(-1)}(q) + \mathcal M_{\nu\beta}^{(0)}(q) + O(q)$
(with  $\mathcal M^{(k)}$ of order $q^k$) to expand~\eqref{eq:soft-theorem-amputated} in $q$ as
\begin{equation}
i\,a^{\beta\lambda}\,\partial_{q^\lambda}\Big[i\,\mathcal M_{\nu\beta}^{(0)}(q)\Big]=i\,a^{\beta\lambda}\,\partial_{q^\lambda}\left[\frac{\kappa}{2} \sum_{a=1}^n \frac{p_{a\nu}\, p_{a\beta}\,(q\cdot\partial_{p_a})}{q\cdot p_a-i\eta_a0^+}\,i\mathcal A_n+\frac{i\kappa}{2}\,\tilde T_{\text{hard},\nu\beta}(0)\,i\mathcal A_n\right]\,.
\end{equation}
The zero-momentum hard stress tensor is determined by energy-momentum conservation at $O(q)$ via~\eqref{eq:zeroth-Thard} to be $\tilde T_{\text{hard}}^{\nu\beta}(0) = i \sum_{a=1}^n p_{a}^{(\beta}\, \partial_{p_a}^{\nu)}$, which yields
\begin{equation}
i\,a^{\beta\lambda}\,\partial_{q^\lambda}\Big[i\,\mathcal M_{\nu\beta}^{(0)}(q)\Big]=i a^{\beta\lambda}\,\partial_{q^\lambda}\left[\frac{\kappa}{2} \sum_{a=1}^n \left(\frac{p_{a\,\nu}\, p_{a\,\beta}\,(q\cdot\partial_{p_a})}{q\cdot p_a-i\eta_a0^+} - p_{a \,(\beta}\, \partial_{p_a\,\nu)}\right)i \mathcal A_n\right].
\end{equation}
We can integrate this equation using the leading soft theorem and angular momentum conservation to obtain
\begin{equation}
i\,\mathcal A^{(0)}_{n+h}(q)\equiv\epsilon^*_{\nu\sigma}\,i\,\mathcal M^{(0)\,\nu\sigma}(q)
=\frac{\kappa}{2}\sum_{a=1}^n\frac{\epsilon^*_{\nu\sigma}\,p_a^\sigma\,q_\rho\, \hat L_a^{\rho\nu}}{q\cdot p_a-i\eta_a0^+}\, i\,\mathcal A_n .
\end{equation}
This is the subleading soft graviton theorem of~\cite{Gross:1968in,Jackiw:1968zza,White:2011yy,Cachazo:2014fwa,Bern:2014vva}, here viewed as a Ward identity for the higher-form charge corresponding to a Lorentz CKY tensor contracted with the biform current.\footnote{For simplicity we have considered scalar hard particles. For spinning fields the angular momentum operator should include a transformation of the spin angular momentum as well.}

\vskip4pt
The leading and subleading soft graviton factors are conceptually the same as the leading soft photon theorem in that
they measure conserved charges: electric charge in the photon case and (angular) momentum in the graviton case.\footnote{\label{fn:photon_leading}This can be derived using the divergence of the QED Ward identity $\rd \star \langle J_e(x) \, W[C] \rangle = Q \, \delta^{(3)}(C) \langle W[C] \rangle,$ applied to scattering and expanded to $O(1)$ as in~\cite{Berean-Dutcher:2025ohp}.} The Ward identities are just the conservation conditions for these charges.
The gauge invariance of the soft factor also follows from conservation.

\paragraph{Subsubleading Soft Theorem}~\\
At subleading order the hard contribution $\tilde{T}^{\mu\nu}_{\text{hard}}(0)$ was fixed by~\eqref{eq:div_ward}. Expanding the same consistency condition to $O(q^2)$ fixes the first derivative of the hard vertex:
\begin{equation}
    q_\mu q_\alpha\, \partial_q^\alpha \tilde{T}^{\mu\nu}_{\text{hard}}(0)\, \mathcal{A}_n = \frac{i}{2}\sum_{a=1}^n \eta_a\, p_a^\nu\, (q\cdot\partial_{p_a})^2 \mathcal{A}_n \,.
\end{equation}
Using the Ward identities with a translation CKY and a Lorentz CKY, expanded to $O(q^2)$ and $O(q)$ respectively, one can obtain the subsubleading soft graviton factor\footnote{\label{fn:photon}Similarly, one can use the identity in Footnote~\ref{fn:photon_leading} expanded to $O(q)$ to get the subleading soft photon theorem, $$i\mathcal{A}^{(0)}_{n+\gamma(q,\epsilon)} = \sum_{a} Q_a e \frac{q_\mu \epsilon^*_\nu \hat L^{\mu\nu}_a}{p_a\cdot q}  \, i\mathcal{A}_n = \sum_{a} Q_ae \left[ \frac{p_a\cdot\epsilon^*}{p_a\cdot q}q\cdot\partial_a - \epsilon^*\cdot\partial_a\right] \, i\mathcal{A}_n \, .$$}
\begin{equation} \label{eq:subsubleading_graviton}
    i\mathcal{A}^{(1)}_{n+h}(q) = \frac{\kappa}{4}\sum_{a=1}^n \eta_a\, \frac{\epsilon^*_{\mu\nu}\, (q_\alpha \hat{L}^{\alpha\mu}_a)\, (q_\beta \hat{L}^{\beta\nu}_a)}{q\cdot p_a - i\eta_a 0^+} \, i\mathcal{A}_n \,.
\end{equation}
This soft theorem does not measure any new charge. It only depends on the angular momentum twice: once as the measured charge, and once as a kinematic factor. This is similar to what happens in the subleading photon factor where the soft factor is just fixed by the charge measured by the leading soft theorem: electric charges of the particles rather than a new quantum number.

\vskip4pt
One might be intrigued by the idea of generating new soft theorems by continuing to expand the Ward identities to higher order in $q$. This fails precisely at $O(q^2)$ and $O(q^3)$ in the photon and graviton cases, respectively, since there is no new condition implied by the Ward identity. Correspondingly the soft factors at these orders are not universal, but are separately gauge invariant.\footnote{Similar observations were also noted in~\cite{Beneke:2021umj} but from the perspective of emergent 0-form symmetries in the ultrasoft sector of SCET gravity. Note that what we call ultrasoft here corresponds to soft in~\cite{Beneke:2021umj}.}

\paragraph{Dual Gravitons and Dyons}~\\
Gravity also has magnetic-type charges which couple locally to the dual graviton: the NUT charge and the magnetic angular momentum.
For particles carrying a magnetic charge we can derive a soft dual graviton theorem, just like the soft dual photon theorem~\cite{Strominger:2015bla}
\begin{equation} \label{eq:dual_soft_thm}
i\,\mathcal A_{n+\tilde{h}}(q)=\frac{\kappa}{2}\sum_{a=1}^n\left(\eta_a\,\frac{\epsilon^*_{\nu\sigma}\,\tilde{p}_a^\nu \tilde{p}_a^\sigma}{q\cdot \tilde{p}_a-i\eta_a0^+}+\frac{\epsilon^*_{\nu\sigma}\,\tilde{p}_a^\sigma\,q_\rho\, \hat{\tilde{L}}_a^{\rho\nu}}{q\cdot \tilde{p}_a-i\eta_a0^+}\right) i\,\mathcal A_n+O(q),
\end{equation}
where $\epsilon_{\nu\sigma}^*$ is the polarization of the dual graviton, $\tilde{p}_\mu$ is the dual momentum, and $\hat{\tilde{L}}_a^{\mu\nu}$ the dual angular momentum operator.\footnote{For a massive
particle with four-velocity $u_a^\mu$, we write
$p_a^\mu=m_a u_a^\mu$ and $\tilde p_a^\mu=\tilde m_a u_a^\mu$, where
$\tilde m_a$ is the NUT charge.
For a massless magnetic source along the
null direction $n_a^\mu$, the four-momentum is
$p_a^\mu=E_a n_a^\mu$ and $\tilde p_a^\mu=\tilde E_a n_a^\mu$, where
$\tilde E_a$ is the dual energy.} 
 At first glance, it is slightly strange that the denominators depend on the dual momentum $\tilde{p}$ instead of the kinematic momentum $p$. However, using the explicit form of $\tilde{p}$ one recovers a propagator along a timelike trajectory $u^\mu$ or a null trajectory $n^\mu$ respectively.
Following the same procedure as in the electric case, one can derive conservation conditions for the magnetic variables (for example $\sum \eta_a\tilde p_a=0$). For a more detailed analysis of dyonic soft factors, see~\cite{Doran:2026bng,Godazgar:2019dkh}.

\vskip4pt
In four dimensions, the graviton and the dual graviton propagate the same degrees of freedom. A graviton state of momentum $q_\mu$ and polarization $\epsilon_{\mu\nu}$ is nothing but a dual graviton with the same momentum but with polarization given by $\tilde{\epsilon}_{\mu\nu} = \epsilon_{\mu\rho\alpha\beta}\, q^\rho k^\alpha \epsilon^{\beta}{}_{\nu}/(q\cdot k)$ for some reference null momentum $k$.\footnote{Physical quantities do not depend on $k$. In the helicity basis $\tilde{\epsilon}^{(h)}_{\mu\nu} = i \,\text{sign}(h) \epsilon_{\mu\nu}^{(h)}$ with $h = \pm2$.
}
Thus, in principle a gravitational dyon (carrying both electric and magnetic charges) would couple to both helicities at once and would obey the generalized soft theorem
\be
\begin{aligned}
\label{eq: saba_dyon_soft_thm}
i\,\mathcal A_{n+h}(q)=\frac{\kappa}{2}\sum_{a=1}^n\epsilon^*_{\nu\sigma}&\bigg[\eta_a\left(\frac{p_a^\nu p_a^\sigma}{q\cdot p_a-i\eta_a0^+} + i\,\text{sign}(h)\,\frac{\tilde{p}_a^\nu \tilde{p}_a^\sigma}{q\cdot \tilde{p}_a-i\eta_a0^+}\right)  \\
&+ q_\rho\left(\frac{p_a^\sigma\, \hat L_a^{\rho\nu}}{q\cdot p_a-i\eta_a0^+} + i\,\text{sign}(h)\,\frac{\tilde{p}_a^\sigma\, \hat{\tilde{L}}_a^{\rho\nu}}{q\cdot \tilde{p}_a-i\eta_a0^+} \right)\bigg] i\,\mathcal A_n+O(q),
\end{aligned}
\ee
with $h = \pm 2$ the helicity of the soft graviton.
The interesting feature of this expression is that the trajectory of the hard particle fixes the location of the poles, with a residue given by the conserved charges. Freely falling detectors far away from the scattering event can, in principle, measure the displacement memory given by the leading soft graviton theorem~\cite{Strominger:2014pwa}. If the source of the gravitational wave (or the asymptotic states) carries NUT charge, there will be an additional contribution to the memory with a polarization dual to that of the electric contribution.

\newpage
\section{From Biforms to BMS} \label{sec: celestial sphere}

In Section~\ref{sec: matter-gravity} we saw that the EFT describing the interaction of soft gravitons has emergent higher symmetries, and in Section~\ref{sec:soft-theorems} we used these symmetries to (re)derive soft theorems for graviton scattering. This discussion was based on an organization in terms of energy, where the theory of gravitons becomes effectively linear at sufficiently low energies.
Another perspective is to consider the dynamics of gravity and matter at long distances, where gravitational fields become weak, and the theory again effectively becomes linear.
In this latter setting, it is natural to consider the asymptotic symmetries of a spacetime~\cite{Bondi:1962px,Sachs:1962wk}, which again control the structure of soft graviton scattering~\cite{Strominger:2013jfa,He:2014laa,Strominger:2014pwa}.
These two viewpoints are obviously related, and here we wish to make the connection between them precise, in a similar spirit to the connection made between higher-form and asymptotic symmetries for QED and axion-Maxwell in~\cite{Hofman:2018lfz,Lake:2018dqm,Tizzano:2026rgr,Brennan:2026agt}.

\vskip4pt
Conceptually, the point is that given a conserved two-form current $J_{\mu\nu}$, we can construct an ordinary conserved current by contracting with a closed one-form: $j_\mu = \chi^\nu J_{\mu\nu}$. This current can naturally be integrated over a codimension-$1$ surface to produce a conserved charge:
\be
\label{eq:bulkcharges}
Q_\chi(\Sigma_3) = \int_{\Sigma_3}\,\chi\wedge \star J\,.
\ee
Since there is a function's worth of freedom in $\chi$, this produces a family of conserved charges, and choosing $\Sigma_3$ to lie along null infinity $\mathscr{I}$ leads to the BMS charges considered in~\cite{Strominger:2017zoo, Kol:2019nkc}.

\subsection{Charge Algebra} \label{sec:charge_alg}

Here we derive ordinary conserved charges from the higher-form charges of linearized gravity, and show how they produce asymptotic symmetry charges when evaluated at null infinity. Recall that an asymptotic symmetry charge admits a splitting $Q=Q_S +Q_H$ into soft and hard charges. Crucially, this construction only reproduces the linearized soft charges. Since asymptotic symmetry charges are defined on the celestial sphere---which is codimension two---a natural inclination is to take the higher-form charges~\eqref{eq:charges}---which are also defined on a codimension-two surface---and push the surface they are defined on to $\mathscr{I}$. However, this is not correct. We can understand this simply from the fact that there are not even the same number of these charges. The higher-form charges are labeled by conformal Killing--Yano tensors (of which there are a finite number), while the BMS charges are labeled by a function on the celestial sphere (and so there are an infinite number). 
The resolution is that it is important to be able to view the two-surface on which the charges are defined as the boundary of a three-surface. 

\paragraph{Codimension-one Charges}~\\
We take the conserved currents~\eqref{eq:currentoffshell}, $J^{(\zeta)}$ and a closed one-form $\chi$ and construct a closed three-form $\star j = (\star J^{(\zeta)})\wedge\chi$, corresponding to a conserved current $j$. Integrating, we can define a family of codimension-one charges
\be
Q_\chi^{(\zeta)}[\Sigma_3] = \int_{\Sigma_3}\,\star j\,.
\label{eq:BMS1}
\ee
We want to consider the situation where $\Sigma_3$ has a boundary and $\chi = \rd f$ is exact. Then, we will recover the BMS charges by sending $\partial\Sigma_3$ to $\mathscr{I}^+$.\footnote{Essentially the same construction with $\star j= \chi\wedge \star F$ was used in~\cite{Hofman:2018lfz,Tizzano:2026rgr,Brennan:2026agt} to obtain the asymptotic symmetry charges of QED~\cite{Strominger:2013lka,He:2014cra}.}

\vskip4pt
To evaluate the charges on $\mathscr{I}^+$, we use Bondi coordinates to write the metric near $r\to\infty$ as
\be
\begin{aligned} \label{eq:metric_bondi}
\rd s^2 ={}&
-\rd u^2-2\,\rd u\,\rd r+2r^2\gamma_{z\bar z}\,\rd z\,\rd\bar z
\\
&+\frac{2m_B}{r}\,\rd u^2
+rC_{zz}\,\rd z^2+rC_{\bar z\bar z}\,\rd\bar z^2+D^zC_{zz}\,\rd u\,\rd z
+D^{\bar z}C_{\bar z\bar z}\,\rd u\,\rd\bar z
\\
&+\frac{1}{r}
\left[
\frac{4}{3}\bigl(N_z+u\partial_zm_B\bigr)
-\frac{1}{4}\partial_z\!\left(C_{zz}C^{zz}\right)
\right]\rd u\,\rd z
+\mathrm{c.c.}+\cdots .
\end{aligned}
\ee
Here $u=t-r$ is the retarded time, $\gamma_{z\bar z} = 2/(1+z\bar z)^2$, and $D_A$ is the covariant derivative with respect to $\gamma$. The Bondi mass aspect, $m_B$, the Bondi shear, $C_{zz}$, and the Bondi angular momentum aspect, $N_z$, are all functions of $u,z,\bar z$. Since the biform symmetries emerge at leading order in $\kappa$ in the bulk, we want to evaluate the Bondi metric in terms of $g_{\mu\nu} = \eta_{\mu\nu}+\kappa h_{\mu\nu}$ at leading order in $\kappa$. Since $m_B$, $C_{zz}$, and $N_z$ all vanish in Minkowski space, they start at order $\kappa h$, so keeping things at leading order corresponds to dropping the $C^2$ terms in~\eqref{eq:metric_bondi}.

\vskip4pt
On shell, the charges~\eqref{eq:BMS1} are equivalent to
\be
Q_f^{(\zeta)}[\Sigma_3] = \int_{\Sigma_3}\rd(f\star J^{(\zeta)})\,.
\ee
Assuming that $\partial\Sigma_3 \cap \mathscr{I}^+ \simeq S^2$ at some fixed value of $u$, this can be written as
\begin{equation}
Q_f^{(\zeta)}=\lim_{r\to\infty}\int_{S^2}\rd z\wedge \rd\bar z\,
f(z,\bar z)\,\,R_{z\bar z\alpha\beta}(\star\zeta)^{\alpha\beta}
  .
 \label{eq:cky-cut-definition}
\end{equation}
The natural expectation is that choosing the electric CKYs will lead to electric supertranslation and superrotation charges, while the magnetic CKYs will lead to magnetic supertranslations. 
To see this, we define the four-vectors
\be
  \ell^\mu \equiv (1, \hat{x}^i(z,\bar z)) = \Big(1, \frac{z + \bar z}{1+ z\bar z}, \frac{i(\bar z - z)}{1+ z \bar z}, \frac{1- z\bar z}{1 + z\bar z}\Big)\,, \ \ \quad s^\mu_A = \partial_A \ell^\mu \, , \ \ A \in \{z\, ,\bar z\} \, ,
\ee
and $t^\mu = (1,0,0,0)$ so that a generic Cartesian position vector reads $
x^\mu=ut^\mu+r\ell^\mu$, with the radial and null dependence cleanly separated. The electric and magnetic CKYs of~\eqref{eq:electricCKY} and~\eqref{eq:magneticCKY} in Bondi coordinates then read:
\begin{equation}
\label{eq:CKY-Bondi}
\begin{alignedat}{2}
\zeta^e_{ur}
&= \tfrac12\big[(u+r)a_\ell-u a_t\big]
   -\tfrac14 u(u+2r)a_{t\ell},
&\quad
\zeta^m_{ur}
&= b_{t\ell},
\\[3pt]
\zeta^e_{uA}
&= \tfrac12 r(u+r)a_A-\tfrac14 u^2r\,a_{tA}
   -\tfrac12 r^2(u+r)a_{\ell A},
&\quad
\zeta^m_{uA}
&= r b_{tA}+r^2 b_{tA\ell},
\\[3pt]
\zeta^e_{rA}
&= \tfrac12 ur\,a_A-\tfrac12 u^2r\,a_{tA}
   +\tfrac14 u^2r\,a_{\ell A},
&\quad
\zeta^m_{rA}
&= r b_{\ell A}-ur b_{tA\ell},
\\[3pt]
\zeta^e_{AB}
&= \tfrac14 ur^2(u+2r)a_{AB},
&\quad
\zeta^m_{AB}
&= r^2 b_{AB}+ur^2 b_{ABt}+r^3 b_{AB\ell}\,,
\end{alignedat}
\end{equation}
where we have defined the quantities
\begin{equation}
    a_\ell{}^A=a_{\mu\nu}\ell^\mu s^{\nu A}, \quad a_t{}^A
=\gamma^{AB}a_{\mu\nu}t^\mu s_B^\nu, \quad b_\ell{}^A=b_{\mu\nu}\,\ell^\mu\,\gamma^{AB}\partial_B\ell^\nu,\quad b_t{}^A{}_\ell
=\gamma^{AB}b_{\mu\nu\rho}\,t^\mu s_B^\nu\ell^\rho \, .
\end{equation}
Making judicious choices of the parameters, we can reproduce the BMS soft charges. For example 
taking $a_\mu = 2 t_\mu/\kappa$ and $b_{0\mu\nu} = 0$, $b_{ijk} = \epsilon_{ijk}/\kappa$ yields\footnote{In deriving this, it is useful to note $(\star\zeta_e)^{z\bar z} = -i/(\kappa \gamma_{z\bar z}\, r)$, $(\star\zeta_m)^{ur}=-r/\kappa$ (with all other independent components zero) and $R_{z\bar zz\bar z} =-4r \gamma_{z\bar z}^2 m_B/\kappa+\cdots$ and $R_{z\bar z u r} = -i\gamma_{z\bar z}\epsilon^{AB}D_AD^CC_{BC}/(\kappa r)+\cdots$.}
\begin{equation}
\label{eq - supetranslation charge}
    \begin{aligned}
       Q^{(a)} =  Q_B&= \frac{8}{\kappa^2}\int_{S^2}\rd\Omega\,f(z,\bar z)\,m_B,\\
Q^{(b)} = Q_C&=\frac{2}{\kappa^2}\int_{S^2}\rd\Omega\,f(z,\bar z)
\epsilon^{AB}D_A D^C C_{BC}\,,
    \end{aligned}
\end{equation}
which are the linearized charges corresponding to the translation $a_\mu$ and the magnetic translation $b_{\mu\nu\rho}$.
These agree with the supertranslation charges known in the celestial holography literature~\cite{Strominger:2017zoo,Godazgar:2018qpq,Kol:2019nkc}, and reproduce the soft charges in the absence of matter. 
It is similarly possible to build  the linearized superrotation soft charges by suitably combining CKYs of all types---unlike translations and supertranslations, Lorentz transformations by themselves do not map onto superrotations at the boundary.

\paragraph{Algebra and Anomaly}~\\
We can compute the commutator of the BMS charges following a similar procedure to Section~\ref{sec: mixed anomaly}. We consider a family of spacelike Cauchy slices labeled by time coordinate $s$, $\Sigma_s$. We further assume that the smearing functions $\chi$ vanish sufficiently quickly that contributions from infinity can be dropped in integrals. We can then consider the correlation function $\partial^\mu\langle T\,J^{(\zeta)}_{\mu\nu} Q_{\tilde\chi}^{(\tilde\zeta)}[\Sigma_0]\rangle$. If we integrate suitably, the time ordering will produce the commutator of charges. In components
\begin{equation}
\big\langle\big[Q^{(\zeta)}_\chi,Q^{(\tilde \zeta)}_{\tilde\chi}\big]\big\rangle=\frac12\int_{\Sigma_0}\tilde\chi\wedge \rd x^\mu\wedge \rd x^\nu\,
 (\star\tilde\zeta)^{\alpha\beta}(x)
 \int_{V_\varepsilon}\rd^4y\,\chi_\sigma(y)
 \partial_\rho^y\big\langle T J^{(\zeta)\rho\sigma}(y) R_{\mu\nu\alpha\beta}(x)\big\rangle\,,
 \label{eq:chargecommutator}
\end{equation}
where $V_\varepsilon$ denotes the four-volume we integrate over, which is all of space between $-\varepsilon \leq s\leq \varepsilon$. We can evaluate the integrand in~\eqref{eq:chargecommutator} using the Ward identity that follows from varying the expectation value 
\be
\langle R_{\mu\nu\alpha\beta}(x)\rangle = \int{\cal D}h\,R_{\mu\nu\alpha\beta}(x)\,e^{iS_{\rm FP}[h]}\,,
\ee
under the biform shift in~\eqref{eq:lhfsymm}. This leads to the following identity
\be
        0 = R_{\mu\nu\alpha\beta}[\delta_{\Lambda}h(x)] + \expval{iR_{\mu\nu\alpha\beta}(x)\delta_{\Lambda}S_{\text{FP}}}\,.
\ee
We can simplify this using
\begin{align}
\delta_\Lambda S_{\rm FP} &=\int \rd^4y\,\Lambda_{\lambda\rho\sigma}
\bigl(\partial^\lambda R^{\rho\sigma}-\partial^\rho R^{\lambda\sigma}\bigr)\,,\\
\delta_\Lambda R_{\mu\nu\alpha\beta}(x) &= -\mathcal D^x_{{\mu\nu\alpha\beta},\xi\eta}\int \rd^4y\,\Lambda_{\lambda\rho\sigma}(y)
 \left(\Pi^{\xi\eta,\rho\sigma}\partial_y^\lambda
       -\Pi^{\xi\eta,\lambda\sigma}\partial_y^\rho\right)
 \delta^{(4)}(x-y)\,,
\end{align}
where we have used the fact that the variation of the graviton can be written as
$\delta_\Lambda h^{\xi\eta}=2\Pi^{\xi\eta,\rho\sigma}\partial^\lambda\Lambda_{\lambda(\rho\sigma)}$, and have defined the tensors
\begin{equation}\label{eq: operators}
    \begin{split}
\Pi^{\xi\eta,\lambda\sigma}
&\equiv\eta^{\xi(\lambda}\eta^{\sigma)\eta}
-\tfrac12\eta^{\xi\eta}\eta^{\lambda\sigma} \, , \\
\mathcal{D}_{\mu\nu\alpha\beta,\xi\eta}&\equiv\eta_{\xi(\mu}\eta_{\beta)\eta}\partial_\alpha\partial_\nu
 +\eta_{\xi(\nu}\eta_{\alpha)\eta}\partial_\beta\partial_\mu -\eta_{\xi(\nu}\eta_{\beta)\eta}\partial_\alpha\partial_\mu
 -\eta_{\xi(\mu}\eta_{\alpha)\eta}\partial_\beta\partial_\nu \,.
    \end{split}
\end{equation}
Putting this all together, we find the Ward identity (after integrating by parts)~\cite{Hinterbichler:2022agn}
\begin{equation}
\label{eq:biformwardid5}
\int \rd^4y\,\partial_y^\lambda\Lambda_{\lambda(\rho\sigma)}(y)
\left[
\big\langle R_{\mu\nu\alpha\beta}(x)R^{\rho\sigma}(y)\big\rangle
+i\mathcal D^x_{{\mu\nu\alpha\beta},\xi\eta}\Pi^{\xi\eta,\rho\sigma}
\delta^{(4)}(x-y)
\right]=0 \,.
\end{equation}
We can use this formula to simplify~\eqref{eq:chargecommutator} by noting that  $\partial^\lambda J_{\lambda\sigma}=G_{\sigma\delta}K^\delta$, with $K^\rho$ a Minkowski space Killing vector. Then, we can write~\eqref{eq:biformwardid5} in the equivalent form 
\begin{equation}
\big\langle R_{\mu\nu\alpha\beta}(x)G^{\lambda\sigma}(y)\big\rangle
 =-i\mathcal D^x_{\mu\nu\alpha\beta,\xi\eta}
 \eta^{\xi(\lambda}\eta^{\sigma)\eta}\delta^{(4)}(x-y)\,.
 \label{eq:einstein-contact}
\end{equation}
Substituting this expression into~\eqref{eq:chargecommutator} yields
\be
\big\langle\big[Q^{(\zeta)}_\chi,Q^{(\tilde \zeta)}_{\tilde\chi}\big]\big\rangle
= \int_{\Sigma_0} \tilde\chi\wedge H^{(2)},
\ee
where $H^{(2)}$ is a two-form defined as 
\begin{equation}
    H_{\mu\nu}(x)
\equiv 2i\,(\star\tilde\zeta)^{\alpha\beta}(x)
R_{\mu\nu\alpha\beta}[\Xi(x)] \, ,
 \qquad\quad
    \Xi_{\mu\nu} 
=-\frac{1}{2}
K_{(\mu }\chi_{\nu)}\,,
\end{equation}
where we have defined $K^\rho = -\frac{2}{3}\partial_\mu\zeta^{\mu\rho}$.
Interestingly, $H_{\mu\nu}=0$. This is not totally obvious, but follows from the fact that $K^\rho$ is a Killing vector.
For a closed smearing function $\rd\chi = 0$ we can write $\chi_\mu = \partial_\mu f$ so that $\Xi_{\mu\nu} = -\tfrac{1}{2}\partial_{(\mu}(fK_{\nu)})$. Since this is of the form of a linear diffeomorphism with parameter $\sim fK_\nu$, this implies $R_{\mu\nu\alpha\beta}[\Xi]=0$, and so $H_{\mu\nu} = 0$ as well.

\vskip4pt
Therefore, assuming $\rd\chi = 0$, all the codimension-one charges commute with each other. Note that this means that the mixed anomaly between the electric and magnetic biform symmetries is trivialized by smooth smearings, which agrees with the vanishing soft BMS charge commutators derived in \cite{Distler:2018rwu}. When we pick $\zeta_{\mu\nu} = a_{[\mu}x_{\nu]}$ and $\tilde{\zeta}_{\mu\nu} = b_{\mu\nu}{}^{\rho} x_{\rho}$, this calculation reproduces the vanishing commutator between soft electric and magnetic supertranslation charges in \cite{Kol:2019nkc}.

\subsection{Ward Identity and Soft Theorem} \label{sec:ward_bulk_bdry}

In Section~\ref{sec:charge_alg} we saw how to map the bulk electric and magnetic charges to null infinity. As expected, the electric translation charges got upgraded to supertranslation charges on the celestial sphere.
We now want to take a complementary viewpoint by smearing the biform Ward identity that governs graviton scattering and taking the limit to approach null infinity. 
Conceptually, one piece of the smeared charge generates an insertion of a soft graviton through the zeroth moment of the news tensor. The action of the hard charge---which measures the gravitational flux of matter particles through the coupling of their stress tensor to gravity---is captured by the linking of the biform charge with the defect corresponding to the hard particle worldline.
Further, boundary conditions such as antipodal matching are natural from this perspective.

\vskip4pt
For simplicity, we consider null Wilson lines from past to future null infinity, representing massless particles interacting with gravity. There is no particular obstruction to considering timelike massive particles. Similarly, we show details for $\mathscr{I}^+$, and quote results for $\mathscr{I}^-$.

\paragraph{Setup}~\\
We start from~\eqref{eq:local_ward_diff} generalized to consider a hard scattering event as in Section~\ref{sec:soft-theorems}. The Ward identity for a current built from a translation CKY tensor with $K_\mu =a_\mu$ reads
\begin{equation} \label{eq:ward_scattering_diff}
    \rd \langle \star J^{(\zeta_\pm)} W O_H \rangle  = -\frac{\kappa}{4} \sum_{a=1}^n\, (a\cdot p_a) \delta^{(3)}(C_a) \langle W O_H \rangle + \frac{i}{2}a_\mu\Big \langle W \frac{\delta O_H(0)}{\delta h_{\mu\nu}} \Big\rangle \rd\Sigma_\nu \, ,
\end{equation}
where $W\equiv \prod_a W_a[C_a]$ is the network of Wilson lines corresponding to the worldlines of the hard particles. We have also included the variation of the hard vertex (which we take to be at the origin, without loss of generality). For convenience we have considered an insertion of the chiral currents $J^{(\zeta_\pm)}$, since these will insert a definite-helicity graviton.

\begin{figure}[t]
\centering
\begin{tikzpicture}[scale=1,font=\small,>=stealth]

  \coordinate (im) at (0,-3);
  \coordinate (i0) at (3,0);
  \coordinate (ip) at (0,3);

  \draw[thick] (im) -- (i0) -- (ip);
  \draw[thick] (im) -- (ip);

  \node[above] at (ip) {$i^+$};
  \node[right=4pt] at (i0) {$i^0$};
  \node[below] at (im) {$i^-$};
  \node[above right] at (1.55,1.4) {$\scrI^+$};
  \node[below right] at (1.5,-1.3) {$\scrI^-$};

  \draw[gray,thin,densely dashed] (0,0) -- (3,0);
  \node[gray,below] at (1.5,0) {\footnotesize$\Sigma_t$};

  \draw[line width=1.7pt,tubeRed] (2.1,0.9) -- (1.1,1.9);
  \fill[tubeRed] (2.1,0.9) circle (1.5pt);
  \fill[tubeRed] (1.1,1.9) circle (1.5pt);
  \node[tubeRed,below left] at (1.6,1.4) {$\Sigma_u$};

  \draw[line width=1.7pt,tubeRed] (2.1,-0.9) -- (1.1,-1.9);
  \fill[tubeRed] (2.1,-0.9) circle (1.5pt);
  \fill[tubeRed] (1.1,-1.9) circle (1.5pt);
  \node[tubeRed,above left] at (1.6,-1.4) {$\Sigma_v$};

  \fill (0.12,2.88) circle (1.3pt)
    node[right=2pt] {$\scrI^+_+$};

  \filldraw[tubeBlue] (2.84,0.16) circle (1.8pt);
  \node[tubeBlue,above right] at (2.84,0.16) {$\scrI^+_-$};

  \filldraw[tubeGreen] (2.84,-0.16) circle (1.8pt);
  \node[tubeGreen,below right] at (2.84,-0.16) {$\scrI^-_+$};

  \fill (0.12,-2.88) circle (1.3pt)
    node[right=2pt] {$\scrI^-_-$};

\end{tikzpicture}
\caption{\small Penrose diagram of Minkowski space showing the cut surface $\Sigma_u$ for $\mathscr{I}^+$ and $\Sigma_v$ for $\mathscr{I}^-$. The three-surfaces are chosen to be disjoint from the Cauchy slice $\Sigma_t$, where the scattering is assumed to occur and the hard vertex is localized.}
\label{fig:profiles}
\end{figure}
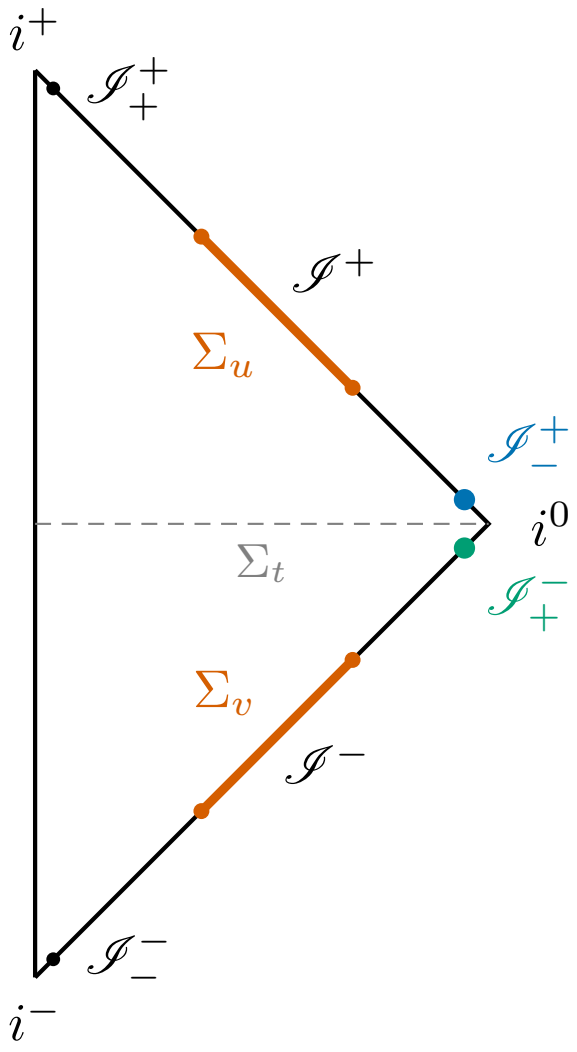

\vskip4pt
Our goal is to evaluate~\eqref{eq:ward_scattering_diff} by smearing it with a suitable function $f(x)$ and then integrating it over a three-surface that approaches future (past) null infinity $\mathscr{I}^+$ $(\mathscr{I}^-)$. 
Any choice of $f$ that maps to a $u$-independent $f(z,\bar z)$ on $\mathscr{I}^+$ is acceptable. We then integrate\footnote{Choosing the outward orientation set by the volume form $\text{vol}_4 = r^2 \rd u \wedge \rd r \wedge \rd\Omega$.} over the cylinder 
$\Sigma=[u_-,u_+]\times S^2$ at fixed $r=R$, which has boundary $\partial\Sigma = S^2_{u_-}-S^2_{u_+}$.
We approach infinity by sending $R\to\infty$ followed by $u_\pm\to \pm\infty$.
The geometry is depicted in Figure~\ref{fig:profiles}. Multiplying~\eqref{eq:ward_scattering_diff} by $f$ and integrating over $\Sigma$, we get
\begin{equation} \label{eq:6.38}
 \int _{\Sigma} \rd f \wedge  \big \langle \star J^{(\zeta_\pm)} \,  WO_H \big \rangle = \frac{\kappa}{4} \sum_a (a\cdot p_a) \int_\Sigma f \,\delta^{(3)}(C_a) \left \langle WO_H \right \rangle + \int_{\partial\Sigma} f\, \langle \star J^{(\zeta_\pm)} WO_H \rangle ,
\end{equation}
where we have integrated by parts. Note that the surface $\Sigma$ was chosen so that the hard scattering region (which lies at the origin on a Cauchy slice) does not overlap with $\Sigma$ and hence the last term in~\eqref{eq:ward_scattering_diff} drops out after integration. 

\vskip4pt
We now analyze each of these terms in detail for $R \to \infty, u_{\pm} \to \pm \infty$.

\paragraph{Hard Weights}~\\
The term involving $\delta(C)$ in~\eqref{eq:6.38} counts the (weighted) intersections of the hard particle Wilson lines with the bulk of $\mathscr{I}$. To see this, write the stress tensor for each particle as $T_a^{\mu\nu}=p_a^\mu j_a^\nu$, with the current~\eqref{eq:currentwilsonlines}, and $p_a^\mu = E_a(1,\hat{p}_a)$, with $\hat{p}_a$ a unit three-vector.
Computing the pull-back of $\delta^{(3)}(C_a) = j_a^\mu \rd\Sigma_\mu$ to $\Sigma$ then gives 
\begin{equation} \label{eq:delta_bondi}
    \delta^{(3)}(C_a) = -\delta(u-u_a) \delta^{(2)}(\Omega,x_a^*)\, \rd u \wedge \rd\Omega,
\end{equation}
where $x_a^*$ is the intersection of the Wilson line with $\Sigma$.
Integrating this against the smearing function then gives
\begin{equation}
   \lim_{u_\pm \to \pm \infty}\lim_{R \to \infty }\int_\Sigma f(x) \,\delta^{(3)}(C_a)  = \int_\mathscr{I^+} f(x) \,\delta^{(3)}(C_a) = f(z_a,\bar{z_a}),
\end{equation}
where $(z_a,\bar z_a)$ is the location where the particle hits $\mathscr{I}$.
Additionally, using the definition of $T_{\mu\nu}$ together with~\eqref{eq:delta_bondi} gives  
\begin{equation}
    \int_{\mathscr{I}^+} \rd u \, \rd\Omega \,  f(u,x^A) \, a_{\hat n}^+ \left( \lim_{r \to \infty} r^2T_{uu} \right) = \sum_{a \in \text{out}} f(z_a,\bar z_a) \, E_a\, a_{p_a}^+, \qquad a_{p_a}^+ \equiv (a^0 - \vec a\cdot \hat p_a)\,.
\end{equation}
(We do not consider the incoming legs because these do not reach $\mathscr{I}^+$. These contribute when we integrate over $\mathscr{I}^-$ as we will see later.) 

\vskip4pt
The linking weights on the right-hand side of the Ward identity are exactly the contribution of the so-called hard charge, $Q_H^+$, in the asymptotic symmetries literature \cite{Strominger:2017zoo}. We thus have
\begin{equation}
    Q_H^+[\zeta_+,f] = \frac{\kappa}{4}\sum_{a \in \text{out}} f(z_a,\bar z_a) \,E_a \,a_{p_a}^+,
\end{equation}
where the superscript on the charge signals that it is defined on $\mathscr{I}^+$.

\paragraph{Soft Charge}~\\
To evaluate the left-hand side of~\eqref{eq:6.38}, we expand in Bondi coordinates~\eqref{eq:metric_bondi}. In these coordinates, we have (at leading order in $\kappa$)\footnote{To evaluate this current near infinity, it is useful to note 
\be
\begin{aligned} \label{eq:6.45}
    R_{urur} &= -\partial_r^2 h _{uu} = -\frac{4m_B}{\kappa r^3} \,,&
    R_{uruA} &= -\frac{2}{r}\partial_u h_{uA} = \frac{2}{\kappa r}\partial_u U_{A} \\
    R_{ABur} &= \frac{2}{\kappa r}(D_A U_B - D_B U_A)\,, &
    R_{ABuC} &= \frac{2r}{\kappa}\left( \gamma_{AC} \partial_uU_{B} - \gamma_{BC} \partial_u U_{A}\right),
\end{aligned}
\ee
for the curvature along with
\be
\begin{aligned} \label{eq:6.46}
    \zeta_e^{ur} &= \frac{r}{2}a^+_n - \frac{u}{2} \vec a\cdot\hat n &
    \zeta_e^{uA} &= \frac{u}{2r}D^Aa^+_n \\
    \zeta_e^{rA} &= \frac{1}{2}D^A a^+_n &
    \zeta_e^{AB} &= 0\,,
\end{aligned}
\ee
for the CKY tensor, where $\hat n = \vec x/r$. The CKY $\zeta_e$ denotes the electric piece of $\zeta_-$.
}
\be
 \label{eq:6.50}
    \kappa\star J^{(\zeta_\pm)}  \Big|_{S^2_u} = \Big(2 a_n^+ \, m_B - uD^A a_{n}^+ \partial_u U_A\Big)\rd\Omega \mp i \Big( a_n^+\rd_{S^2}U + u (\rd_{S^2}a_n^+)\wedge \partial_uU \Big),
\ee
where we have defined $U_A = -\frac{1}{2}D^BC_{AB}$. On the sphere we have defined $U\equiv U_A\rd x^A$ and denote the exterior derivative by $\rd_{S^2}$. The infinitesimal area is given by
\begin{equation} \label{eq:6.49}
    \rd\Omega = i\gamma \,\rd z\wedge \rd \bar z, \qquad\qquad \gamma = \frac{2}{(1+z\bar z)^2}\, .
\end{equation}

In what follows we focus (without loss of generality) on the negative chirality current, which we now denote by $J^- \equiv J^{(\zeta_-)}$. (We will see the relation between the positive and negative current boundary conditions below.)
The leading component of $J^-$ on $\mathscr{I}^+$ is  
\be
( \star J^-)_{uz} = i(R\cdot\zeta_e)_{uz},
\ee
while $( \star J^-)_{u\bar z} = 0$ at leading order. This implies that  $\rd f \wedge \star J^- = -i\partial_{\bar z}f \, (\star J^-)_{uz} \, \rd u \wedge \rd^2z$, 
which when integrated over $\Sigma$ is 
\begin{equation}
    \int _{\Sigma} \rd f \wedge  \star J^- = \frac{1}{\kappa} \int_{u_-}^{u_+} \rd u \int \rd^2z\, \gamma^{-1}\, \left( \partial_{\bar z}f \right) \Big[a_n^+D_{\bar z} N_{zz} + u(\partial_{\bar z} a_n^+) \partial_u N_{zz} \Big]\,,
    \label{eq:news1}
\end{equation}
where $N_{zz} = \partial_u C_{zz}$
is the so-called news tensor.
It is well-known in the asymptotic symmetry literature that upon quantization, this object can be written in terms of single-insertions of graviton creation/annihilation operators~\cite[(5.14),(5.18)]{He:2014laa}. Here we will just use this fact without rederiving it. After some integrations by parts we can rewrite~\eqref{eq:news1} as
\be
\label{eq:6.54}
    \int _{\Sigma} \rd f \wedge  \star J^- = -\frac{1}{\kappa} \int_{u_-}^{u_+} \rd u \int \rd^2z \,\gamma^{-1} \, N_{zz} \, D^2_{\bar z} (fa_n^+)  +\frac{1}{\kappa} \int \rd^2 z \, \gamma^{-1} \, \partial_{\bar z} f\,\partial_{\bar z} a_n^+\, \Big[ uN_{zz} \Big]^{u_+}_{u_-} \,.
\ee
Note that
for a pure time-translation, the last term vanishes since $a_n^+ = 1$, while for spatial translations it persists.

\vskip4pt
Taking the limit $u_\pm \to \pm \infty$ and imposing the appropriate boundary conditions (discussed explicitly in the following), we get precisely the asymptotic soft charge $Q_S$,
\begin{equation}
    \lim_{u_\pm \to \pm\infty} \lim_{R \to \infty}\int _{\Sigma} \rd f \wedge  \star J^- = -\frac{1}{\kappa} \int_{\mathscr{I}^+} \gamma^{-1} N_{zz} \, D^2_{\bar z} (fa_n^+) \equiv Q^+_{S,+}[fa_n^+]\,,
\end{equation}
which inserts an (outgoing) graviton of helicity $+2$ on $\mathscr{I}^+$. Similarly, we can obtain 
\begin{equation}
    \lim_{u_\pm \to \pm\infty} \lim_{R \to \infty}\int _{\Sigma} \rd f \wedge  \star J^+ = -\frac{1}{\kappa} \int_{\mathscr{I}^+} \gamma^{-1} N_{\bar z \bar z} \, D^2_{z} (fa_n^+) \equiv Q^+_{S,-}[fa_n^+]\,,
\end{equation}
which inserts an (outgoing) graviton of helicity $-2$ on $\mathscr{I}^+$.

\paragraph{Boundary Conditions}~\\ 
As is familiar from the definition of asymptotic symmetries themselves, fall-off conditions are necessary in order to make the family of metrics under consideration well defined. In the present context this manifests as requirements we need to impose in order for certain terms to drop out of the Ward identity. Concretely, demanding that the second piece of~\eqref{eq:6.54} 
vanishes requires 
\begin{equation} \label{eq:6.57}
    \lim_{u \to \pm\infty} uN_{zz}(u,z,\bar z) = 0,
\end{equation}
which is satisfied by requiring, for example, $ N_{zz} = O(|u|^{-1-\delta})$ with any $\delta > 0$. 
To derive the rest of the boundary conditions, we consider the final term in~\eqref{eq:6.38}. This boundary term encodes information about the endpoint data in the Ward identity. Using $\partial \Sigma = S^2_{u_-} - S^2_{u_+}$ gives 
\begin{equation} \label{eq:6.59}
    \int_{\partial \Sigma} f \star J^- = \int_{S^2_{u_-}} f \star J^- - \int_{S^2_{u_+}} f \star J^-,
\end{equation}
which we want to be finite in the limit $u_\pm \to \pm \infty$.

\vskip4pt
The dangerous pieces are the ones with an explicit factor of $u$ in~\eqref{eq:6.50}. We can tame this divergence by requiring that the news tensor satisfy
\begin{equation} \label{eq:6.60}
    \lim_{u \to \pm \infty} u D^B N_{AB} = 0.
\end{equation}
One way to satisfy this condition is to require $N_{AB} = O(|u|^{-1-\delta})$ with $\delta>0$.
Note that this also implies~\eqref{eq:6.57}, and ensures that $J^+$ will be well-defined as well.
In fact, these are precisely the boundary conditions assumed to get a well-defined supertranslation phase space~\cite{Strominger:2017zoo}.\footnote{Note that once again, this condition is not needed for a pure time-translation as the divergent terms enter only when mapping spatial translations to the boundary.}
With these boundary conditions we can take the limit $u_\pm \to \pm \infty$ in~\eqref{eq:6.59} to obtain
\begin{equation}
\label{eq:6.61}
    \int_{\partial \mathscr{I}^+} f \star J^\pm = ~\frac{2}{\kappa} \int_{S^2_{-\infty}} \rd\Omega fa_n^+\left[ m_B^{(-\infty)} - m_B^{(\infty)}\right]  \mp \frac{i}{\kappa} \int_{S^2_\infty}  fa_n^+\left[ \rd_{S^2}U^{(-\infty)} - \rd_{S^2}U^{(\infty)}\right]\,.
\end{equation}
The first term on the right-hand side
is the contribution from the electric current and measures the (smeared) Coulomb field at $\mathscr{I}^+_-$ and $\mathscr{I}^+_+$, respectively. The Coulomb field at $\mathscr{I}^+_+$ arises from the radiation sourced by massive particles at $i^+$. Since we are working with massless sources only, we can set this piece to zero: $m_B(u=+\infty) = 0$. The field at $\mathscr{I}^+_-$ is related to boundary conditions that must be imposed at spacelike infinity $i^0$, which we will see momentarily.

\vskip4pt
The last term of~\eqref{eq:6.61} is the contribution from the magnetic current. In the absence of gravitomagnetic sources, one can set these contributions to zero by imposing a zero magnetic flux condition at $\mathscr{I}^+_\pm$, $\rd_{S^2}U \big|_{u=\pm\infty} = 0$. In components, this reads $D_z^2C_{\bar z \bar z} - D_{\bar z}^2C_{zz} \big|_{u=\pm\infty} = 0$~\cite{Strominger:2017zoo},
which is simply the statement that in the absence of magnetic sources, one only needs the electric current to describe both helicities of the graviton, or equivalently that the magnetic current drops out of $\rd\star J^\pm$ trivially due to the Bianchi identity and the CKY equation.\footnote{In the presence of magnetic sources, one cannot set the magnetic flux to zero. Both the electric and magnetic currents are then needed to describe the two helicities of the graviton.
}
The net result is 
\be
    \int_{\partial \mathscr{I}^+} f \star J^\pm = \frac{2}{\kappa} \int_{S^2_{-\infty}} \rd\Omega  fa_n^+ \ m_B^{(-\infty)} .
\ee
We now have evaluated all the components of the Ward identity~\eqref{eq:6.38} on the celestial sphere. Next we want to interpret them.

\paragraph{Antipodal Matching}~\\ 
We have successfully related (almost) every piece of the biform linking identity to an object at $\mathscr{I}^+$. Putting everything together, so far we have
\begin{equation} \label{eq:6.64}
    -\frac{1}{\kappa} \int\rd u\int \rd^2z \,\gamma^{-1} \, N_{zz} \, D^2_{\bar z} (fa_n^+) = \frac{2}{\kappa} \int_{S^2}\rd\Omega \, fa_n^+ \ m_B(u=-\infty) - \frac{\kappa}{4}\sum_{a \in \text{out}} E_a\, f(z_a,\bar z_a)\,a_{p_a}^+ \, .
\end{equation}
Two features are worth remarking on. First, the term involving $m_B$ on the right-hand side seems strange because it is neither related to a soft insertion nor the linking charge of a hard particle.
Second,~\eqref{eq:6.64} only accounts for outgoing particles (and not ingoing ones), despite the fact that we started from an identity involving both.

\vskip4pt
Both issues are fixed once we account for contributions from past null infinity $\mathscr{I}^-$. Doing everything exactly the same,\footnote{Specifically, write the metric in advanced Bondi coordinates
\begin{align}\label{Eq - linearized metric re}
\rd s^2 =&
-\rd v^2+2\,\rd v\,\rd r+2r^2\gamma_{z\bar z}\,\rd z\,\rd\bar z
\nonumber\\
&+\frac{2m_B}{r}\,\rd v^2
+rC_{zz}\,\rd z^2+rC_{\bar z\bar z}\,\rd\bar z^2-D^zC_{zz}\,\rd v\,\rd z
-D^{\bar z}C_{\bar z\bar z}\,\rd v\,\rd\bar z
\nonumber\\
&+\frac{4}{3r}
\bigl(-N_z+v\partial_zm_B\bigr)
\rd v\,\rd z
+
\frac{4}{3r}
\bigl(-N_{\bar z}+v\,\partial_{\bar z}m_B\bigr)
\rd v\,\rd\bar z +\cdots,
\end{align}
and integrate over the surface $\Sigma$ that approaches $\Sigma_-=[v_-,v_+]\times S^2$. We define $V_A = -\frac{1}{2}D^BC_{AB}$ similar to $U_A$. With this, the current on $\mathscr{I}^-$ is
$
    \kappa \star J^\pm  |_{S_v} = \left[2\,a_n^-\,m_B - vD^A a_{n}^- \partial_v V_A\right]\rd\Omega \pm i \left[ a_n^-\rd_{S^2}V + v (\rd_{S^2}a_n^-)\wedge \partial_v V \right].
$
Then
imposing the boundary condition $\lim_{v \to \pm \infty} vD^B N_{AB} = \rd_{S^2}V\big|_{v = \pm \infty} = m_B^{(v=-\infty)} = 0$ leads to~\eqref{eq:6.67}.
}
we obtain the equivalent of~\eqref{eq:6.64} for $\mathscr{I}^-$
\begin{equation} \label{eq:6.67}
    -\frac{1}{\kappa}\int\rd v \int \rd^2z \,\gamma^{-1} \, N_{zz} \, D^2_{\bar z} (f^-a_n^-) = -\frac{2}{\kappa} \int_{S^2} \rd\Omega f^-a_n^- \ m_B(v=+\infty) +\frac{\kappa}{4} \sum_{a \in \text{in}} E_a\, f^-(z_a,\bar z_a)\,a_{p_a}^- \, ,
\end{equation}
where now things depend on $a_n^- \equiv a^0 + \vec a \cdot\hat{n}$.
This accounts for the contribution from incoming lines, but we still have two identities with terms involving $m_B$ that don't have a clear scattering interpretation.
Even worse, the extra pieces in~\eqref{eq:6.64} and~\eqref{eq:6.67} are functions on $\mathscr{I}^+$ and $\mathscr{I}^-$ respectively, and so are not obviously even related. However, the scattering problem is well-defined only if we fix boundary conditions at spacelike infinity $i^0$ to relate the incoming data from $\mathscr{I}^-$ to the outgoing data at $\mathscr{I}^+$~\cite{Strominger:2017zoo}.
In the asymptotic symmetry literature, this condition is referred to as the {\it antipodal matching} condition. It is interesting that here we see this condition arise so that the biform Ward identity has a physical scattering 
interpretation.

\begin{figure}
    \centering
\begin{tikzpicture}[line cap=round,line join=round,
                    font=\fontsize{10}{12}\selectfont]

  \foreach \x/\col/\ang/\cut/\dir/\anch in {
    0/tubeGreen/38/{\scrI^-_+}/{\hat n}/south west,
    4.58/tubeBlue/218/{\scrI^+_-}/{-\hat n}/north east%
  }{
    \begin{scope}[shift={(\x,0)},color=\col]
      \fill[\col!3.2] (0,0) circle (1.09);

      \begin{scope}[line width=.35pt]
        \draw[\col!42,dash pattern=on 1.5pt off 1.7pt]
          (1.09,0) arc (0:180:1.09 and .27);

        \draw[\col!48]
          (-1.09,0) arc (180:360:1.09 and .27);
      \end{scope}

      \draw[line width=.759pt] (0,0) circle (1.09);

      \fill (0,0) circle (1.1pt);

      \filldraw[fill=\col,draw=white,line width=.65pt]
        (\ang:1.09) circle (2pt);

      \node[anchor=\anch,inner sep=2pt]
        at (\ang:1.09) {$\dir$};

      \node[font=\fontsize{12}{14}\selectfont,anchor=base]
        at (0,1.60532) {$\cut$};

      \draw[-{Stealth[length=4pt]},line width=.8pt,
            shorten >=2pt]
        (0,0) -- (\ang:1.09);

    \end{scope}
  }

  \node[black,font=\fontsize{9}{11}\selectfont,anchor=base]
    at (2.29,.3122) {$A(\hat n)=-\hat n$};

  \draw[tubeGray,line width=.6pt,-Stealth]
    (1.44,0) -- (3.14,0);
\end{tikzpicture}
    \caption{\small The antipodal matching condition, which relates boundary conditions on $\mathscr{I}_+^-$ and $\mathscr{I}_-^+$.}
    \label{fig: antipodal}
\end{figure}
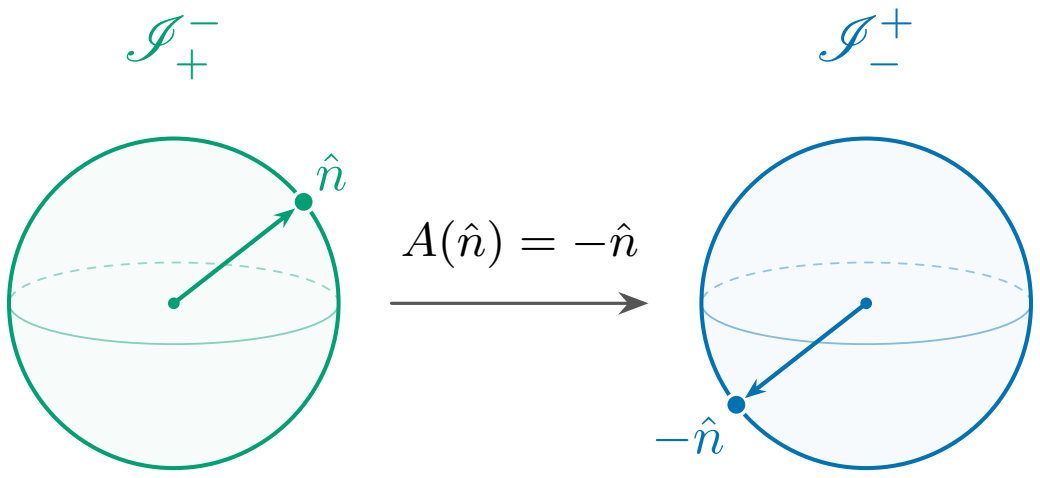

\vskip4pt
To see how antipodal matching comes about, it is useful to think of the kinematics of a particle that comes in from $\mathscr{I}^-$, viewed from the point $i^0$ which connects $\mathscr{I}^-$ to $\mathscr{I}^+$. As it comes in from infinity, its worldline has tangent $(1,-\hat n)$ before becoming a future-directed null vector along $\mathscr{I}^+$,
with the outgoing worldline having tangent vector $(1,+\hat n)$ in the same reference frame.
This suggests that we should identify the two spheres 
at $\mathscr{I}^+_-$ and $\mathscr{I}^-_+$ by
\begin{equation} \label{eq:6.68}
\begin{aligned}
    A: S^2_{v=+\infty} &\to S^2_{u=-\infty} \\ 
    A(\hat{n}_-) &= -\hat{n}_- \equiv \hat{n}_+\,.
    \end{aligned}
\end{equation}
The interesting feature of imposing this antipodal matching condition is that 
the extra pieces in~\eqref{eq:6.64} and~\eqref{eq:6.67} cancel when we add them.
This is accomplished by requiring 
\be
\label{eq:6.69}
\begin{aligned} 
    f^-(\hat{n}_-) &= f^+(A(\hat{n}_-)) \\ 
    m_B^- = m_B(v=+\infty, \hat{n}_-) &= m_B(u=-\infty, A(\hat{n}_-)) = m_B^+\,.
\end{aligned}
\ee
The first condition is that the smearing function maps onto a smooth choice on $\mathscr{I}^- \cup \mathscr{I}^+$, while the second condition fixes the Coulomb field at $i^0$ \cite{Strominger:2013jfa}. Noting that the translation parameters $a^+_n, a^-_n$ by definition satisfy $a^+_{A(n_-)} = a_n^-$
we can check that the integration of objects on $\mathscr{I}^-_+$ (with measure $
\rd\Omega^-$) is the integral of the antipodally identified object on $\mathscr{I}^+_-$ (with measure $\rd\Omega^+$),
\be\label{eq:6.71}
    \int_{\mathscr{I}^-_+} \rd\Omega^-(f^- a_n^-\, m_B)(\hat{n})   = \int_{\mathscr{I}^+_-}\rd\Omega^+ f^+ a_n^+\, m_B \,,
\ee
where we have used the fact that the pullback of a product is the product of the pullbacks, and that the antipodal map has degree $-1$ with an action on the volume forms given by $A^*(\rd\Omega^+) = -\rd\Omega^-$.

\vskip4pt
Adding~\eqref{eq:6.64} and~\eqref{eq:6.67} together with the antipodal matching condition~\eqref{eq:6.69} and using~\eqref{eq:6.71}  we get the relation
\begin{equation} \label{eq:6.72}
    \frac{1}{\kappa} \int \rd^2z \, D^2_{\bar z} (f^+ a_n^+)\, \gamma^{-1}\left[ \int \rd u \, N_{zz}(u)  + \int \rd v \, N_{zz}(v) \right] =  \frac{\kappa}{4}\sum_{a \in \text{out}} E_a\, f^+_a\,a_{p_a}^+ \, - \frac{\kappa}{4}\sum_{a \in \text{in}} E_a\, f^+_a\,a_{p_a}^+.
\end{equation}
Finally, to get the asymptotic Ward identity we insert \eqref{eq:6.72} into a time-ordered correlator with $ WO_H$, with the hard external legs LSZ reduced. Noting that 
\begin{equation}
    i\mathcal{A}_n = \langle W \,O_H \rangle = \langle \text{out}| \mathcal{S} | \text{in} \rangle  ,
\end{equation}
where the scattering operator $\mathcal{S}$ enacts the scattering event on a Cauchy slice containing the origin and $i^0$, and that insertions of $N_{zz}$ at $\mathscr{I}^-_+$ and $\mathscr{I}^+_-$ in the correlator act on the in and out states before and after scattering respectively gives
\begin{equation}
    \frac{4}{\kappa^2} \int \rd^2z \, D^2_{\bar z} (f^+a_n^+) \,\big \langle \text{out} \big| N_+^{(0)} \, \mathcal{S} + \mathcal{S} N_-^{(0)} \big|\text{in} \big \rangle  \,  = \sum_{a} \eta_a E_a\, (f^+a_n^+)(z_a,\bar z_a)\langle \text{out}| \mathcal{S} | \text{in} \rangle\,,
\end{equation}
where
\begin{equation}
    N_+^{(0)} \equiv \int \rd u\, \gamma^{-1} N_{zz} \, \qquad  \text{and} \qquad  N_-^{(0)} \equiv \int \rd v\, \gamma^{-1} N_{zz}\,,
\end{equation}
are precisely the operators that insert soft gravitons on $\mathscr{I}^\pm$, respectively, as shown in \cite{He:2014laa} and $(f^+a_n^+)(z_a,\bar z_a)= f^+(z_a,\bar{z}_a)\,a_{p_a}^+$, as defined before.

\vskip4pt

In deriving this Ward identity, we had to choose a Killing vector $a_\mu$, and make a choice of smearing function $f(z,\bar z)$. These two choices are independent on the finite cut $[u_-,u_+]$, but the choice of boundary conditions combines them into 
$f\times a$, and it is this one combined parameter that labels the infinity of $0$-form supertranslation charges on the celestial sphere.
We can write things in more familiar notation by parameterizing the smearing function as\footnote{Choosing a function with poles on $S^2$ clashes somewhat with our previous discussion, which was applicable only to smooth functions on $S^2$. However, these should be considered to be smooth functions on $S^2$ with neighborhoods of the points where the Wilson lines intersect the sphere---which are exactly the locations of the poles---removed. Then the argument proceeds as before.}
\begin{equation}
    \omega\frac{(p_a\cdot\epsilon^+)^2}{p_a\cdot q}
    =
    -E_a\frac{1+|w|^2}{1+|z_a|^2}
    \frac{\bar z_a-\bar w}{z_a-w}
    =
    -E_a(f^+a_n^+)(z_a,\bar z_a)\,,
\end{equation}
which satisfies $D_{\bar z}^2 (f^+a_n^+) = 2\pi\delta^{(2)}(z-w)$. Using this and  writing $N_\pm^{(0)}$ in terms of creation-annihilation operators as given in~\cite[(5.14),(5.18)]{He:2014laa}, we find~\cite{He:2014laa,Strominger:2017zoo} 
\begin{equation}
    \lim_{\omega\to 0^+}\omega\,
    \mathcal{A}_{n+h^+}(\omega,w,\bar w)
    =
    -\frac{\kappa}{2}
    \sum_{a=1}^n \eta_a E_a
    \frac{1+|w|^2}{1+|z_a|^2}
    \frac{\bar w-\bar z_a}{w-z_a}
    \mathcal{A}_n\, ,
\end{equation}
which is just the soft factor for an outgoing soft graviton of helicity $+2$, written in the language of asymptotic symmetries. Since the magnetic part of the current does not matter in the absence of magnetic matter, we see that both helicities give the same soft theorem, as also shown in~\cite{Strominger:2013jfa}.

\newpage
\section{Conclusion and Outlook}
\label{sec:conclusion}

We have shown how the scattering of soft gravitons is controlled by generalized symmetries in Einstein gravity.
In particular, at leading order the interactions between soft gravitons and either heavy matter or energetic particles develop an emergent biform symmetry (which is the same as that in linearized gravity).
In this limit, scattering is captured by correlators of Wilson lines, which are precisely the dressed worldlines of the heavy particles charged under the higher symmetries.
We then used these biform symmetries to (re)derive graviton soft theorems as Ward identities. We also saw that this formalism is naturally connected to asymptotic symmetries and celestial holography, with BMS charges arising by suitably extending the higher-form charges to the celestial sphere.

\vskip4pt
Here we have treated gravitational symmetries and soft theorems in essentially the same language as the gauge theory case~\cite{Berean-Dutcher:2026alg,Tizzano:2026rgr,Brennan:2026agt}, so it would be natural to unite them.
A possible arena for this is the double copy. Concretely, it should be possible to see both the generalized and asymptotic symmetries of gravity as the square of their gauge theory counterparts. 
Relatedly, SCET has been employed to study soft theorems in gauge theories in~\cite{Larkoski:2014bxa} and the reparameterization invariance (RPI) of SCET was shown to be related to asymptotic symmetries. It would be interesting to study the same in SCET for gravity with an eye towards relating RPI and generalized symmetries.

\vskip4pt
One of the most conceptually satisfying features of the generalized symmetry  viewpoint is that
it allows us to cast soft graviton theorems as Ward identities for the emergent higher symmetries in the soft limit. 
This is interesting because it makes more precise the notion that the graviton is a Goldstone mode, and allows us to view Weinberg's soft theorem on a parallel footing with soft pion theorems.
We were also able to see that the generalized symmetries of the graviton can be lifted to the celestial sphere, where they become asymptotic symmetries.
It will be extremely interesting to further develop this connection.
A notable feature of our construction is that the (soft) asymptotic symmetry charges all commute with each other.
In the electromagnetic context, the mixed anomaly between higher-form symmetries has interesting implications for the charge algebra~\cite{Tizzano:2026rgr}. Such an anomaly contribution appears to be absent in the gravitational case, but it would be nice to understand if there is some way to capture the anomaly on the celestial sphere.
The asymptotic symmetry perspective could also plausibly be useful to further understand the symmetries of gravity. On the celestial sphere, a fairly elaborate sequence of soft theorems and charges is known. Here we have seen that these soft factors at leading order are related to the biform symmetries of gravity. One might hope that the subleading structures at celestial infinity are similarly related to some deformed generalized symmetries that exist fully nonlinearly (beyond the soft graviton couplings we have considered).

\vskip4pt
More broadly, it will be useful to further understand the implications of the biform symmetries for the infrared properties of gravity.
Conceptually, the viewpoint of scattering in terms of Wilson lines is closely related to the Faddeev--Kulish dressing of asymptotic states~\cite{Chung:1965zza,Kibble:1968sfb,Kulish:1970ut}, and so it would be interesting to understand
whether this perspective can help overcome issues with its implementation in the gravitational context~\cite{Prabhu:2022zcr}.
Aside from the $S$-matrix, we expect there to be interesting consequences of the biform symmetries for inclusive observables, like detector or memory correlators~\cite{Herrmann:2024yai,Chicherin:2025keq,Herrmann:2026kue}. For example,~\eqref{eq:6.64} is precisely the supertranslation flux balance law of~\cite{Ashtekar:1981bq,Wald:1999wa,Compere:2019gft}, which can be put in the form tested by~\cite{Herrmann:2026kue}. Here it arises as a higher symmetry Ward identity.
We expect that more fully understanding these relations and other consequences of the generalized symmetries of the soft sector for asymptotic observables will lead to useful insights into the structure of gravity at infinity.

\vskip4pt
An underlying aspiration that motivates considering gravitational symmetries in the first place is the desire to understand the definition of a theory of gravity, and its possible phases.
In this regard, the characterization of memory as an order parameter~\cite{Brennan:2026agt} is illuminating and inspiring. 
In the ordinary (Coulombic) phase of gravity, the nonlinear realization of the biform symmetries mandates the presence of the massless graviton, and massless radiation that makes it to null infinity shifts the vacuum state, which manifests as memory. As such, the existence of memory tells us that we are in some particular gravitational phase.
It is interesting to contemplate the possibility of other phases of gravity.
This may seem rather speculative, but a concrete manifestation
 is that inflation is a version of a partially Higgsed phase of gravity, where the fluctuations of matter combine with the graviton into an irreducible multiplet~\cite{Bardeen:1983qw,Maldacena:2002vr,Cheung:2007st}. 
It would therefore be very interesting to understand the cosmological analogues of the symmetries and Ward identities considered here, and more generally their consequences on the Schwinger--Keldysh contour. We might hope that one could give a definition of inflation in terms of an order parameter that realizes the symmetries of gravity in a qualitatively different way.

\vskip4pt
We expect that further elucidating the features of this structure that naturally ties together effective field theory, generalized symmetries, asymptotic symmetries, and gravitational observables will inevitably lead to new insights into the nature of gravity itself.

\vspace{0.5cm}
\noindent
\textbf{Acknowledgements.} Thanks to T. Daniel Brennan, Clay C\'ordova, Daine Danielson, Michele Del Zotto, Daniel Green, Andrea Grigoletto, Diego Hofman, Kenneth Intriligator, Aneesh V. Manohar, Alex Nachmann, Giorgio Pizzolo, Dam Thanh Son, Robert M. Wald, and Robert Weinbaum for helpful discussions. We also thank Finn Gagliano and Maxwell Hutt for letting us know about their forthcoming work~\cite{Gagliano:2027jcf}.

\medskip

\noindent SER, JSG, and AJ thank TASI 2026 and CU Boulder, where the idea of this paper was partly conceived. JSG acknowledges the support of the Natural Sciences and Engineering Research Council of Canada (NSERC) under PGS-D 587640 and the U.S. Department of Energy (DOE) under award DE-SC0009919. EYY is supported by the Simons Collaboration on
Global Categorical Symmetries, Simons Foundation award 568420. AJ and SER are supported by DOE award DE-SC0025323 and by the Kavli Institute for Cosmological
Physics at the University of Chicago.

\medskip

\noindent \textit{Use of AI.} 
We found AI assistants/agents useful in checking computations, proofreading, and drawing figures. The writing is our own, for better or worse.

\newpage
\phantomsection
\addcontentsline{toc}{section}{References}
\bibliographystyle{utphys}
{\linespread{1.0}
	\bibliography{refs}
}

\end{document}